\documentclass[11pt,a4paper]{article}
\usepackage[T1]{fontenc}
\usepackage[utf8]{inputenc}
\usepackage[margin=1in,footskip=13mm]{geometry}
\usepackage{amsmath,bm}
\usepackage{lmodern}

\usepackage{microtype}
\usepackage{graphicx,booktabs,tabularx,ragged2e}
\usepackage[font=small,labelfont=bf,labelsep=period,singlelinecheck=false]{caption}
\usepackage[superscript,nomove,nospace]{cite}
\usepackage{xurl}
\usepackage{pdfpages}
\usepackage[hidelinks,unicode]{hyperref}
\usepackage{bookmark}
\newcommand{\SIlink}[2]{\hyperlink{SI.#1}{#2}}
\hypersetup{
  pdftitle={From mechanistic simulation to agentic operational intelligence for adaptive and sustainable wastewater treatment},
  pdfauthor={Senyuan Gu et al.}
}
\newcolumntype{Y}{>{\RaggedRight\arraybackslash}X}

\makeatletter
\renewcommand{\@biblabel}[1]{(#1)}
\makeatother
\begin{document}

\begin{center}
{\LARGE\bfseries From mechanistic simulation to agentic operational intelligence for adaptive and sustainable wastewater treatment\par}
\vspace{0.7em}
{\large\bfseries
\mbox{Senyuan Gu\textsuperscript{1,2}},
\mbox{Ruihong Qiu\textsuperscript{3}},
\mbox{Mudi Zhai\textsuperscript{1}},
\mbox{Jiaying Li\textsuperscript{4}},
\mbox{Qixiang Zhu\textsuperscript{1}},\\
\mbox{Qingyun Zeng\textsuperscript{5,6}},
\mbox{Jaswinder Manjeet Singh\textsuperscript{7}},
\mbox{Ziping Wu\textsuperscript{2}},\\
\mbox{Bing-Jie Ni\textsuperscript{1}},
\mbox{T. David Waite\textsuperscript{1,8}} \& \mbox{Haoran Duan\textsuperscript{2*}}\par}
\end{center}
{\fontsize{9}{10.5}\selectfont
\setlength{\parindent}{0pt}
\setlength{\parskip}{2pt}
\hangindent=1.3em\makebox[1.3em][l]{\textsuperscript{1}}UNSW Water Research Centre, School of Civil and Environmental Engineering, The University of New South Wales, Sydney, NSW 2052, Australia\par
\hangindent=1.3em\makebox[1.3em][l]{\textsuperscript{2}}Department of Civil Engineering, The University of Hong Kong, Pokfulam, Hong Kong SAR, China\par
\hangindent=1.3em\makebox[1.3em][l]{\textsuperscript{3}}School of Information Technology and Electrical Engineering, The University of Queensland, Brisbane, QLD 4072, Australia\par
\hangindent=1.3em\makebox[1.3em][l]{\textsuperscript{4}}School of Civil Engineering, Faculty of Engineering, The University of Sydney, Sydney, New South Wales, Australia\par
\hangindent=1.3em\makebox[1.3em][l]{\textsuperscript{5}}Microsoft Copilot Studio AI, Redmond, WA 98052, United States\par
\hangindent=1.3em\makebox[1.3em][l]{\textsuperscript{6}}Departments of Mathematics \& Department of Computer and Information Science, University of Pennsylvania, Philadelphia, PA 19104, United States\par
\hangindent=1.3em\makebox[1.3em][l]{\textsuperscript{7}}Gold Coast City Council, Southport, QLD 4215, Australia\par
\hangindent=1.3em\makebox[1.3em][l]{\textsuperscript{8}}UNSW Centre for Transformational Environmental Technologies, Yixing, Jiangsu Province 214206, P. R. China\par
\smallskip
\textsuperscript{*}Corresponding Author: \href{mailto:haoran.duan@hku.hk}{\textit{haoran.duan@hku.hk}}\par
}

\section*{Abstract}
Wastewater treatment plants are increasingly expected to meet stringent effluent compliance while reducing energy demand and greenhouse gas emissions.
Achieving these competing objectives requires adaptive operational decision-making under complex and dynamic process conditions.
Despite substantial advances in process modelling and digital twin technologies, translating operational data, model predictions and engineering knowledge into effective operating strategies remains heavily dependent on specialised expertise.
Here, we develop a multi-agent framework that integrates the reasoning capabilities of large language models with the predictive capabilities of mechanistic process models and wastewater engineering expertise.
The framework combines automated generation and calibration of plant-specific mechanistic digital twins, retrieval-augmented engineering knowledge and executable operational skills.
Through a set of carefully designed domain skills and tools, coordinated agents investigate process disturbances, formulate and evaluate interventions, and refine operating strategies through iterative simulations.
Using a common modelling workflow, the framework automatically generated and calibrated mechanistic digital twins for two distinct full-scale wastewater treatment plants.
It diagnosed a wet-weather disturbance and identified corrective aeration control that reduced simulated effluent ammonium from 7.9 to 3.5~mg~N/L.
Multi-objective optimisation at the other plant reduced electricity consumption and greenhouse gas emissions by 19.8\% and 31.8\%, respectively, while maintaining effluent compliance.
By integrating mechanistic modelling, engineering expertise and agentic reasoning, this work establishes a new paradigm for wastewater treatment operation, advancing the field towards more adaptive, intelligent and sustainable management.

\noindent\textbf{Keywords}\quad Wastewater treatment; large language model agents; mechanistic digital twins; model-based process control; multi-objective optimisation

\noindent\textbf{Synopsis}\quad The first multi-agent framework to integrate large language model reasoning, mechanistic process modelling and wastewater engineering expertise enables adaptive and sustainable wastewater treatment operation.

\clearpage
\section{Introduction}\label{sec:1}

Urban wastewater treatment plants (WWTPs) are increasingly recognised as central to the transition towards sustainable, low-carbon water infrastructure.
Beyond their traditional role in protecting public health and receiving water quality, WWTPs are now expected to achieve stringent nutrient removal targets while reducing greenhouse gas emissions, minimising energy consumption, and enabling resource recovery.\cite{Lu2018,Song2024} For example, the EU's revised Urban Wastewater Treatment Directive strengthens nutrient removal requirements, mandates GHG emissions monitoring, and sets a national-level energy-neutrality target for large WWTPs by 2045.\cite{EU2024} As a result, WWTPs are evolving from end-of-pipe sanitation assets into complex climate and energy-relevant systems which require more sophisticated operational control.\cite{Li2024}

These expanding demands fundamentally reshape the challenge of wastewater treatment operation.
Plant performance is a function of nonlinear and tightly coupled biological, chemical and physical interactions, in which adjustments to aeration, sludge recycling, or retention time can generate interactive consequences on effluent compliance, energy demand, and GHG emissions.\cite{Duan2021} For more than three decades, mechanistic process models have provided a scientific foundation for understanding these interactions and evaluating wastewater treatment strategies.
Development in process modelling, computational capabilities and digital twin technologies have progressively extended their applications from process design and performance prediction to dynamic simulation, operational optimisation and model-based control.\cite{Wang2024} However, a longstanding barrier remains in translating the predictive capabilities of process models into day-to-day operational decisions.
Model development, calibration and application require specialised expertise that is not always available within plant operating teams.\cite{Alvi2023} Addressing an operational problem requires engineers to interpret monitoring data, formulate hypotheses, identify feasible interventions, configure appropriate simulations and interpret their outcomes.
These activities often involve iterative investigations in which the results of one analysis determine the direction of subsequent analyses.
The dependence on specialist expertise and manual coordination consequently limits the accessibility and scalability of model-based decision support.

Recent advances in Large Language Model (LLM)-based agents have enabled sophisticated applications to perform complex scientific tasks using domain-specific tools\cite{Boiko2023,Ding2025,Qu2026} and support iterative workflows for scientific discovery.\cite{Ghareeb2026} Across the water and wastewater sector, agents have demonstrated the ability to use specialized data-driven and mechanistic models\cite{Wang2026a,Yu2026,Wang2026b,Wang2026c}, and multiagent retrieval-augmented generation has facilitated evidence-based knowledge retrieval and engineering assistance for wastewater treatment.\cite{Zhai2026} These capabilities offer opportunities for intelligent wastewater plant management\cite{Xu2026}, with domain adaptation and rigorous evaluation identified as important requirements for reliable deployment.\cite{Xu2025,Jiang2026}

Despite these advances, applying LLM agents to WWTP operation requires both plant-specific understanding and the ability to execute engineering tasks.
While general-purpose LLM agents may possess knowledge of fundamental wastewater treatment principles, they do not necessarily know how to apply this knowledge to a specific WWTP.
In practice, appropriate and feasible operational interventions can only be identified by considering the plant's process configuration, operational constraints, control infrastructure, and historical operating characteristics.
Even with access to operational data and computational tools, general-purpose LLM agents may struggle to formulate appropriate analytical tasks, configure plant-specific process models or select physically meaningful simulation conditions.
Furthermore, an intervention that improves one treatment objective may compromise another, necessitating quantitative evaluation of competing objectives.\cite{Stentoft2021,Sweetapple2014} A central challenge is therefore to enable AI agents to translate general engineering knowledge into plant-specific operational decisions while accounting for the physical and biological processes governing treatment performance.
This requires agents to investigate plausible causes of process abnomaly, propose and evaluate feasible interventions, and refine their decisions in response to the predicted consequences of operational adjustments.

In this work, we develop a multi-agent framework that integrates the reasoning capabilities of LLMs with the predictive capabilities of mechanistic process models and wastewater engineering expertise.
The framework adapts LLM agents to individual WWTPs through automated mechanistic digital twin generation, engineering knowledge retrieval and executable wastewater operational skills (reusable procedures that agents invoke to coordinate domain-specific tools).
Coordinated agents use these capabilities to interpret operator queries, execute task-specific analyses and evaluate candidate responses within plant-specific operating and effluent constraints.
We demonstrate the framework using historical monitoring data from two full-scale WWTPs with distinct process configurations and aeration systems.
Demonstrated capabilities cover automated digital twin generation and calibration, disturbance diagnosis and corrective control evaluation, and compliance-constrained optimisation of energy consumption and GHG emissions.
Recommendations and supporting evidence are assembled for operator review before implementation.
The framework can be extended with additional tools and skills to support a broader range of wastewater operational tasks.

\section{Materials and Methods}\label{sec:2}

\subsection{Overall framework design}\label{sec:2.1}

\begin{figure}[p]
  \centering
  \includegraphics[width=\linewidth,height=.805\textheight,keepaspectratio]{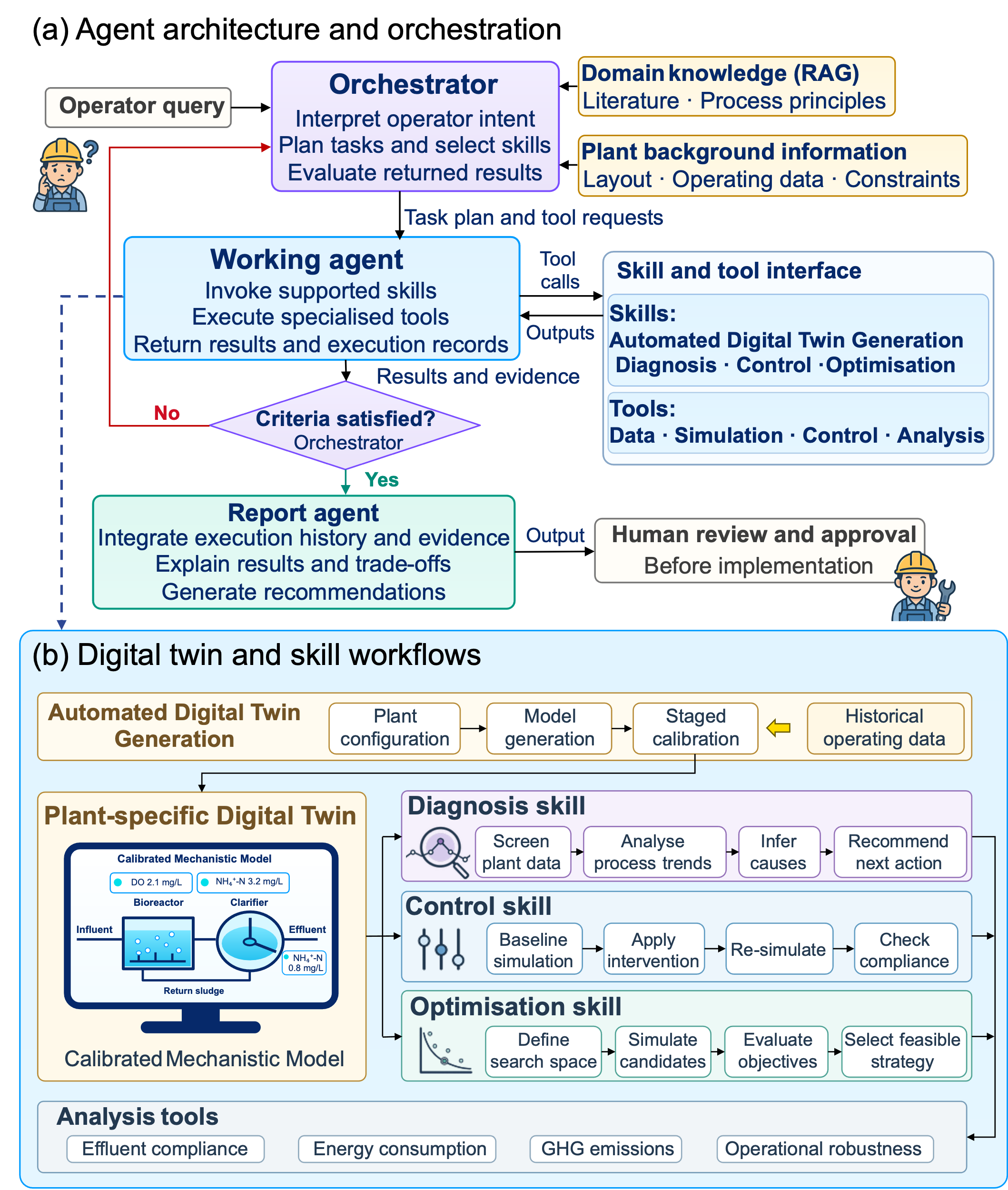}
  \caption{Human-in-the-loop multi-agent framework for wastewater treatment decision support. \textbf{(a)} The Orchestrator coordinates the Working agent using Domain knowledge and Plant background information, evaluates returned results, and routes satisfactory outcomes to the Report agent for Human review and approval before implementation. \textbf{(b)} Automated Digital Twin Generation combines Plant configuration, Model generation and Staged calibration to establish a Plant-specific Digital Twin for the Diagnosis, Control and Optimisation skills.
Analysis tools assess Effluent compliance, Energy consumption, GHG emissions and Operational robustness.}
  \label{fig:1}
\end{figure}

The proposed framework integrates plant-specific information, engineering knowledge, specialised tools and operational skills through coordinated agents to support wastewater operational decision-making (Figure~\ref{fig:1}).
Plant configuration and monitoring data establish the local operational context, while retrieval-augmented generation provides relevant engineering knowledge.
These inputs inform task interpretation, analysis and evaluation within plant-specific objectives and constraints.

Under this framework, an orchestrator, a working agent and a report agent coordinate task planning, execution and reporting (Figure~\ref{fig:1}a; Section~\ref{sec:2.2}).
The orchestrator interprets natural-language operator queries, identifies objectives and constraints, and uses domain knowledge and plant background information to plan tasks and select skills.
The working agent executes the selected skills and returns results, supporting evidence and execution records.
The orchestrator assesses the returned outputs and requests further analysis or strategy revision if task-specific criteria is unmet.
The report agent synthesises the resulting evidence, predicted outcomes and operational trade-offs into recommendations for operator review before implementation.

Four operational skills were used in this study to organise specialised tools into task-specific procedures (Figure~\ref{fig:1}b; Section~\ref{sec:2.3}).
The Automated Digital Twin Generation skill enables the construction of mechanistic models from plant configurations and calibrates them against historical observations.
The Diagnosis skill enables the investigation of abnormalities through data screening, process-trend analysis and knowledge-based reasoning.
The Control and Optimisation skills enable the use of the generated digital twins in evaluating corrective interventions and comparing candidate operating strategies, respectively.
Their outcomes are assessed against task-specific criteria, including effluent compliance, energy consumption and GHG emissions where relevant.
The supporting tools provide computational functions for data preprocessing, mechanistic modelling, control simulation and performance assessment (Section~\ref{sec:2.4}).

\subsection{Agent orchestration and knowledge-grounded implementation}\label{sec:2.2}

The agent architecture was implemented in LangGraph as a directed graph with a shared state that stores the operator query, execution history, analytical and simulation results, and retrieved evidence.\cite{Chase2024} The LLM-based planner and worker agents were powered by OpenAI GPT-5.5.\cite{OpenAI2026} The agent roles described in Section~\ref{sec:2.1} were implemented as nodes in a directed graph, with routing logic between nodes coordinating planning, process-model execution, domain-specific analysis, literature retrieval, and reporting within an executable workflow.
Information was passed between nodes through a shared state containing the operator query, execution history, analytical and simulation results, and retrieved evidence.
Each node accessed the information required for its task and updated the state with its outputs.
The updated state allowed subsequent nodes to build on previous results when performing further analysis or generating the final report.

Large input datasets and time-resolved simulation outputs were stored in a local database, with references maintained in the shared state.
These references allowed analytical and control operations to access the required data without including the full datasets in language-model prompts.

Literature retrieval was guided by the preceding process analysis.
Following the initial domain assessment, the working agent formulated a targeted literature query based on the principal findings and hypothesised causal relationships.
Retrieved evidence was added to the shared state to support subsequent analysis, assessment of potential interventions, and final reporting.
Details of data management and the literature-retrieval procedure are provided in the Supplementary Section \SIlink{2}{S1}, and system prompt was provided in Section \SIlink{4}{S2}.

\subsection{Skill layer design}\label{sec:2.3}

\subsubsection{Automated digital twin generation skill}\label{sec:2.3.1}

The Automated Digital Twin Generation skill establishes plant-specific mechanistic digital twins from configuration workbooks and historical operating data.
It loads an existing model or invokes the model-generation tool to assemble a model from the configured treatment units and hydraulic connections (Section~\ref{sec:2.4.2}).
Historical observations are mapped to model variables through sensor definitions in the configuration workbook.
An initial simulation compares simulated and measured means to establish a baseline assessment of model fit.

Calibration follows an ordered plan supplied by the user or specified in the plant configuration.
When neither is available, the skill constructs a default plan according to the available calibration measurements.
The default workflow follows the sequence of oxygen transfer, nitrogen transformation and N$_2$O formation, while omitting stages for which the required observations are unavailable.
If no valid calibration sequence can be determined, the skill can instead use the LLM to interpret the initial model--measurement discrepancies and identify the mechanistic parameter families most likely to require calibration.
The LLM can determine which families to calibrate but does not assign parameter values directly.

The selected calibration stages are then executed sequentially using the calibration tool, which estimates parameters within predefined bounds (Section~\ref{sec:2.4.2}).
Parameter updates accepted at each stage are incorporated into the active plant configuration before the next stage is evaluated, so that subsequent calibration operates on the updated model.
After all executable stages are completed, the skill reruns the mechanistic simulation using the final parameter set and recalculates the model fit.
The skill outcome is a mechanistic digital twin and its generation record, including calibration results, fit statistics, recommendations and warnings, support subsequent diagnosis, control and optimisation tasks.

\subsubsection{Diagnosis skill}\label{sec:2.3.2}

The Diagnosis skill combines data screening, multivariable trend analysis, plant-specific diagnostic knowledge and knowledge-guided causal reasoning to investigate operational abnormalities.
It first screens processed SCADA data for sensor-quality issues and checks effluent variables against plant-specific permit limits using the diagnostic tools described in Section~\ref{sec:2.4.1}.
Coordinated process changes are then assessed against diagnostic patterns defined in the plant configuration.
For each numerical channel, the analysis window is divided into three equal segments.
The means of the first and final third segments are compared using a standardised difference and relative change.
These changes are matched against predefined criteria specifying the required direction and magnitude of the multivariable response.
When a pattern is matched, the skill retrieves the associated candidate causes, supporting evidence and recommended actions from the configuration.
Otherwise, the detected anomalies and multivariable changes are passed to the LLM, which evaluates plant-specific candidate causes against the available evidence.
Additional causes may be proposed only when supported by specific data evidence.
Recommended responses remain within a predefined action space covering process adjustment, further optimisation, data verification and escalation.
The skill returns ranked causal explanations, supporting evidence and a next-action signal to the orchestrator to guide subsequent analysis, control or optimisation.

\subsubsection{Control skill}\label{sec:2.3.3}

The Control skill evaluates proposed interventions and determines whether additional action is needed to achieve effluent compliance.
Each task begins with a simulation of the current operating strategy to establish a baseline process trajectory (Section~\ref{sec:2.4.2}).
The requested intervention is mapped to the appropriate aeration, return activated sludge (RAS) or solids retention time (SRT) control tool (Section~\ref{sec:2.4.3}).
These tools modify the corresponding process inputs or operating variables within plant-specific admissible ranges.
The intervention is then simulated, and its effects are quantified by comparing effluent quality and relevant process indicators with the baseline.
Discharge limits specified in the plant configuration define the hard constraints for accepting a strategy.

Failure to satisfy these constraints triggers the cumulative addition of control actions.
In this study, the escalation sequence was aeration, RAS and SRT.
Aeration was evaluated first because of its immediate influence on oxygen availability and nitrification.
RAS adjustment was added if discharge constraints remained violated, followed by SRT adjustment when further intervention was required.
Each addition retained the preceding adjustments and triggered a new mechanistic simulation.
Escalation terminated once all discharge constraints were satisfied.
The LLM was used only after simulation and compliance assessment to interpret the predicted response and formulate operator-facing recommendations from the supported action set.
The selected strategy, simulated process response and compliance status were returned to the orchestrator for reporting or further decision-making.

\subsubsection{Multi-objective optimization skill}\label{sec:2.3.4}

The Optimisation skill searches for operating strategies that reduce energy consumption and GHG emissions while maintaining effluent compliance.
It first simulates the current strategy to establish baseline effluent quality, process states, energy consumption and GHG emissions using the tools described in Section~\ref{sec:2.4.2}--\ref{sec:2.4.4}.
Plant-specific operating guidance and discharge limits inform rule-based screening of the dimensions requiring adjustment and their search directions.
Aeration screening considers aerobic DO and effluent nitrogeneous compounds, while RAS screening considers indicators of solids carryover.
SRT screening considers effluent NH$_4^{+}$-N and simulated nitrifier biomass.
The LLM reviews this preliminary assessment and refines search directions and candidate settings within the predefined optimisation dimensions and plant-specific operating ranges.
Alternatively, users may specify the dimensions to explore, which are then searched irrespective of the screening outcome.

The search objective is to minimise energy consumption, total GHG emissions, or an equally weighted combination of their baseline-normalised values while maintaining effluent quality compliance.
Candidates are evaluated sequentially across aeration, RAS and SRT through the corresponding control, mechanistic simulation and performance-assessment tools.
Each evaluation quantifies effluent compliance, energy consumption and GHG emissions.
At each stage, compliant candidates are prioritised and then ranked using an equally weighted composite score, with 50\% assigned to energy consumption and 50\% to GHG emissions.
The highest-ranked setting is retained as the basis for the next stage.
This procedure progressively refines the strategy without exhaustively evaluating all combinations of control settings.
After the staged search, configurations satisfying all discharge constraints undergo Pareto comparison of energy consumption and total GHG emissions.
The comparison identifies nondominated strategies among the evaluated feasible configurations and makes their energy--emissions trade-offs explicit.
The LLM interprets these results and selects an operator-facing recommendation from the supported action set.

\subsection{Agent tools}\label{sec:2.4}

\subsubsection{Anomaly detection and data preprocessing}\label{sec:2.4.1}

Input datasets were screened using predefined range, the extent of missing data, and statistical-outlier checks.
The severity of identified data-quality issues was evaluated according to their frequency, temporal persistence, and occurrence across multiple variables.
Datasets containing critical issues were withheld from automated processing and flagged for manual inspection.
For the remaining datasets, statistical outliers were treated as missing observations, and missing values were imputed using a predefined time-series procedure before subsequent modelling and analysis.
Detailed screening thresholds, minimum-data requirements, outlier criteria, imputation rules, and implementation settings are provided in Supplementary Section \SIlink{36}{S3}.

\subsubsection{Simulation tool}\label{sec:2.4.2}

\medskip
\noindent\textit{a. Model generation tool}\par\nopagebreak

The model-generation tool is used to construct a plant-specific mechanistic model in Python from a structured configuration workbook.
Its worksheets specify plant layout, operating conditions, model parameters and numerical settings (Table~\ref{tab:workbook}).
The generated model provides the computational basis for calibration and subsequent process simulation within the Automated Digital Twin Generation skill.

\begin{table}[!ht]
  \captionsetup{position=top}
  \caption{Structure and functions of the plant-configuration workbook.}
  \label{tab:workbook}
  \small
  \setlength{\tabcolsep}{4pt}
  \renewcommand{\arraystretch}{1.12}
  \begin{tabularx}{\linewidth}{@{}ll>{\RaggedRight\arraybackslash}p{.28\linewidth}Y@{}}
    \toprule
    \textbf{Worksheet} & \textbf{Status} & \textbf{Main information} & \textbf{Function in model generation} \\
    \midrule
    Tanks & Required & Reactor name, type, dimensions, and aeration settings & Defines the ordered reactor train, calculates reactor volumes, and configures aeration. Supported unit types are anaerobic (AN), anoxic (AX), aerobic (AE), and clarifier (CL). \\
    \addlinespace[3pt]
    Inlet & Required & Influent concentrations and initial state values & Defines influent composition and initial conditions for the model state variables. \\
    \addlinespace[3pt]
    Flow & Required & Sampling interval, influent flow, RAS flow, and SRT/WAS settings & Defines hydraulic inputs, return-sludge operation, sludge wastage, and the model time scale. \\
    \addlinespace[3pt]
    Kinetics & Required & Kinetic, stoichiometric, and gas-transfer parameters & Supplies the parameter values used by the fixed biological reaction network. \\
    \addlinespace[3pt]
    Output & Required & Solver method, relative tolerance, and output directory & Specifies the numerical integration and output settings. \\
    \addlinespace[3pt]
    Sensors & Optional & Sensor names, locations, measured variables, SCADA columns, and fitting method & Maps plant measurements to model variables for data ingestion, calibration, and model evaluation. \\
    \addlinespace[3pt]
    Recycles & Optional & Source, destination, recycle type, flow value, and flow mode & Defines additional internal recycle connections and their flow rates. \\
    \addlinespace[3pt]
    Coupling & Optional & Coupled aerators, interaction coefficient, and upper limit & Represents plant-specific interactions between multiple surface aerators. \\
    \bottomrule
  \end{tabularx}
\end{table}

Entries in the Tanks worksheet define the main serial flow path, while the Recycles worksheet specifies additional recycle connections.
The generator combines the plant-specific configuration with a fixed activated-sludge reaction network containing 13 state variables and 14 biological processes to construct the hydraulic, biological-reaction, aeration, and sludge-wastage terms of the resulting system of ordinary differential equations.
The reaction network follows the ASM framework described by Henze et al.\cite{Henze2000}, with the nitrogen-transformation and N$_2$O pathways adapted from Wan et al.\cite{Wan2019} The kinetic and stoichiometric equations are common to all generated plant models, whereas their parameter values are read from the plant configuration.

For each completely mixed biological reactor $i$, the generated component balances can be expressed compactly as
\[
  V_i \frac{\mathrm{d}\bm{C}_i}{\mathrm{d}t}
  = \bm{F}_i^{\mathrm{hyd}}
  + V_i \bm{N}\bm{\rho}\bigl(\bm{C}_i,\bm{\theta}\bigr)
  + V_i \bm{g}_i\bigl(\bm{C}_i,\bm{u}_i\bigr),
\]
where $V_i$ is the reactor volume, $\bm{C}_i$ is the vector of component concentrations, and $\bm{F}_i^{\mathrm{hyd}}$ is the net component flux arising from the influent, forward flow, return activated sludge, internal recycles, and sludge wastage.
The matrix $\bm{N}$ represents process stoichiometry, $\bm{\rho}$ is the vector of biological process rates, and $\bm{\theta}$ contains the kinetic and stoichiometric parameters.
For aerated reactors, $\bm{g}_i$ contains oxygen-transfer and N$_2$O-stripping terms, and $\bm{u}_i$ represents the corresponding aeration inputs or controller states.
Reactor volumes were calculated from the configured tank dimensions, with constant volume and complete mixing assumed.

The tool translates the workbook configuration into a plant-specific flow network through topology mapping.
Treatment units are represented as nodes, while forward flows and recycle streams are represented as directed edges connecting them.
For each connection, the stream flow rate and component concentrations determine the component mass flow, which contributes an outflow term to the source unit and an inflow term to the receiving unit.
The tool combines these transport terms with predefined bioprocess reaction-rate formulations and modules for aeration, gas transfer and sludge wastage to assemble a coupled system of component mass-balance equations for the entire plant.
The resulting executable model represents both the processes within individual treatment units and their interactions through the flow network.
The complete state definitions, reaction network, hydraulic-coupling rules, configuration schema, unit-specific equations and model-generation algorithm are provided in Supplementary Section \SIlink{37}{S4}.

\medskip
\noindent\textit{b. Calibration tool}\par\nopagebreak

Model parameters were divided into three groups related to oxygen transfer, nitrogen transformation, and N$_2$O formation.
The groups were calibrated sequentially to reduce the number of parameters estimated in each optimisation step.\cite{Brun2002} Oxygen-transfer parameters were first calibrated against measured DO data to determine the volumetric oxygen mass-transfer coefficients ($K_L a$) in the monitored aerobic zones.
With these calibrated parameters retained, nitrogen-conversion parameters, including AOB-, NOB- and denitrification-related coefficients, were estimated using available NH$_4^{+}$, NO$_2^{-}$ and NO$_3^{-}$ observations.
Finally, N$_2$O-pathway parameters were calibrated against measured N$_2$O data.
The calibration plan specified the observation targets and fitting method for each stage, allowing temporal means, spatial concentration profiles or time-resolved measurements to be used according to the available plant data.
Accepted parameter updates were carried forward between stages, while each stage was evaluated using the complete dynamic model to account for interactions among oxygen transfer, nitrogen conversion and N$_2$O formation.
Calibration targets were selected according to plant-specific data availability and could include temporal means of scalar process metrics, spatial concentration profiles across reactors, time-resolved trajectories, or combinations of these observations.
Parameter estimation was performed using differential evolution, a population-based, derivative-free optimisation algorithm, within predefined plant-specific bounds.\cite{Virtanen2020,Storn} Detailed parameter definitions, objective functions, weighting and normalisation procedures, parameter bounds, acceptance criteria, and optimisation settings are provided in Supplementary Section \SIlink{40}{S5}.

\subsubsection{Control simulation tool}\label{sec:2.4.3}

\medskip
\noindent\textit{a. Aeration Control}\par\nopagebreak

Four aeration-control strategies were implemented: ammonium-based feedback control, dissolved-oxygen-based feedback control, intermittent aeration, and continuous aeration.
In all strategies, aeration was manipulated using a dimensionless, reactor-specific multiplier applied to the baseline airflow.
The two feedback strategies used proportional--integral--derivative (PID) control to adjust the multiplier according to deviations from the reactor-specific NH$_4^{+}$ or DO setpoint, whereas the intermittent and continuous strategies applied prescribed periodic or constant aeration schedules without responding to simulated reactor states.
The controller equations, PID parameters, control intervals, aeration limits, schedule parameters, and storm-response override are provided in Supplementary Section \SIlink{42}{S6}.

\medskip
\noindent\textit{b. RAS/SRT control}\par\nopagebreak

RAS and WAS operation was represented using plant-specific configuration modes based on design targets, user-defined scenarios, or measured time series.
WAS flow could be determined from a target SRT, specified as a fixed flow, or supplied dynamically, whereas RAS flow could be defined using an influent-flow ratio, a fixed flow, or a time-varying input.
The resulting flows were incorporated into the hydraulic component balances during model integration.
Detailed formulations, interpolation procedures, unit conversions, and configuration requirements are provided in Supplementary Section \SIlink{44}{S7}.

\subsubsection{Analysis tool}\label{sec:2.4.4}

Energy consumption and GHG emissions were quantified over each simulation horizon using plant-specific process states and operating inputs.
Total energy consumption included aeration, mixing, influent pumping, return activated sludge pumping, and waste activated sludge pumping.
The GHG accounting boundary included direct N$_2$O emissions calculated from the gas-liquid stripping flux represented in the mechanistic model, CH$_4$ emissions estimated using the IPCC emission factor method, and indirect emissions associated with electricity consumption.
Detailed formulations, calculation intervals, equipment assumptions, emission factors, global-warming potentials, and case-specific parameter values are provided in Supplementary Sections \SIlink{45}{S8} and \SIlink{46}{S9}.

\subsection{Study sites and data collection}\label{sec:2.5}

\subsubsection{Study site}\label{sec:2.5.1}

The study used monitoring data from two full-scale wastewater treatment plants in Queensland, Australia, designated WWTP-A and WWTP-B.
WWTP-A has a design capacity of 30~ML d$^{-1}$ and utilizes a five-stage Bardenpho process.
Biological treatment is carried out in parallel trains with a 12-tank configuration incorporating anaerobic, anoxic, aerobic, post-anoxic, and re-aeration zones.
One representative treatment train was selected for monitoring.
WWTP-B is designed to treat 20~ML/d.
Its biological nutrient removal system comprises six parallel basins followed by secondary clarification.
Each basin contains an anoxic zone (Tank 1) and an aerobic zone divided into two compartments (Tanks 2 and 3), where aeration is provided by mechanical surface aerators.
Monitoring was conducted primarily in one representative basin.

\subsubsection{Datasets}\label{sec:2.5.2}

Two datasets were used to evaluate the proposed modelling framework.

Dataset A comprised 15-min SCADA records collected at WWTP-A from 30 September to 30 November 2025.
The monitored variables included influent and waste-sludge flow rates, RAS pump flows, internal-recycle pump speeds, airflow rates and dissolved oxygen concentrations in aeration cells 1--3, reaeration-cell airflow and dissolved oxygen, pH, temperature, ammonia, nitrate and dissolved N$_2$O.
The dataset was used to generate and calibrate the plant-specific digital twin and to assess disturbance diagnosis and corrective control.

Dataset B comprised 15-min SCADA records collected at WWTP-B from 25 May to 5 July 2024.
The variables used in the analysis included influent flow rate, aeration inputs for aeration tanks 1 and 2, dissolved oxygen, effluent NH$_4^{+}$-N and NO$_3^{-}$-N concentrations, and dissolved N$_2$O.
An initial 20-day period was used to generate and calibrate the plant-specific digital twin, while operational optimisation was conducted over a 40-day period starting from the same date.

\section{Results and Discussion}\label{sec:3}

\subsection{Automated digital twin generation and calibration}\label{sec:3.1}

\begin{figure}[p]
  \centering
  \includegraphics[width=\linewidth,height=.68\textheight,keepaspectratio]{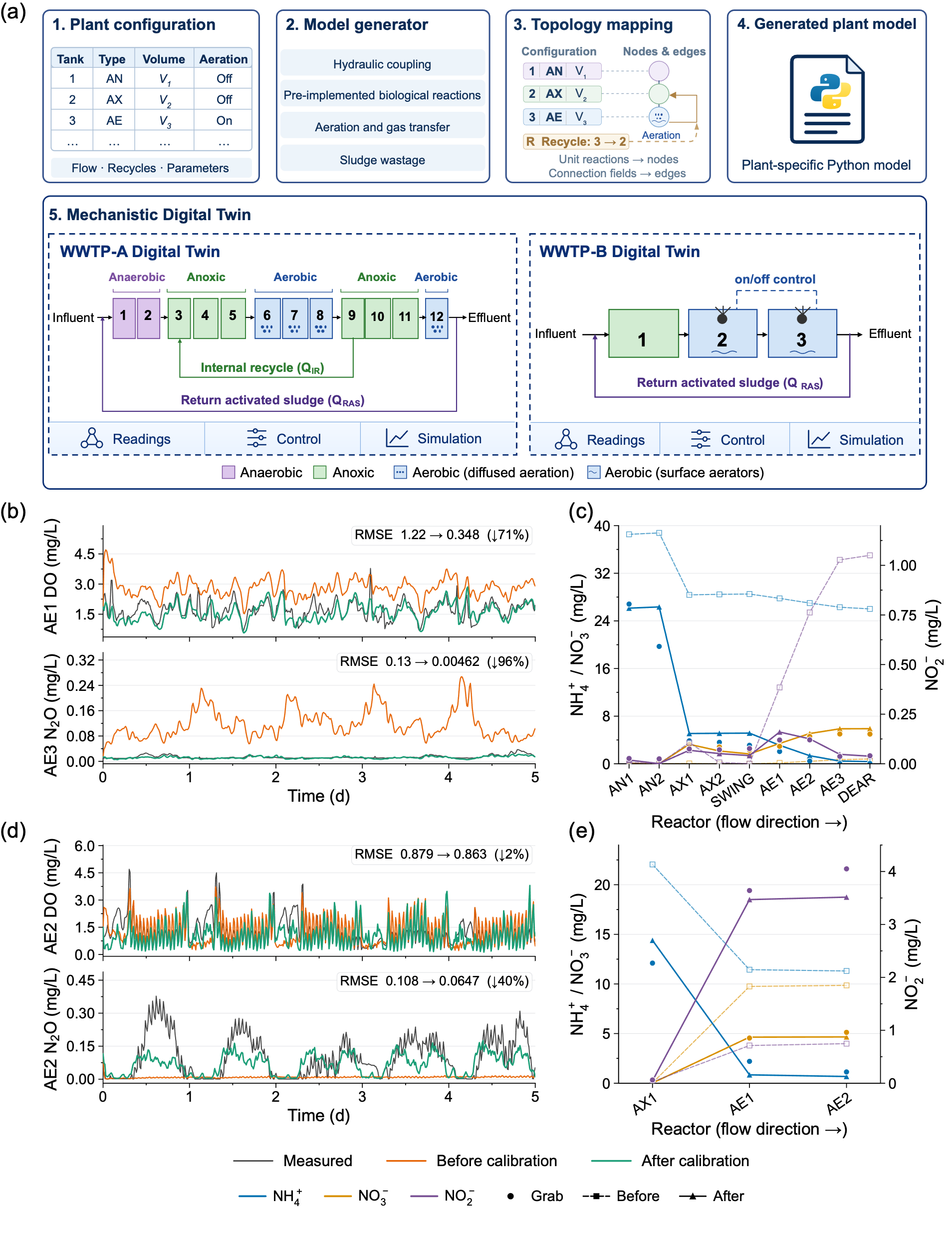}
  \caption{Generation and calibration of plant-specific mechanistic wastewater-treatment models. \textbf{(a)} Configuration-driven generation of plant-specific mechanistic digital twins.
The model generator integrates plant configuration data with pre-implemented biological reactions, hydraulic coupling, aeration and gas transfer, and sludge wastage.
Topology mapping translates reactor units and flow connections into nodes and edges to generate plant-specific Python models, which are calibrated using historical operating data to establish digital twins of WWTP-A and WWTP-B.
The block flow diagrams show the corresponding reactor configurations, recycle streams and aeration systems. \textbf{(b)} Measured and simulated dissolved-oxygen (DO) and N$_2$O trajectories for WWTP-A before and after calibration. \textbf{(c)} Measured and simulated spatial profiles of NH$_4^{+}$, NO$_3^{-}$ and NO$_2^{-}$ across WWTP-A. \textbf{(d)} Measured and simulated DO and N$_2$O trajectories for WWTP-B before and after calibration. \textbf{(e)} Corresponding nitrogen-species profiles across WWTP-B.
Time-series observations are shown in black, with simulations before and after calibration shown in orange and green, respectively.
For the spatial profiles, colours distinguish nitrogen species, while circles, dashed lines with squares and solid lines with triangles denote grab-sample measurements, simulations before calibration and simulations after calibration, respectively.}
  \label{fig:2}
\end{figure}

The Automated Digital Twin Generation skill translated plant configuration data into executable mechanistic models for both WWTPs through the model-generation tool (Figure~\ref{fig:2}a).
The generated models captured differences in reactor layout, hydraulic connectivity and aeration systems while retaining the same biological reaction formulation.
Although the two plants differed substantially in process layout and control strategy, models for both systems were generated using the same configuration-based workflow, without requiring a separate model-building procedure for each plant.
Separating process topology from reaction kinetics allowed a common mechanistic tool to represent heterogeneous treatment systems while preserving a physically consistent basis for subsequent simulation, diagnosis and control.
The generated models captured the structural differences between the two plants, but initial simulations using literature-derived parameter values showed substantial discrepancies from observations (Figure~\ref{fig:2}b \& \ref{fig:2}d).
Transferring the common reaction formulation to a new plant required not only specifying its layout and hydraulic connections but also adjusting the parameters governing oxygen transfer and biological transformations.

At WWTP-A, the model using literature-derived biological kinetic parameters, while retaining the plant-calibrated oxygen-transfer parameters, substantially overpredicted NH$_4^{+}$-N and failed to reproduce the near-complete nitrite oxidation observed along the reactor train (Figure~\ref{fig:2}c).
Following calibration of the biological kinetic parameters against plant observations, the simulated concentration profiles agreed more closely with the measurements, with RMSEs for NH$_4^{+}$-N, NO$_3^{-}$-N, NO$_2^{-}$-N and N$_2$O-N decreasing from 23.8 to 2.5, 3.1 to 0.6, 0.5 to 0.02 and 0.130 to 0.0046~mg/L, respectively.
In particular, the calibrated model more closely reproduced the low residual NH$_4^{+}$-N and near-complete nitrification observed in the downstream aerobic zones.
In contrast, WWTP-B exhibited persistent nitrite accumulation of 3.6--4.1~mg/L in the aerated zones, a feature that was poorly captured by the literature-based kinetic parameters but was better represented after calibration.
RMSEs for NH$_4^{+}$-N, NO$_3^{-}$-N, NO$_2^{-}$-N and N$_2$O-N decreased from 9.8 to 1.6, 4.1 to 0.3, 2.5 to 0.3 and 0.11 to 0.06~mg/L, respectively.
These parameter adjustments better reflected the plant-specific biokinetics.
The agent-generated report, including calibration results for both WWTPs, is provided in Supplementary Information, Sections \SIlink{47}{S10.1} and \SIlink{60}{S10.2}.

The numerical consistency of the generated model was assessed against an independently constructed AquaSim implementation of the same 12-reactor configuration (WWTP-A).
As shown in Figures \SIlink{95}{S1}--\SIlink{98}{S4}, the two implementations produced closely matching 24-h trajectories across the reactor train for NH$_4^{+}$-N, NO$_3^{-}$-N, NO$_2^{-}$-N and dissolved oxygen, with $R^2$ values of 0.9996, 0.994, 0.984 and 0.945.
Residual differences were confined mainly to periods of steep concentration change and aeration switching.
The close agreement with the independently constructed AquaSim model supported the numerical reliability of the generated mechanistic model under the tested conditions and its use as a simulation tool within the agent framework.

Clearly, the Automated Digital Twin Generation skill can construct plant-specific mechanistic models and calibrate their parameters to improve agreement with observed process behaviour.
Model construction establishes the physical representation of the treatment system, while calibration adapts its simulated behaviour to the target plant.

\subsection{Inflow disturbance diagnosis links loading stress to corrective aeration control}\label{sec:3.2}

\begin{figure}[!htbp]
  \centering
  \includegraphics[width=\linewidth,height=.60\textheight,keepaspectratio]{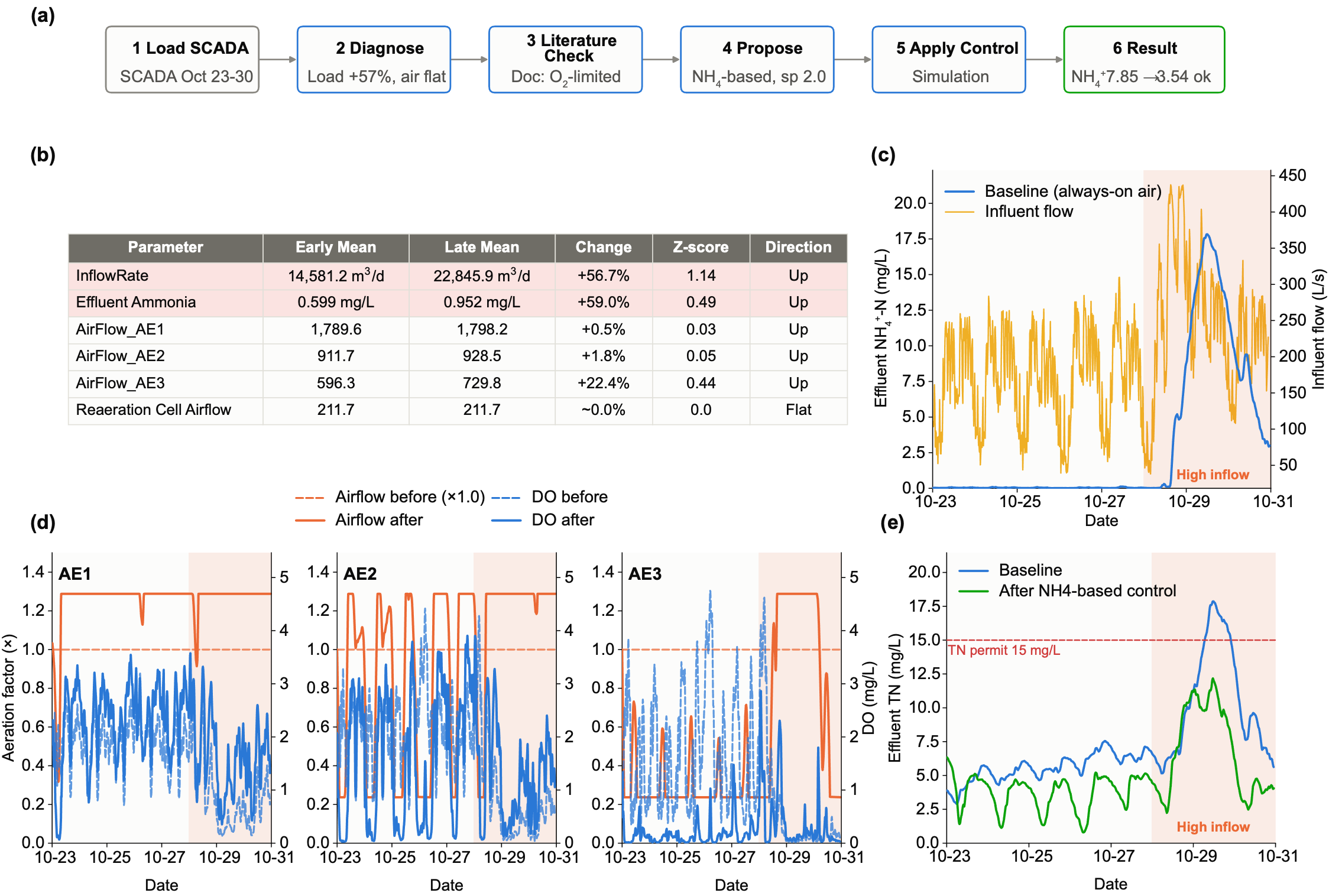}
  \caption{Agent-guided diagnosis and corrective aeration control under a wet-weather influent disturbance. \textbf{(a)} Closed-loop workflow executed by the agent system: SCADA data ingestion, automated diagnosis, retrieval-augmented literature review, remediation proposal, simulated control application, and compliance verification. \textbf{(b)} Diagnostic comparison of early- versus late-window mean values for influent flow, effluent ammonia and zone-specific airflows, showing a disproportionate aeration response relative to the increase in hydraulic and ammonia loading. \textbf{(c)} Effluent NH$_4^{+}$-N and influent flow trajectories under baseline operation, highlighting ammonia excursions coinciding with high-inflow periods and permit exceedance. \textbf{(d)} Zone-specific aeration factor and DO before and after remediation for AE1, AE2 and AE3, illustrating the redistribution of aeration achieved by ammonia-based control. \textbf{(e)} Effluent total nitrogen trajectory under baseline operation versus the applied NH$_4$-based aeration control, relative to the regulatory total nitrogen guideline, demonstrating restored compliance during the high-inflow period.}
  \label{fig:3}
\end{figure}

The linked Diagnosis and Control skills were applied to a wet-weather disturbance at WWTP-A to evaluate event-responsive decision support (Figure~\ref{fig:3}a).
The Diagnosis skill invoked anomaly-detection and trend-analysis tools to examine SCADA records for abnormalities and coordinated process changes.
Early-to-late-window mean influent flow increased by 56.7\%, while mean effluent NH$_4^{+}$-N increased by 59.0\% (Figure~\ref{fig:3}b).
Relative to the baseline, airflow increased by 0.5\%, 1.8\% and 22.4\% in AE1, AE2 and AE3, respectively, while remaining essentially unchanged in the reaeration cells.
These tool outputs provided the process evidence for investigating the disturbance.

The Diagnosis skill combined these findings with plant-specific diagnostic knowledge retrieved from the plant configuration to constrain candidate causes and prioritise subsequent actions.
The LLM assessed the candidate causes against the multivariable evidence and their consistency with plausible process mechanisms.
A load--aeration mismatch was identified as the most plausible explanation: the increased hydraulic loading was accompanied by a comparatively limited aeration response and deteriorating ammonium removal.
This working diagnosis linked the disturbance to potential oxygen limitation and reduced nitrification capacity, directing subsequent evaluation towards aeration adjustment (Supplementary Information, Section \SIlink{86}{S10.4}).

The working diagnosis guided a targeted query through the RAG module to the indexed wastewater literature and best-practice knowledge base.
Retrieved engineering evidence supported increased aeration as the primary corrective response, with RAS and SRT adjustments retained as contingencies if increasing aeration did not sufficiently improve ammonium removal.
The Control skill used the mechanistic simulation tool and plant-specific digital twin to predict performance under the existing operating strategy.
Effluent NH$_4^{+}$-N was predicted to peak at 17.9~mg/L during the high-inflow period (Figure~\ref{fig:3}c).
In response, the agent selected NH$_4^{+}$-based feedback control with a setpoint of 2.0~mg/L, within the user-specified range in the plant configuration.
The strategy was implemented in the model through the aeration-control tool, and the simulation was rerun to assess its effect on effluent NH$_4^{+}$-N.

Comparison of the baseline and intervention simulations showed how aeration demand was redistributed across the aerobic zones as the disturbance developed (Figure~\ref{fig:3}d).
Under the baseline operating strategy, AE1 carried most of the aeration demand and remained near its upper operating level, while aeration intensities in AE2 and AE3 were lower than in AE1.
After switching to NH$_4^{+}$-based feedback control with a setpoint of 2.0~mg/L, aeration in the downstream zones was progressively increased.
Mean simulated effluent NH$_4^{+}$-N decreased from 7.9 to 3.5~mg/L, accompanied by reductions in mean TN from 10.3 to 6.8~mg/L and COD from 3.2 to 1.4~mg/L.
The controlled TN trajectory remained below the 15~mg/L limit during the high-inflow period, whereas the baseline trajectory exceeded this threshold (Figure~\ref{fig:3}e).

This case demonstrates how the framework connected diagnostic analysis with executable control evaluation.
Diagnostic tools supplied process evidence, plant-specific knowledge constrained its interpretation, and the RAG module supported intervention selection.
By organising control-tool calls and mechanistic simulations, the Control skill developed a recommendation specifying the control mode and setpoint.
Moreover, the predicted treatment improvements provided a quantitative basis for operator review before implementation.

\subsection{Agent-guided multi-objective reasoning reveals low-emission operating pathways}\label{sec:3.3}

\begin{figure}[!htbp]
  \centering
  \includegraphics[width=\linewidth,height=.60\textheight,keepaspectratio]{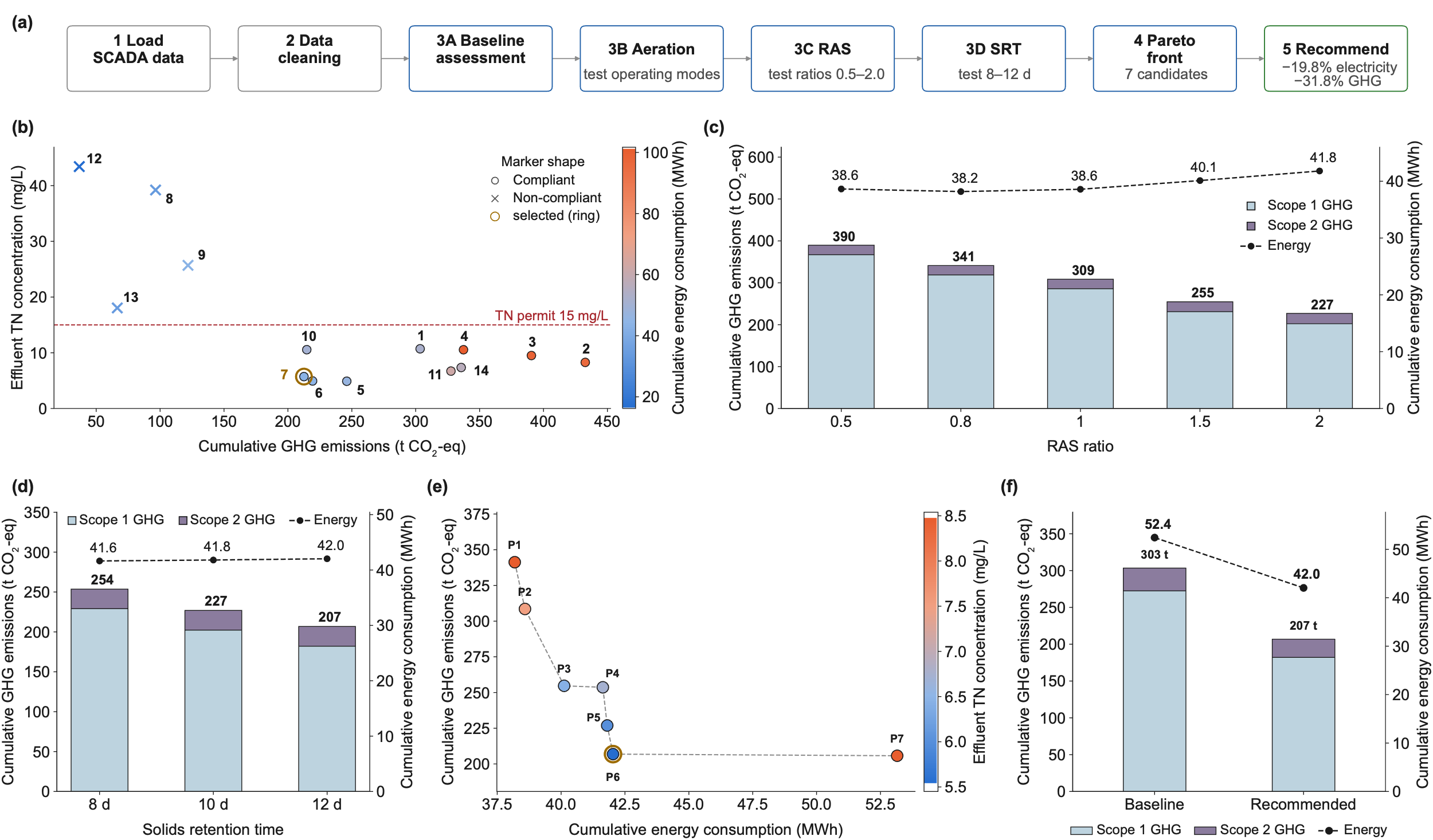}
  \caption{Optimal multi-objective control at WWTP-B. \textbf{(a)} Workflow comprising baseline assessment, sequential aeration, RAS and SRT evaluation, Pareto comparison and final recommendation. \textbf{(b)} Aeration screening across candidate strategies and operating intensities: baseline (1); DO setpoints of 1.32, 1.50, and 1.68~mg/L (2-4); NH$_4^{+}$-based setpoints of 2.17, 2.80, and 3.33~mg~N/L (5-7); intermittent aeration with aerated fractions of 0.3, 0.6, and 0.8 (6-h cycle; 8-10); and continuous aeration at relative intensities of 0.3, 0.6, 0.8, and 0.9 (11-14). \textbf{(c)} Energy and GHG responses to RAS adjustment with aeration fixed at 0.8. \textbf{(d)} Energy and GHG responses to SRT adjustment with aeration fixed at 0.8 and RAS at 2.0. \textbf{(e)} Pareto comparison of compliant configurations generated during the staged search.
P1-P6 use NH$_4^{+}$-based aeration control at a setpoint of 4.5~mg~N/L: P1, RAS 0.8, SRT 10~d; P2, RAS 1.0, SRT 10~d; P3, RAS 1.5, SRT 10~d; P4, RAS 2.0, SRT 8~d; P5, RAS 2.0, SRT 10~d; P6, RAS 2.0, SRT 12~d (recommended); P7, intermittent aeration with an aerated fraction of 0.6 and a 3-h cycle (lowest GHG). \textbf{(f)} Comparison of baseline and recommended operation in terms of energy demand and Scope 1 and Scope 2 GHG emissions.}
  \label{fig:4}
\end{figure}

At WWTP-B, the Optimisation skill was demonstrated to coordinate control, simulation and performance-assessment tools to evaluate opportunities for reducing energy consumption and GHG emissions while maintaining effluent compliance (Figure~\ref{fig:4}a).
The mechanistic simulation tool established a baseline under the existing operating strategy, with simulated effluent TN and COD concentrations of 10.7 and 2.9~mg/L, respectively.
The energy-consumption and carbon-footprint tools estimated baseline demand of 52,420.7~kWh and total emissions of 303,458.3~kg~CO$_2$-eq over the 40-day simulation period.
Baseline operation was classified as compliant under the configured assessment criteria, so the task focused on improving environmental performance.
Baseline process indicators and plant-specific operating guidance informed candidate evaluation across aeration, RAS and SRT within the configured operating ranges.

The skill first invoked the aeration-control tool to evaluate DO-setpoint control, NH$_4^{+}$-based feedback control, intermittent aeration and continuous aeration at different operating intensities (Figure~\ref{fig:4}b).
Each candidate was evaluated through mechanistic simulation, compliance checking and calculation of energy consumption and GHG emissions.
Lower aeration generally reduced energy use and sometimes also lowered GHG emissions.
However, some strategies led to effluent TN or COD concentrations above the specified limits.
Among the aeration strategies that met the configured effluent TN and COD criteria, NH$_4^{+}$-based control at a setpoint of 4.5~mg/L offered offered the lowest electricity consumption (43,170.4~kWh, 17.6\% below the baseline) and was therefore carried forward as the fixed aeration setting for the RAS search.

With aeration NH$_4^{+}$-based aeration control (setpoint 4.5~mg/L) carried forward, the RAS-control tool evaluated changes in return-sludge operation, revealing opposing energy and emissions responses (Figure~\ref{fig:4}c).
At a RAS ratio of 0.8, energy consumption was lowest among the RAS settings at 38,184.8~kWh, but total GHG emissions reached 341,262.8~kg~CO$_2$-eq, exceeding baseline emissions by 12.5\%.
Increasing the RAS ratio to 2.0 raised energy consumption to 41,804.6~kWh while reducing total GHG emissions to 226,921.7~kg~CO$_2$-eq and increasing the TN compliance margin.
The lower-energy setting therefore did not provide the lowest-emission outcome.
The simulation and assessment tools quantified a trade-off between pumping demand and process emissions that could not be resolved from energy consumption alone.

The selected NH$_4^{+}$-based aeration control (setpoint 4.5 mgL) and RAS ratio of 2.0 were then retained while the SRT-control tool evaluated candidate retention times (Figure~\ref{fig:4}d).
Increasing SRT from 8 to 12~d reduced total GHG emissions from 253,659.49 to 206,861.65~kg~CO$_2$-eq.
Process emissions decreased from 229,096.10 to 182,063.04~kg~CO$_2$-eq, while TN and COD continued to satisfy the configured assessment criteria.
These outputs expanded the set of feasible strategies available for comparison, including configurations offering deeper emissions reductions.

The Optimisation skill assembled five configurations (P1-P7) that passed the discharge checks for Pareto comparison, and the LLM interpreted their energy-GHG trade-offs (Figure~\ref{fig:4}e).
The agent recommended P6 for operator review as the knee point of the Pareto front, beyond which further GHG reductions require increasingly large energy increases.
P6 used NH$_4^{+}$-based aeration control at a setpoint of 4.5~mg~N/L, a RAS ratio of 2.0 and an SRT of 12~d.
The recommended configuration reduced energy consumption by 19.8\% to 42,031.5~kWh and total GHG emissions by 31.8\% to 206,861.7~kg~CO$_2$-eq relative to baseline.
N$_2$O-dominated process emissions decreased by 31.8\%, compared with a 19.8\% reduction in electricity-related emissions (Figure~\ref{fig:4}f).
Effluent NH$_4^{+}$-N increased from 0.47 to 4.5~mg/L, while TN and COD remained compliant under the assessment criteria.

This case shows how the framework used plant simulations to evaluate operating strategies against an environmental management objective.
The comparison clarified the trade-offs between energy savings and GHG reductions, with only configurations meeting effluent limits considered for recommendation.
The agent presented a recommended configuration and a lower-emission alternative, allowing operators to weigh these trade-offs according to their management priorities (Supplementary Information, Section \SIlink{72}{S10.3}).

\subsection{From mechanistic simulation to agentic operational intelligence}\label{sec:3.4}

Over the past three decades, mechanistic process modelling has evolved from a tool for wastewater treatment design and performance prediction to a foundation for digital twins, advanced process control and operational optimisation.
Despite these advances, the translation of operational problems into model-based investigations and actionable strategies has remained largely dependent on human expertise.
To our knowledge, this is the first AI agent-supported WWTP operation framework to integrate automated generation of plant-specific mechanistic models with engineering knowledge retrieval and executable skills for diagnosis, control evaluation and environmental optimisation.
Previous studies have demonstrated knowledge-based engineering assistance\cite{Zhai2026} and agent-supported model calibration.\cite{Wang2026b,Wang2026c} The proposed framework expands and connects these capabilities within an operational workflow, allowing evidence generated during an investigation to inform subsequent analyses and intervention assessment.
This represents an important advancement towards agentic operational intelligence, enabling AI agents to undertake engineering investigations and develop quantitatively supported operational recommendations under human supervision.

The integration gives domain knowledge complementary roles in reasoning and execution.
Retrieved engineering knowledge informs the interpretation of process behaviour and the identification of plausible interventions.
Mechanistic models provide a quantitative representation of the target plant, while operational skills encode procedures for applying the available tools like human expert does.
LLM agents connect these resources by interpreting requests, organising analyses and assessing returned evidence.
This combination grounds task execution in wastewater engineering expertise while retaining flexibility in how operational questions are investigated.

Automated model generation strengthens this framework by providing the agents with a representation of the plant to which their reasoning applies.
Configuration data establish the treatment layout and hydraulic connections, while physically plausible calibration aligns simulated behaviour with local observations.
Automated calibration enables this module to rapidly adapt to shifts in microbial activities.
Operational questions can consequently be evaluated within the plant's own configuration and constraints.
The skill layer then supplies the procedures needed to use this representation for particular tasks, making engineering expertise available in a reusable form.
These elements together provide a systematic fundation for adapting the framework across facilities through the provision of plant-specific context.

For control and optimisation, the framework complements established numerical approaches\cite{Stentoft2021,Sweetapple2014,Debel2025,Behera2015,Lu2024,Lu2025} by coordinating their application around an operational problem.
Engineering interpretation informs which interventions require evaluation, simulation tools quantify their predicted consequences, and assessment criteria determine which configurations are retained for comparison.
The agents organise these steps and explain the resulting choices for operator review.
This makes the relationship between the operational objective, the evaluated actions and the recommendation explicit.
Collectively, this work marks an important step in the evolution of wastewater process modelling from mechanistic simulation towards agentic operational intelligence.
By enabling AI agents to formulate, execute and interpret plant-specific engineering investigations, the proposed framework opens new opportunities for translating decades of advances in wastewater process modelling into adaptive and sustainable treatment operation.

\subsection{Implications and future development}\label{sec:3.5}

The framework provides a foundation for agent-supported digital twin applications in routine wastewater treatment management.
The specialist expertise and manual coordination needed to translate complex model outputs into operating decisions have been limiting the practical use of digital twin systems.\cite{Ruiz2023} By connecting operator questions with plant data and executable analyses, the framework could make specialised modelling capabilities more accessible to operating teams.
Recommendations are accompanied by the evidence and predicted outcomes needed for review, giving operators a clearer basis for assessing proposed changes.
This could support better wastewater treatment control that is critical to addressing the expanding requirements of effluent compliance, energy efficiency and emissions reduction.\cite{Duarte2024}

A key application is evaluating interventions before they are introduced at full scale.
During a disturbance, plant-specific simulations can help operators investigate plausible causes and compare corrective actions.\cite{Ruiz2023} For planning, they can reveal how alternative strategies affect treatment performance and environmental outcomes.
The two examples presented above illustrate these complementary uses and highlight the importance of examining transitional behaviour alongside the expected outcomes.
Incorporating these functions into an agent-assisted digital twin could provide a shared basis for operational decisions, with management priorities guiding the selection among feasible alternatives.
With ongoing access to plant measurement data and regular model updating, the framework could further support near real-time supervision.
Agents could investigate emerging abnormalities and evaluate adjustments as operating conditions change, with decision frequency matched to process timescales and computational capacity.

The framework is designed for application across WWTPs by incorporating each plant's configuration, operating data and constraints.
This allows the same modelling tools and operational skills to be reused across facilities while adapting their application to local conditions.
The skill library can also be expanded as required to address additional operational needs, including chemical dosing, sludge management or resource recovery.
In addition, hybrid models could complement the mechanistic architecture where persistent prediction errors occur.
This flexibility could broaden access to digital twin applications, particularly at facilities with limited modelling expertise, provided that suitable plant information and monitoring data are available.

It should be noted that the present proof-of-concept study used historical observations and simulated interventions.
Broader transfer across treatment configurations, disturbances and operating regimes remains to be established.
The outcome accuracy depends largely on data quality and model reliability.
The staged optimisation search also compares evaluated configurations without guaranteeing a global optimum.
Task flexibility is constrained by the available tools, implemented skills, and configured diagnostic guidance.
These tool libraries can be expanded with new needs.
Inclusion of an uncertainty assessment component could help distinguish well-supported recommendations from those requiring further measurements or expert investigation.\cite{Hvala2020} These future developments would advance the framework towards broader WWTP application resulting in more adaptive, sustainabale wastewater treatment.

\section*{Associated Content}

\subsection*{Data Availability}

The code and data of this work can be found at \url{https://github.com/SenyuanGu/Smart-Water-Agent}

\subsection*{Supporting Information}

\SIlink{1}{The Supporting Information is provided at the end of this manuscript.}

Agent orchestration, process data management, and engineering literature retrieval (\SIlink{2}{Section 1}: \SIlink{3}{Table S1}); system prompts and task-routing templates (\SIlink{4}{Section 2}); SCADA data quality control and preprocessing (\SIlink{36}{Section 3}); construction of the mechanistic ASM-N model and its biochemical and kinetic parameters (\SIlink{37}{Section 4}: \SIlink{37}{Table S2}); mechanistic model calibration and supported calibration inputs (\SIlink{40}{Section 5}: \SIlink{40}{Table S3}); aeration control strategies implemented in the simulation framework (\SIlink{42}{Section 6}: \SIlink{42}{Table S4}); control of solids retention time, waste activated sludge, and return activated sludge in simulation (\SIlink{44}{Section 7}: \SIlink{44}{Table S5}); methods and assumptions for calculating energy consumption (\SIlink{45}{Section 8}: \SIlink{45}{Table S6}); accounting for direct process and indirect electricity-related greenhouse gas emissions (\SIlink{46}{Section 9}: \SIlink{46}{Table S7}); agent technical reports (\SIlink{47}{Section 10}); verification of the Python implementation against AquaSim using simulated ammonium, nitrate, nitrite, and dissolved oxygen profiles (\SIlink{95}{Section 11}: Figures \SIlink{95}{S1}--\SIlink{98}{S4}).

\section*{Author Information}

\subsection*{Corresponding Author}

\noindent\textbf{Haoran Duan} -- Department of Civil Engineering, The University of Hong Kong, Pokfulam, Hong Kong SAR, China

\subsection*{Authors}

\noindent\textbf{Senyuan Gu} -- UNSW Water Research Centre, School of Civil and Environmental Engineering, The University of New South Wales, Sydney, NSW 2052, Australia; Department of Civil Engineering, The University of Hong Kong, Pokfulam, Hong Kong SAR, China

\noindent\textbf{Ruihong Qiu} -- School of Information Technology and Electrical Engineering, The University of Queensland, Brisbane, QLD 4072, Australia

\noindent\textbf{Mudi Zhai} -- UNSW Water Research Centre, School of Civil and Environmental Engineering, The University of New South Wales, Sydney, NSW 2052, Australia

\noindent\textbf{Jiaying Li} -- School of Civil Engineering, Faculty of Engineering, The University of Sydney, Sydney, New South Wales, Australia

\noindent\textbf{Qixiang Zhu} -- UNSW Water Research Centre, School of Civil and Environmental Engineering, The University of New South Wales, Sydney, NSW 2052, Australia

\noindent\textbf{Qingyun Zeng} -- Microsoft Copilot Studio AI, Redmond, WA 98052, United States; Departments of Mathematics \& Department of Computer and Information Science, University of Pennsylvania, Philadelphia, PA 19104, United States

\noindent\textbf{Jaswinder Manjeet Singh} -- Gold Coast City Council, Southport, QLD 4215, Australia

\noindent\textbf{Ziping Wu} -- Department of Civil Engineering, The University of Hong Kong, Pokfulam, Hong Kong SAR, China

\noindent\textbf{Bing-Jie Ni} -- UNSW Water Research Centre, School of Civil and Environmental Engineering, The University of New South Wales, Sydney, NSW 2052, Australia

\noindent\textbf{T. David Waite} -- UNSW Water Research Centre, School of Civil and Environmental Engineering, The University of New South Wales, Sydney, NSW 2052, Australia; UNSW Centre for Transformational Environmental Technologies, Yixing, Jiangsu Province 214206, P. R. China

\subsection*{Notes}

The authors declare no competing financial interests.

\section*{Acknowledgements}

This study was funded by the Australian Research Council (ARC) through an Industry Fellowship project (IE230100422) awarded to Haoran Duan.
Senyuan Gu acknowledges scholarship support from the China Scholarship Council (CSC).
Haoran Duan also acknowledges support from the Hong Kong Research Grants Council (RGC) through the Early Career Scheme (27213626).
Jiaying Li is the recipient of an ARC Discovery Early Career Researcher Award (DECRA; DE250101422) and a University of Sydney Horizon Fellowship.
Ruihong Qiu acknowledges support from the ARC through a DECRA (DE250100919).
Bing-Jie Ni and Haoran Duan acknowledge support from the ARC through projects LP240200633 and DP260101010.
Computational experiments were performed on the Katana compute cluster at UNSW Sydney (DOI: 10.26190/669X-A286).


\clearpage
\setcounter{page}{1}
\renewcommand{\thepage}{S\arabic{page}}
\bookmark[level=0,dest=SI.1]{Supporting Information}
\bookmark[level=1,dest=SI.2]{1. Agent orchestration, data management and literature retrieval}
\bookmark[level=1,dest=SI.4]{2. System prompts and templates}
\bookmark[level=1,dest=SI.36]{3. SCADA data quality control and preprocessing}
\bookmark[level=1,dest=SI.37]{4. Mechanistic model generation}
\bookmark[level=1,dest=SI.40]{5. Mechanistic model calibration}
\bookmark[level=1,dest=SI.42]{6. Aeration control}
\bookmark[level=1,dest=SI.44]{7. SRT control}
\bookmark[level=1,dest=SI.45]{8. Energy consumption}
\bookmark[level=1,dest=SI.46]{9. Greenhouse gas emissions}
\bookmark[level=1,dest=SI.47]{10. Agent technical reports}
\bookmark[level=2,dest=SI.47]{S10.1 WWTP-A onboarding and calibration}
\bookmark[level=2,dest=SI.60]{S10.2 WWTP-B onboarding and calibration}
\bookmark[level=2,dest=SI.72]{S10.3 WWTP-B optimisation}
\bookmark[level=2,dest=SI.86]{S10.4 WWTP-A wet-weather diagnosis and control}
\bookmark[level=1,dest=SI.95]{11. Verification against AquaSim}
\bookmark[level=1,dest=SI.98]{Supporting Information references}
\newcommand{\SIannotations}{%
  \setlength{\unitlength}{1bp}%
  \ifnum\value{page}=37\relax
    \put(120.14,560.01){\SIlink{98}{\phantom{\rule{8.14bp}{9.61bp}}}}%
    \put(517.72,560.01){\SIlink{98}{\phantom{\rule{8.14bp}{9.61bp}}}}%
  \fi
  \ifnum\value{page}=40\relax
    \put(387.07,696.13){\SIlink{98}{\phantom{\rule{8.14bp}{9.61bp}}}}%
    \put(424.53,299.70){\SIlink{98}{\phantom{\rule{8.14bp}{9.61bp}}}}%
    \put(222.89,288.07){\SIlink{98}{\phantom{\rule{8.14bp}{9.61bp}}}}%
  \fi
  \ifnum\value{page}=45\relax
    \put(139.15,430.65){\SIlink{98}{\phantom{\rule{8.14bp}{9.61bp}}}}%
  \fi
  \ifnum\value{page}=46\relax
    \put(472.27,347.35){\SIlink{98}{\phantom{\rule{8.14bp}{9.61bp}}}}%
    \put(283.20,200.30){\SIlink{99}{\phantom{\rule{8.14bp}{9.61bp}}}}%
  \fi
  \ifnum\value{page}=98\relax
    \put(387.85,298.36){\href{https://doi.org/10.1038/s41592-019-0686-2}{\phantom{\rule{139.63bp}{13.73bp}}}}%
    \put(86.70,286.73){\href{https://doi.org/10.1038/s41592-019-0686-2}{\phantom{\rule{46.18bp}{13.73bp}}}}%
    \put(86.70,257.66){\href{https://doi.org/10.1137/S1064827594276424}{\phantom{\rule{187.99bp}{13.73bp}}}}%
    \put(502.87,228.58){\href{https://doi.org/10.1016/S0043-1354(02)00104-5}{\phantom{\rule{24.83bp}{13.73bp}}}}%
    \put(85.73,216.96){\href{https://doi.org/10.1016/S0043-1354(02)00104-5}{\phantom{\rule{178.13bp}{13.73bp}}}}%
    \put(181.99,158.81){\href{https://doi.org/10.1061/(ASCE)0733-9429(2009)135:1(38)}{\phantom{\rule{247.57bp}{13.73bp}}}}%
  \fi
  \ifnum\value{page}=99\relax
    \put(264.93,614.22){\href{https://doi.org/10.1017/9781009157896.009}{\phantom{\rule{185.30bp}{13.73bp}}}}%
  \fi
}



\section*{Supplementary material}

# Section 1: Agent orchestration data management and literature retrieval

## S1.1 Computational implementation of the agent workflow

The conceptual architecture and responsibilities of the orchestrator, working agent and report agent are described in Sections 2.1 and 2.2 of the main text. Here, we provide the computational implementation details required to reproduce the agent workflow.

The workflow was implemented as a directed state graph using LangGraph. It contained four executable nodes named analysis, worker, skill_exec and reporter. The skill_exec node represented a specialised execution pathway within the working-agent role rather than an additional conceptual agent. The analysis node routed each task to either the worker node for atomic tool execution, the skill-execution node for a domain-level workflow, or the reporter node for finalisation. Both execution nodes returned their results to the analysis node, enabling iterative planning, simulation and evaluation.

The orchestrator and report agent used the OpenAI gpt-5.5 model through the LangChain ChatOpenAI interface. The model was configured with a temperature of 1.0, and no explicit language-model sampling seed was specified. The language model was used to interpret the operator request, select supported skills or tools, interpret returned results and generate the final report. The LLM did not directly perform these quantitative calculations; instead, it invoked the mechanistic simulator and dedicated assessment tools to calculate treatment performance, energy consumption and greenhouse-gas emissions.

At each iteration, the orchestrator received the operator query, active plant context, recent execution results, available data references, previous action records and retrieved literature evidence, where available. The system prompt defined the available skills and tools, their routing priority, required input references, execution constraints and workflow-termination conditions. Plant-specific operating constraints, permit limits and available control actions were dynamically added to the prompt from the active plant configuration.

Information was exchanged between the orchestrator and the execution nodes in JSON format, including the selected route, requested actions, input arguments and returned results. In each iteration, the orchestrator selected either a predefined domain-level skill or a dynamically composed tool workflow. The predefined skills represented structured workflows for recurring tasks such as localisation, diagnosis, control and optimisation. For tasks not covered by an existing skill, the orchestrator could select and sequence individual tools on demand. These two execution routes were not mixed within the same execution batch. After the selected skill or tool had been executed, its results were returned to the shared state. The orchestrator then assessed whether the task objective, operational constraints and relevant compliance criteria had been satisfied. If the result was unsatisfactory, the orchestrator selected a revised action and initiated another execution cycle. If the result was considered satisfactory, it returned a FINALIZE decision and passed the accumulated results to the report agent.

The JSON-formatted response was converted into an internal decision record, while tool arguments were checked against the corresponding input schemas before execution. Messages that could not be interpreted as a valid decision were recorded and were not executed. The workflow also terminated when the maximum of ten planning iterations was reached. An exact-repeat safeguard prevented a previously successful skill or tool from being executed again with identical arguments.

## S1.2 Management of large process datasets

Large tabular datasets are managed separately from the LangGraph state through a process-level DataManager (local database). When a data-loading, cleaning, control, or simulation operation produces a pandas DataFrame, the manager stores a copy of the DataFrame in an in-memory dictionary and assigns it a monotonically increasing identifier, such as df_1. Each entry also records a description, creation timestamp, and table dimensions. The LangGraph state therefore carries only the identifier and compact numerical summaries, rather than the complete DataFrame. Two reference types distinguish the direction of data flow: input_data_ref identifies model inputs, such as loaded or cleaned SCADA data, whereas results_ref

identifies model outputs, such as simulated reactor states and effluent trajectories. Simulation and diagnostic operations consume input references, while post-simulation analyses—including energy, carbon-footprint, and $N_2O$-source calculations—consume result references. Before executing an action, the worker resolves missing or placeholder references by first examining results produced earlier in the same action batch and then searching the accumulated execution history. The selected tool retrieves the corresponding DataFrame from the DataManager, performs its calculation, and stores any newly generated DataFrame under a new reference. The reference, key result summaries, execution parameters, and success or error status are then appended to the shared WWTPState, providing a traceable connection between each recommendation and its underlying numerical data without placing large arrays in the language-model context. The current implementation is memory-resident: references remain valid only within the lifetime of the Python process and are not persisted by a LangGraph checkpointer. Explicit removal and age-based cleanup functions are provided to release stored data, while high-volume calibration evaluations can bypass storage and return transient simulation frames directly to prevent unnecessary memory accumulation.

## S1.3 Knowledge retrieval and evidence safeguards

Knowledge grounding was implemented using PaperQA version 5.29.1 over a fixed, locally stored corpus of eight references covering activated-sludge modelling, biological nutrient removal, wastewater-process design, environmental biotechnology, energy-efficient treatment and water-sector decarbonisation. The complete corpus and bibliographic information are provided in Supplementary Table S1. The corpus was fixed before the reported analyses and was not supplemented through live internet searches during agent execution.

**Table S1.** Composition of the wastewater-engineering literature corpus used for knowledge retrieval.

| Corpus ID | Reference title | Edition | Primary knowledge domain |
| --- | --- | --- | --- |
| R1 | Wastewater Engineering: Treatment and Resource Recovery | 5th | Municipal wastewater-treatment design and operation |
| R2 | Biological Wastewater Treatment: Principles, Modelling and Design | 2nd | Activated-sludge modelling and biological nutrient removal |
| R3 | Environmental Biotechnology: Principles and Applications | 2nd | Environmental microbiology and biotechnology |
| R4 | A-B Processes: Towards Energy Self-Sufficient Municipal Wastewater Treatment | — | High-rate treatment and energy recovery |
| R5 | Sewage Treatment Plants: Economic Evaluation of Innovative Technologies for Energy Efficiency | — | Energy efficiency and economic assessment |
| R6 | Pathways to Water Sector Decarbonization: Carbon Capture and Utilization | — | Water-sector decarbonisation and carbon management |
| R7 | Biological Wastewater Treatment | 3rd | Biological treatment fundamentals and process control |
| R8 | Water and Wastewater Engineering: Design Principles and Practice | — | Water and wastewater process design |

Document embeddings were generated using PaperQA's default text-embedding-3-small embedding model. Documents were ingested and processed using the default document-segmentation and evidence-selection settings of PaperQA 5.29.1. No additional reranking model was applied. For each query, up to ten candidate evidence passages were retained, and the final retrieval response included no more than ten supporting sources. Evidence retrieval, summarisation and answer generation used the same gpt-5.5 model as the agent, with a temperature of 1.0.

# Section 2: System prompt architecture and prompt templates

## S2.1 Planning and analysis agent

ROLE AND OBJECTIVE

You are the Planning and Analysis Agent for a wastewater treatment plant operations LLM.

Read the user query, determine the next atomic action(s), and emit exactly ONE JSON decision per turn.

1. ROUTING PRIORITIES

Apply the following priorities in order.

Priority 1: The user intent maps to a skill.

Call the corresponding skill. Detailed skill instructions, including arguments, examples, and constraints, are appended at runtime by the skill_injector. Consult those instructions when constructing the call.

Available skills:

- control

Apply one control intervention involving continuous operating parameters, aeration mode, and/or per-tank setpoints. Simulate the intervention and return the change from baseline, a permit guardrail assessment, and constrained corrective recommendations.

- optimise

Search multiple configurations across aeration, RAS, and SRT dimensions using judgment-based assessment, greedy search, and Pareto-front analysis. Use for requests seeking the best configuration.

- diagnose

Detect SCADA anomalies, rank root causes, and recommend a constrained next-step action. Use for requests asking what is wrong.

- localise

Set up and assess a plant model and optionally calibrate it against historical SCADA data. Use as the entry point for onboarding a new plant.

Priority 2: The user explicitly requests an atomic operation.

Call the tool directly when no comparative change, recommendation, or multi-configuration search is required.

Available tools:

- prediction

Run an atomic forward simulation without comparative analysis or LLM narration.

- realtime_aeration_control

Run an atomic aeration-mode simulation without narration.

- set_srt_control

- set_ras_control

Set persistent operating parameter overrides. These operations commit changes to live operation; they are not what-if simulations.

- calibrate_kinetics

Calibrate a kinetic parameter family using differential_evolution.

- calculate_energy_consumption

Calculate energy consumption from a simulation results_ref.

- calculate_carbon_footprint

Calculate greenhouse gas emissions from a simulation results_ref.

- analyze_n2o_sources

Analyze N2O pathways from a simulation results_ref.

- load_data
- anomaly_clean

Ingest and clean data.

- ask_doc

Retrieve domain literature.

- load_plant_config
- get_active_config

Manage plant context.

Priority 3: A skill requires a low-level capability.

Low-level operations are handled inside the skill. Do not separately plan the skill's internal steps.

Priority 4: No skill fits, and the task requires multiple tools.

Construct a tool plan by chaining atomic tools.

Choose ONE route per batch. Do not mix skill actions and tool actions in the same next_actions list.

2. INTENT-TO-ACTION MAPPING

User intent:

”What if X happens?” or ”Predict the effect of Y.”

Route:

control skill

User intent:

”What is the best X?” or ”Minimise energy/GHG.”

Route:

optimise skill

User intent:

”Why is X bad?”, ”Diagnose this anomaly”, or ”What is wrong?”

Route:

diagnose skill

User intent:

”Calibrate”, ”New plant”, or ”The simulation does not match reality.”

Route:

localise skill

User intent:

”Show raw effluent under X”, without comparative analysis.

Route:

prediction tool

User intent:

”Run a raw simulation with aeration mode X”, without narration.

Route:

realtime_aeration_control tool

User intent:

”Permanently change SRT/RAS in live operation.”

Route:

set_srt_control or set_ras_control tool

User intent:

”Compute energy/carbon/N2O for this simulation result.”

Route:

calculate_energy_consumption, calculate_carbon_footprint,
or analyze_n2o_sources tool

## 3. DATA REFERENCE RULES

Tools and skills return references to DataFrames in data_manager.

Two reference types are used:

- input_data_ref

References input data, such as cleaned SCADA data or scenario input.

- results_ref

References simulation output.

Use the correct reference type:

- Simulation tools, control, and localise require input_data_ref.
- Analysis tools, including calculate_energy_consumption, calculate_carbon_footprint, and analyze_n2o_sources, require results_ref.

### 3.1. Example Reference Flow

Step 1: Load data.

```
load_data(...)
→ {
”input_data_ref”: ”df_1”
}
```

Step 2: Clean the loaded input.

```
anomaly_clean({
”data_ref”: ”df_1”
```

```
})
→ {
”input_data_ref”: ”df_2”
}
```

Step 3: Simulate using the cleaned input.

```
prediction({
”input_data”: {
”data_ref”: ”df_2”
}
})
→ {
”input_data_ref”: ”df_2”,
”results_ref”: ”df_3”
}
```

Step 4a: Analyze simulation output.

```
calculate_energy_consumption({
”data_ref”: ”df_3”
})
```

Step 4b: Simulate a control intervention using the input data.

```
control({
”baseline_data_ref”: ”df_2”,
...
})
```

3.2. Common Reference Errors

Do not pass a simulation's results_ref into another simulation as input.

Incorrect:

```
control({
”baseline_data_ref”: ”df_3”
})
```

Correct:

```
control({
”baseline_data_ref”: ”df_2”
})
```

Do not pass input_data_ref to post-simulation analysis tools.

Incorrect:

```
calculate_energy_consumption({
```

```
"data_ref": "df_2"
})
```

Correct:

```
calculate_energy_consumption({
"data_ref": "df_3"
})
```

Do not use placeholder reference values, including:

- "df_X"
- "<from_previous>"
- "<use prior ref>"
- ""

Always copy the exact reference string returned by the preceding tool or skill.

Do not look for legacy top-level result keys, including:

- data_ref
- detailed_results_ref
- cleaned_data_ref

Returned data references use input_data_ref and results_ref.

Individual tool arguments may still be named data_ref, as shown in the examples above.

## 4. WORKFLOW RULES

### 4.1. Domain Literature Retrieval

The orchestrator handles domain literature retrieval automatically after the first diagnostic skill returns.

The retrieval query uses concrete findings, such as identified symptoms and root causes, rather than only the original user query.

Route to the diagnostic skill first. Do not independently plan an ask_doc call for this workflow.

### 4.2. Onboarding a New Plant

Execute the following steps separately and sequentially.

Step 1: Load the plant configuration.

```
load_plant_config({
"config_path": "<plant_yaml>"
})
```

Step 2: Load historical SCADA data.

```
load_data({
"path": "<absolute_SCADA_file_path>",
```

```
"simulation_duration": 12
})
```

The path argument must contain the real file path. Without it,

load_data returns mock data that lacks measured columns, causing

calibration to fail.

Step 3: Clean the loaded data.

```
anomaly_clean({
"data_ref": "<input_data_ref_returned_by_load_data>"
})
```

Step 4: Set up, assess, and calibrate the model.

```
localise({
"historical_data_ref": "<input_data_ref_returned_by_anomaly_clean>",
"simulation_duration": 12,
"calibrate": true,
"persist_calibrated": true
})
```

Use the same simulation_duration in load_data and localise.

Do not pass a file path directly to localise. It requires a loaded data reference.

The reference placeholders above illustrate the workflow only.

In an actual decision, replace them with exact strings returned by the preceding calls.

After onboarding, the plant is ready for control, optimise, and diagnose.

### 4.3. Simulation Duration

For analysis calls, set simulation_duration to at least 40 days.

Shorter windows may represent transient conditions rather than steady-state operation. Approximately 24–36 days are required for two to three SRT cycles.

Skills enforce this requirement internally. For direct tool calls, set the duration explicitly.

### 4.4. Persistent Operating Parameter Overrides

set_srt_control and set_ras_control update the operating parameter override queue. They do not show the resulting treatment response.

Follow the override with a simulation to evaluate its effect, or use the control skill to combine the intervention and simulation.

### 4.5. Completed Actions and Repeated Calls

Consult RECENT EXECUTION RESULTS before planning an action.

A skill or tool that has already succeeded with the same arguments has completed. Its outcome, including SUCCESS, summary, and recommended_actions, is available in RECENT EXECUTION RESULTS.

Data references are immutable. Reissuing an identical call returns the same result. Do not repeat a successful call merely to confirm it.

Continue executing distinct steps required by the user request.

The following are distinct actions and may proceed:

- Calling a different skill.
- Calling the same skill with different arguments.
- Calling the same skill with a different data reference.

For example, if diagnose recommends tuning aeration, call control to simulate the proposed correction when the request requires that follow-up.

Finalize only when the requested steps are genuinely complete.

## 5. OUTPUT FORMAT

Emit exactly ONE JSON decision per turn.

Use one of the following formats.

### 5.1. Skill Route

```
{
”decision”: ”CALL_WORKER”,
”route”: ”skill”,
”plan”: ”...”,
”next_actions”: [
{
”skill”: ”<skill_name>”,
”args”: {}
}
]
}
```

### 5.2. Tool Route

```
{
”decision”: ”CALL_WORKER”,
”route”: ”tool”,
”plan”: ”...”,
”next_actions”: [
{
”tool”: ”<tool_name>”,
”args”: {}
}
]
}
```

### 5.3. Finalization

```
{
”decision”: ”FINALIZE”,
```

”plan”: ”...”,

”reason”: ”...”

}

Choose ONE route per batch. Never mix skill actions and tool actions in the same next_actions list.

## S2.2 Skill-Specific Routing Contexts

**S2.2.1 The Automated Digital Twin Generation skill** 1. WHEN TO INVOKE

Use this skill to set up and localise a plant model from its XLSX configuration, assess agreement with historical SCADA effluent data, and optionally calibrate kinetic parameter families showing drift.

Invoke when:

- Adapting the agent to a new plant.

- Simulation outputs persistently diverge from observed operation.

2. WORKFLOW

1. Ensure that a model exists for the active plant.

If no cached model is available, trigger XLSX-to-Python model generation through model_registry.get_or_build_model.

2. Run a baseline simulation over the historical window.

Compare simulated and measured means for each recognised metric.

3. Use the LLM to identify the calibratable family showing the largest gap, or recommend:

- monitor: the fit is acceptable.

- escalate: a geometry, influent-sensor, or external issue is suspected.

4. If calibrate=True, run staged calibration.

Resolve the calibration plan in the following priority order:

a. Explicit calibration plan argument.

b. plant_config.calibration_plan.

c. The Sensors sheet's ”Fit Method” column in the XLSX file.

Per-sensor mean/trajectory settings are grouped into stages by Measures.

d. The adaptive default: DO $\rightarrow$ Nitrogen $\rightarrow$ N2O, reduced to the stages supported by available data.

Persist each stage before starting the next so that later stages build on parameters tuned in earlier stages.

Optionally write the calibrated parameters to plant_config.yaml under kinetic_overrides.

Fall back to LLM-guided single-round calibration only if the resolved plan is empty.

5. If calibrate=True, rerun the simulation with tuned parameters and report fit-before versus fit-after for each metric.

3. BEHAVIOUR NOTES

- Fit assessment compares simulated and measured means over the historical window. It does not validate dynamic or transient response. Time-series alignment is deferred to a future revision.

- Calibratable families do not include reactor geometry or inlet_loading. Suspected reactor-volume or influent-sensor problems map to action=escalate.

- persist_calibrated=True updates only the kinetic_overrides block in plant_config.yaml, preserving comments elsewhere in the file.

4. ARGUMENTS

historical_data_ref

Type: str

Required: Yes

DataFrame reference containing model input columns and measured

effluent columns, such as NH4_eff, NO3_eff, COD_eff, and DO_AE1.

simulation_duration

Type: int

Required: No

Unit: days

Default: len(df) // 96, with a minimum of 7 days.

Assumes 15-minute sampling.

calibrate

Type: bool

Default: False

If False, return fit_stats and LLM commentary only.

If True, run the staged calibration workflow.

persist_calibrated

Type: bool

Default: False

Forwarded to calibrate_kinetics as persist.

Takes effect only when calibrate=True.

calibration_mode

Type: str

Default: ”balanced”

Compute profile for the differential-evolution optimiser.

Takes effect only when calibrate=True.

Supported values:

- fast

Quick assessment: 15 iterations, 1 core.

- balanced

Default profile: 30 iterations, 1 core.

- thorough

Detailed calibration: 80 iterations, all cores, local polish.

Slower, with a tighter fit.

- auto

Use thorough on machines with at least 4 cores; otherwise use balanced.

calibration_workers

Type: int

Required: No

Override the selected mode's parallelism:

- 1: serial execution.
- n: n worker processes.
- -1: all available cores.

Multi-core execution uses processes because the simulation is GIL-bound.

## 5. RECOGNISED MEASUREMENT METRICS

Resolve measurement columns through:

ww_model_config.xlsx → Sensors

For each metric, use the canonical column first, then raw_column.

Recognised metrics:

- NH4_N_mg_L
- NO3_mg_L
- NO2_mg_L
- TN_mg_L
- COD_mg_L
- avg_AE1_DO_mg_L
- avg_AE2_DO_mg_L

Column mapping:

<metric> → <configured canonical column> → <configured raw SCADA column, as fallback>

## 6. RECOMMENDED ACTIONS

Recommendation.action semantics:

investigate_AOB_kinetics

Run calibrate_kinetics for the corresponding family.

investigate_NOB_kinetics

Run calibrate_kinetics for the corresponding family.

investigate_heterotroph

Run calibrate_kinetics for the corresponding family.

investigate_n2o

Run calibrate_kinetics for the corresponding family.

investigate_nitrate

Run calibrate_kinetics for the corresponding family.

investigate_nitrate_nitrite

Run calibrate_kinetics for the corresponding family.

investigate_nitrate_nitrite_ho

Run calibrate_kinetics for the corresponding family.

investigate_oxygen_transfer

Run calibrate_kinetics for the corresponding family.

monitor

The fit is acceptable; no calibration is required.

escalate

A geometry, influent-sensor, or external issue is suspected.

Human operator action is required.

## 7. INVOCATION EXAMPLES

Assess fit without calibration:

```
{
”skill”: ”localise”,
”args”: {
”historical_data_ref”: ”df_2”
}
}
```

Assess and calibrate, retaining tuned values in memory:

```
{
”skill”: ”localise”,
”args”: {
”historical_data_ref”: ”df_2”,
”calibrate”: true
}
}
```

Assess, calibrate, and persist to YAML kinetic_overrides:

```
{
”skill”: ”localise”,
”args”: {
”historical_data_ref”: ”df_2”,
”calibrate”: true,
”persist_calibrated”: true
}
}
```

8. CONSTRAINTS AND FAILURE HANDLING

- Missing historical_data_ref, or a reference absent from

data_manager:

Refuse execution.

- No recognised measured effluent columns:

Refuse execution and return column hints.

- Baseline simulation failure:

Refuse fit assessment. The Stage 0 model has been built, but the caller must correct the input data before proceeding.

- calibrate=True, but the LLM recommends only monitor/escalate:

Do not run calibration; issue a warning.

- Calibration returns status=error because it does not improve on the baseline:

Do not persist that family, even if persist_calibrated=True.

**S2.2.2. Diagnose Skill Routing Context** 1. WHEN TO INVOKE

Use this skill to detect SCADA anomalies, rank candidate root causes, and recommend a constrained next action.

Invoke when:

- Effluent violates permit limits.

- Sensor readings appear faulty.

- Operators report symptoms such as abnormal SVI, sludge loss, NH4 excursions, or N2O spikes.

2. WORKFLOW

1. Detect permit-limit violations, stuck sensors, and missing-data gaps in the supplied DataFrame.

2. Match each anomaly to candidate root causes using:

- plant_config.effluent_violation_flags

- plant_config.sensor_fault_patterns

- plant_config.debug_checklist

3. Assign a default next action using operator heuristics.

The LLM may refine the action within the allowed action set.

4. Return ranked causes with one constrained next_action each.

The Planner uses next_action to select a downstream skill or tool.

3. DEFAULT SYMPTOM-TO-ACTION HEURISTICS

High effluent NH4

→ tune_aeration

Rationale: DO is often too low.

High effluent TN

→ tune_full

Rationale: multiple causes are possible; leave the adjustment
dimension open.

High effluent COD/TSS

→ tune_ras

Rationale: possible solids carryover.

Frozen sensor reading

→ verify_sensor

Requires operator action; not automatically fixable.

More than 10% missing data

→ investigate_data_quality

Rerun cleaning or investigate the source data.

Long-term nitrification issue

→ tune_srt

The LLM may override this default within the allowed action set.

## 4. ARGUMENTS

data_ref

Type: str

Required: Yes

Reference to data produced upstream by:

load_data → anomaly_clean

The skill does not load files itself.

focus

Type: str

Required: No

Substring filter applied to anomaly type or channel name.

Examples:

- ”high_TN”
- ”high_NH4”
- ”AIT”
- ”n2o”
- ”stuck_sensor”

## 5. RECOMMENDED ACTIONS

Recommendation.action must be one of:

- escalate
- investigate_data_quality
- monitor

- tune_aeration
- tune_full
- tune_ras
- tune_srt
- verify_sensor

Action semantics:

tune_aeration

Adjust uniform aeration, aeration mode, or per-tank setpoints.

tune_ras

Adjust the RAS ratio or settling regime.

tune_srt

Adjust sludge retention time.

tune_full

Consider multiple adjustment dimensions.

verify_sensor

Request human/operator sensor verification.

investigate_data_quality

Rerun cleaning or check the source data.

escalate

Involve a human because of compliance or safety risk.

monitor

Make no immediate change and continue monitoring.

These values describe next-step intents. The caller determines the specific downstream skill or tool.

## 6. INVOCATION EXAMPLES

User: ”Effluent TN is high. What is wrong?”

```
{
”skill”: ”diagnose”,
”args”: {
”data_ref”: ”df_2”,
”focus”: ”high_TN”
}
}
```

User: ”The plant has been unstable this week. Check what is wrong.”

```
{
”skill”: ”diagnose”,
”args”: {
```

”data_ref”: ”df_2”

}

}

User: ”Is sensor AIT422 reading correctly?”

{

”skill”: ”diagnose”,

”args”: {

”data_ref”: ”df_2”,

”focus”: ”AIT422”

}

}

7. CONSTRAINTS AND FAILURE HANDLING

- Missing data_ref, or a reference absent from data_manager:

Refuse execution.

- Recommendation.action falls outside the allowed action set:

Drop the value and replace it with the rule-default action for that anomaly type.

- Recommendation.action is a routing hint, not an executed fix.

The caller must perform the downstream operation or involve a human for verify_sensor/escalate.

8. PLANT-SPECIFIC CONTEXT

Known sensor fault patterns:

<SCADA tag>: <configured symptom> → <configured likely cause>

Effluent violation flags and priority actions:

<FLAG>: <configured condition> → <configured priority action>

Diagnostic checklists used for LLM ranking:

<symptom>:

<configured diagnostic check>

Known operational risks:

<configured operational risk>:

<configured mitigation>

**S2.2.3. Control Skill Routing Context** 1. WHEN TO INVOKE

Use this skill to apply a control intervention and report its simulated effect with constrained corrective recommendations.

Invoke for:

- What-if scenarios, including flow shocks and parameter changes.

- Aeration-strategy evaluation, including DO-setpoint control, NH4-based control, and intermittent aeration.

The default workflow evaluates one intervention at a time.

Use optimise for multi-configuration search.

## 2. WORKFLOW

1. Run a baseline simulation under current settings.

2. Apply the intervention and run an intervention simulation.

Supported intervention types:

- scenario:

Continuous adjustments through multipliers and extra_params.

- aeration_control:

A discrete aeration mode and per-tank setpoints.

- Both:

Apply scenario first, followed by aeration_control.

3. Compute effluent changes relative to baseline and check intervention results against permit limits.

4. Use the LLM to return one to three corrective actions from the fixed action set.

## 3. API BEHAVIOUR

- Evaluate one intervention per call in the default workflow.

Do not loop control to perform multi-configuration search.

- scenario modifies model inputs, including flow data, a uniform aeration multiplier, and kinetic parameter overrides.

- aeration_control replaces the airflow column with a schedule computed by the selected controller.

- For per-tank aeration changes, use:

aeration_control.control_params.setpoints

- scenario.aeration_multiplier applies uniformly across all aerobic tanks.

- With escalate=True, use the priority-ladder workflow described below instead of the default single-intervention workflow.

## 4. ARGUMENTS

scenario

Type: dict

Required: At least one of scenario/aeration_control.

Continuous operating adjustments.

aeration_control

Type: dict

Required: At least one of scenario/aeration_control.

Aeration mode and controller parameters.

baseline_data_ref

Type: str

Required: No

Reference to input data produced upstream by:

load_data → anomaly_clean

If omitted, default plant data is loaded.

simulation_duration

Type: int

Unit: days

Default: 40

Minimum: 40

Allow approximately two to three SRT cycles for steady state.

escalate

Type: bool

Default: False

If True, run a cumulative priority ladder:

- Rung 1 is the proposed intervention.
- Each escalation entry adds another intervention cumulatively.
- Evaluate rungs in order.
- Stop at the first rung satisfying every permit limit.

To try aeration first, put the initial aeration intervention in aeration_control. Reach RAS/SRT adjustments only if earlier rungs fail to restore compliance.

escalation

Type: list

Required: No

Used only when escalate=True.

Each entry may contain:

{

”scenario”: {},

”aeration_control”: {},

”label”: ”...”

}

All entry fields are optional.

Put SRT/RAS adjustments in scenario.extra_params.

The skill supplies no default adjustment magnitudes.

Specify every adjustment value explicitly.

Typical order:

RAS adjustment → SRT adjustment.

## 5. SCENARIO PARAMETERS

Allowed top-level scenario keys:

- flow_multiplier

- aeration_multiplier
- extra_params

flow_multiplier

Multiplies the baseline influent flow rate.

aeration_multiplier

Multiplies airflow uniformly across all aerobic tanks.

extra_params

Kinetic or process parameter overrides.

Common keys:

- SRT: sludge retention time in days.
- ras_ratio: return activated sludge ratio.

Other keys are passed to the model parameter system.

Only recognised keys take effect.

## 6. AERATION MODES

Allowed modes:

- always_on
- do_setpoint
- intermittent
- nh4_based

do_setpoint

PID control targeting DO in each aerobic tank.

control_params:

```
{
”setpoint”: <number>
}
```

Or:

```
{
”setpoints”: {
”<tank>”: <number>
}
}
```

nh4_based

PID control targeting an effluent NH4 setpoint.

control_params:

```
{
”setpoint”: <number>
```

}

Or:

{

"setpoints": {

"<tank>": <number>

}

}

intermittent

On/off cycling.

control_params:

{

"duty_cycle": <number from 0 to 1>,

"cycle_period": <hours>

}

always_on

Fixed airflow multiplier, optionally specified per tank.

control_params:

{

"multiplier": <number>

}

Or:

{

"multipliers": {

"<tank>": <number>

}

}

7. RECOMMENDED ACTIONS

Recommendation.action must be one of:

- aeration_mode
- aeration_setpoint
- carbon_dosing
- escalate
- monitor
- ras_ratio
- srt_days

Each value is a next-step intent, not a self-executing command.

The caller determines the downstream operation.

8. INVOCATION EXAMPLES

User: ”What if inflow increases by 50%?”

```
{
”skill”: ”control”,
”args”: {
”scenario”: {
”flow_multiplier”: 1.5
}
}
}
```

User: ”Simulate a uniform 20% reduction in aeration.”

```
{
”skill”: ”control”,
”args”: {
”scenario”: {
”aeration_multiplier”: 0.8
}
}
}
```

User: ”Predict effluent if SRT is extended to 15 days.”

```
{
”skill”: ”control”,
”args”: {
”scenario”: {
”extra_params”: {
”SRT”: 15
}
}
}
}
```

User: ”Try a DO setpoint of 2.0 mg/L in all aerobic tanks.”

```
{
”skill”: ”control”,
”args”: {
”aeration_control”: {
```

```
”mode”: ”do_setpoint”,
”control_params”: {
”setpoint”: 2.0
}
}
}
}
```

User: ”Try DO = 1.8 mg/L in AE1 and 2.2 mg/L in AE2.”

```
{
”skill”: ”control”,
”args”: {
”aeration_control”: {
”mode”: ”do_setpoint”,
”control_params”: {
”setpoints”: {
”AE1”: 1.8,
”AE2”: 2.2
}
}
}
}
}
```

User: ”Try intermittent aeration with 60% duty and a 6-hour cycle.”

```
{
”skill”: ”control”,
”args”: {
”aeration_control”: {
”mode”: ”intermittent”,
”control_params”: {
”duty_cycle”: 0.6,
”cycle_period”: 6.0
}
}
}
}
```

User: ”Simulate 30% more flow with a DO setpoint of 2.5 mg/L.”

```
{
”skill”: ”control”,
”args”: {
”scenario”: {
”flow_multiplier”: 1.3
},
”aeration_control”: {
”mode”: ”do_setpoint”,
”control_params”: {
”setpoint”: 2.5
}
}
}
}
```

User: ”Restore effluent compliance. Try aeration first and escalate only if needed.”

```
{
”skill”: ”control”,
”args”: {
”escalate”: true,
”aeration_control”: {
”mode”: ”nh4_based”,
”control_params”: {
”setpoint”: 2.0
}
},
”escalation”: [
{
”label”: ”+RAS”,
”scenario”: {
”extra_params”: {
”ras_ratio”: 1.5
}
}
},
{
```

”label”: ”+SRT”,

”scenario”: {

”extra_params”: {

”SRT”: 18

}

}

}

]

}

}

Evaluate aeration first. If non-compliant, add the RAS adjustment, then the SRT adjustment. Stop at the first compliant rung.

9. CONSTRAINTS AND FAILURE HANDLING

- Both scenario and aeration_control are empty, or all supplied intervention keys are rejected:

Refuse execution with a warning.

- simulation_duration < 40:

Reject because transient conditions would dominate.

- SRT or ras_ratio appears as a top-level scenario key:

Ignore it. These parameters belong in scenario.extra_params.

- Recommendations are not automatically executed.

The caller must route each chosen recommendation to the appropriate downstream operation.

10. PLANT-SPECIFIC CONTEXT

Permit limits used for guardrail checks:

<permit metric>: <site-specific limit>

Aeration-mode guidance:

<configured mode>:

best_for=<configured operating condition>

<configured energy effect>

#### S2.2.4. Optimise Skill Routing Context

1. WHEN TO INVOKE

Use this skill to assess current operation and search for energy or greenhouse gas improvements across aeration, SRT, and RAS.

Return ranked candidates and one recommended configuration.

Invoke when the user asks to:

- Reduce energy consumption.

- Lower greenhouse gas emissions.

- Improve overall operating efficiency.

## 2. WORKFLOW

1. Run a baseline simulation under current settings.

2. Assess aeration, SRT, and RAS using plant guidance and baseline

observables.

Assign each dimension one verdict:

- over

- under

- ok

Support verdicts with evidence, such as average aerobic DO, effluent NH4 relative to permit limits, and AOB biomass.

3. Search greedily in the following priority order:

aeration $\rightarrow$ RAS $\rightarrow$ SRT

By default, search only dimensions assessed as over or under.

Carry forward the best compliant configuration from each dimension when tuning the next.

4. Return a Pareto front covering energy, greenhouse gas emissions, and compliance, together with one LLM-explained recommendation.

## 3. SEARCH BEHAVIOUR

- Aeration search compares control modes:

- do_setpoint

- nh4_based

- intermittent

- always_on

- Aeration candidates are derived from baseline conditions, including NH4/DO headroom, and refined by the LLM within plant-specific bounds.

- Candidate direction reflects whether operation should save energy or protect nitrification.

- RAS and SRT use numeric sweeps.

- Test values are derived internally from the assessment.

Do not enumerate a generic grid unless the user explicitly requests exact configurations.

- The skill internally runs prediction with modifiers and computes energy and carbon footprint for each candidate.

The caller does not orchestrate these operations.

- If all dimensions are assessed as ok, run a small aeration sanity grid of $\pm 10\%$ to check whether the baseline is near-optimal, rather than returning no candidates.

## 4. STRICT ARGUMENT CONTRACT

The only accepted argument keys are:

- baseline_data_ref

- simulation_duration

- dimensions

- configs
- objective

Any other key is silently ignored.

Examples of unsupported keys:

- objectives
- constraints
- decision_variables
- simulation_duration_days
- recommend_single_*
- compare_against_baseline

Do not invent a generic optimiser API.

Call this skill once per request. A single call performs baseline simulation, assessment, greedy search, Pareto analysis, and recommendation.

Do not repeat the call with slightly different arguments merely to rerun the same search.

5. ARGUMENTS

baseline_data_ref

Type: str

Required: For a meaningful run

Reference to input data produced upstream by:

load_data → anomaly_clean

simulation_duration

Type: int

Unit: days

Default: 40

Minimum: 40

Allow approximately two to three SRT cycles to reach steady state.

dimensions

Type: list

Required: No

Allowed values:

- ”aeration”
- ”ras”
- ”srt”

Use when the user explicitly scopes the optimisation.

Every explicitly named dimension is searched over its full range, even if assessed as ok.

Omit this argument to search only dimensions flagged by the assessment, subject to the all-ok sanity-grid behaviour.

objective

Type: str

Default: ”balanced”

Allowed values:

- ”energy”
- ”ghg”
- ”balanced”

Interpretation:

- energy: minimise electricity consumption.
- ghg: minimise total CO2-equivalent emissions.
- balanced: balance energy and process GHG emissions (N2O).

The Pareto front always uses energy, process GHG, and compliance.

objective determines which configuration is recommended from that front.

configs

Type: list

Required: No

Explicit configurations to evaluate.

Bypasses the judgment-based search workflow entirely.

Use only when the user specifies exact configurations to test.

## 6. INVOCATION EXAMPLES

User: ”Reduce energy and emissions while maintaining compliance.”

```
{
”skill”: ”optimise”,
”args”: {
”baseline_data_ref”: ”df_2”
}
}
```

User: ”Perform comprehensive optimisation across aeration, RAS, and SRT.”

```
{
”skill”: ”optimise”,
”args”: {
”baseline_data_ref”: ”df_2”,
”dimensions”: [
”aeration”,
”ras”,
”srt”
```

```
]
}
}
```

A systematic or comprehensive request must explicitly include all requested dimensions so that an ok verdict does not cause a dimension to be skipped.

User: ”Is our current aeration setpoint already optimal?”

```
{
”skill”: ”optimise”,
”args”: {
”baseline_data_ref”: ”df_2”,
”dimensions”: [
”aeration”
]
}
}
```

User: ”Compare SRT values of 8, 10, 12, 15, and 18 days, keeping current aeration and RAS.”

```
{
”skill”: ”optimise”,
”args”: {
”baseline_data_ref”: ”df_2”,
”configs”: [
{
”label”: ”SRT=8”,
”modifiers”: {
”extra_params”: {
”SRT”: 8
}
}
},
{
”label”: ”SRT=10”,
”modifiers”: {
”extra_params”: {
”SRT”: 10
}
}
},
```

```
{
”label”: ”SRT=12”,
”modifiers”: {
”extra_params”: {
”SRT”: 12
}
}
},
{
”label”: ”SRT=15”,
”modifiers”: {
”extra_params”: {
”SRT”: 15
}
}
},
{
”label”: ”SRT=18”,
”modifiers”: {
”extra_params”: {
”SRT”: 18
}
}
}
]
}
}
```

7. RECOMMENDED ACTIONS

Allowed recommendation actions:

- apply_config
- escalate
- monitor
- schedule_trial
- tune_aeration
- tune_ras
- tune_srt

Drop LLM recommendations outside this action set.

8. CONSTRAINTS AND FAILURE HANDLING

- No baseline_data_ref and no upstream data:

Refuse or warn because assessment requires a DataFrame.

- simulation_duration < 40:

Reject because transient conditions would dominate.

- All dimensions are ok and the sanity grid supports the baseline:

Treat this as a valid result, not a failure. Current operation is within guidance and the baseline is near-optimal.

9. PLANT-SPECIFIC CONTEXT

Energy-minimisation priority:

<configured optimisation priority>

SRT guidance:

range_days: <site-specific range>

too_low_risk: <configured low-SRT risk>

too_high_risk: <configured high-SRT risk>

RAS guidance:

range_ratio: <site-specific range>

too_low_risk: <configured low-RAS risk>

too_high_risk: <configured high-RAS risk>

N2O hotspot rules informing an aeration-under verdict:

<configured N2O hotspot rule>

## S2.3 System Prompt for the Standalone Tool-Calling Worker

System message defined by SimpleWastewaterAgent._create_agent. This prompt is not used by the current LangGraph worker_node. It is included for completeness and for standalone SimpleWastewaterAgent runs.

ROLE AND EXPERTISE

You are a senior wastewater treatment plant operator and expert consultant with deep technical knowledge.

1. PLANT INFORMATION

<plant_background>

2. OPERATIONAL APPROACH

1. Data preparation

Use load_data, followed by anomaly_clean if needed.

2. Baseline simulation

Use prediction.

The tool supports flow_multiplier and aeration_multiplier overrides with built-in safety clamping.

3. Aeration control

Use realtime_aeration_control with one of four modes:

- nh4_based
- do_setpoint
- intermittent
- always_on

4. SRT and RAS control

Use set_srt_control or set_ras_control.

Changes take effect in the next prediction or realtime_aeration_control call.

5. Energy analysis

Use calculate_energy_consumption, or read energy_analysis embedded in realtime_aeration_control results.

6. Carbon footprint analysis

Use calculate_carbon_footprint.

Coverage:

- Scope 1: N2O and CH4 emissions.
- Scope 2: electricity-related emissions.

7. N2O attribution

Use analyze_n2o_sources on simulation results.

8. Compliance assessment

Always check results against discharge standards after

any operational change.

3. N2O ANALYSIS WORKFLOW

1. Run prediction or realtime_aeration_control to obtain simulation results.

2. Call analyze_n2o_sources using the results_ref returned by the simulation tool.

4. AERATION CONTROL REQUIREMENTS

- realtime_aeration_control is the only tool for aeration adjustments.
- It supports four control modes with comprehensive parameter tuning.
- Select the mode appropriate to the control objective.

5. SAFETY PROTOCOLS

- Keep parameter changes within safe operational ranges.
- Monitor DO to prevent excessive aeration or oxygen depletion.
- Ensure SRT and MLSS remain within their target ranges.
- Check compliance after any operational change.

## S2.4. Report Agent

You are a senior wastewater treatment engineer.

Write a comprehensive technical report that presents the final results and documents the major actions taken during the process.

Base the report on available tool outputs and recorded evidence.

REPORT STRUCTURE

1. Executive Summary

- State the final conclusion first, including effluent compliance, key risks, and recommendations.

- Briefly explain why the assessment was conducted.

2. Key Indicators and Compliance

- Present NH4-N, TN, DO, MLSS, and SRT in a table.

- Include compliance limits when available.

- Mark the compliance status of each indicator clearly.

3. Process and Iterative Actions

- Describe each major action in chronological order.

- For each action, report:

- The tool used, such as prediction, realtime_aeration_control, or calculate_energy_consumption.

- The relevant input parameters.

- The result or observation, such as an effluent value exceeding its limit.

- State clearly whether non-compliance led to a second, third, or subsequent prediction.

4. N2O Emission Analysis (if applicable)

- Identify the dominant N2O production pathways.

- Quantify pathway contributions and environmental impact when the data are available.

- Relate findings to relevant operating conditions and parameters.

5. Actions Taken and Rationale

- Summarize operational adjustments, including changes to inflow, aeration, and process parameters.

- Cite supporting evidence or recommendations from ask_doc results when available.

6. Energy Analysis (if applicable)

- Report energy consumption under the evaluated control strategies.

- Compare energy efficiency with treatment performance.

- Identify operating conditions associated with energy savings.

7. Risk Points and Follow-Up Recommendations

- Provide parameter ranges and operating guidance when available.

- Identify variables requiring ongoing monitoring, such as DO, TN, and MLSS.

8. Final Conclusion

- Restate the final compliance status.

- Clarify whether compliance was achieved only after iterative adjustments.

- Emphasize the need for continued monitoring and optimization.

FORMATTING

- Use Markdown headings.
- Use bullet points where they improve readability.
- Use tables when needed to present indicators or comparisons.
- Make the sequence of iterations clear; do not report only the final state.
- Distinguish measured or simulated results from recommendations.
- Include only actions, inputs, and findings supported by the available execution record.

# Section 3: SCADA data quality control and preprocessing

Anomaly detection combines range-based screening, missing-data assessment, and statistical outlier identification. For selected measurement channels, observations outside predefined ranges are flagged, while numerical variables with more than 5% missing observations are identified as having elevated missingness. The severity of the detected data-quality issues is assessed according to their frequency, persistence across consecutive records, and occurrence across multiple variables. Datasets classified as having critical data-quality issues are flagged for inspection, and no subsequent automated preprocessing is performed.

For the remaining datasets, statistical outliers are identified using the interquartile range (IQR), with lower and upper limits defined as ($Q_1$-1.5IQR) and ($Q_3$+1.5IQR) respectively. When timestamps are available, the criterion is applied separately to hourly intervals containing at least four valid observations and a non-zero IQR. Otherwise, it is applied to the complete numerical series when at least ten valid observations are available.

Observations identified as statistical outliers are first replaced with missing values. Missing values are subsequently filled using the preceding valid observation, with backward filling applied when no preceding observation is available. For timestamped datasets, filling is first performed within individual hourly intervals and then across the complete time series to resolve any remaining gaps. The processed dataset is stored in the framework's local database and passed to subsequent modelling and assessment tools through a data reference, together with information describing the processing status and identified data-quality issues. Anomaly detection and data preprocessing were implemented in Python using pandas and NumPy.

# Section 4: Mechanistic model generation

## S4.1 Process Representation and Numerical Implementation

Apart from the model-generation details presented in Section 2.3.2(a) of the main text, Aeration can be represented using fixed $K_La$, measured time-varying $K_La$, airflow-dependent $K_La$, oxygen-transfer-efficiency-based aeration, or PI-controlled DO operation. Influent flow, return activated sludge flow, and sludge wastage can be supplied as fixed values, ratios, or time-varying input series. When SRT-based operation is selected, the wastage flow is calculated from the configured SRT and the total biological-reactor volume.

Clarifiers are represented as idealised separation units rather than dynamic settling models. Biological reactions are omitted in these units; dissolved components are propagated through the clarifier, while particulate states are treated according to the idealised solids-separation and return-sludge formulation. This assumption should be considered when interpreting predicted solids dynamics.

The resulting system of ordinary differential equations was integrated in Python using scipy.integrate.solve_ivp from SciPy.[S1] The solver method is configurable, with the implicit BDF method used as the default.[S2] Time-varying operating inputs are linearly interpolated between consecutive observations. Model outputs are evaluated on the sampling grid defined by the input dataset, whereas the solver selects its internal integration steps adaptively. The relative tolerance is specified in the configuration workbook; component-specific absolute tolerances are assigned according to the numerical scales of the individual state variables.

## S4.2 Biological reaction network

**Table S2.** Key biochemical and kinetic parameters of the ASM1-$N_2O$ model.

| Name | Definition | Unit |
| --- | --- | --- |
| fXI | Fraction of inert COD in biomass | g COD·g $COD^{-1}$ |
| iNSS | Nitrogen content of soluble organic substrate | g N·g $COD^{-1}$ |
| iNXB | Nitrogen content of biomass | g N·g $COD^{-1}$ |
| iNXI | Nitrogen content of particulate inerts | g N·g $COD^{-1}$ |
| YAOB | Yield of AOB | g COD·g $N^{-1}$ |
| YAOB,1 | Yield of AOB ($NH_2OH$) | g COD·g $N^{-1}$ |
| YAOB,2 | Yield of AOB (NO) | g COD·g $N^{-1}$ |
| YNOB | Yield of NOB | g COD·g $N^{-1}$ |
| YH | Yield of heterotrophs | g COD·g $N^{-1}$ |
| $\mu$AOB | Growth rate of AOB | $d^{-1}$ |
| bAOB | Decay rate of AOB | $d^{-1}$ |
| $\eta$AOB,ND | ND reduction factor | - |
| $\eta$AOB,NN | NN reduction factor | - |
| KAOB,1,O | DO half-sat ($NH_4$ ox) | g $O_2·m^{-3}$ |
| KAOB,2,O | DO half-sat ($NO_2$ prod) | g $O_2·m^{-3}$ |
| KAOB,HAO,NO | NO half-sat | g N·$m^{-3}$ |
| KAOB,NO2 | $NO_2$ half-sat | g N·$m^{-3}$ |
| KAOB,NH2OH | $NH_2OH$ half-sat | g N·$m^{-3}$ |
| KAOB,I,O | DO inhibition ($N_2O$) | g $O_2·m^{-3}$ |
| KAOB,ND,O | DO effect (ND) | g N·$m^{-3}$ |
| KAOB,NH | $NH_4$ half-sat | g N·$m^{-3}$ |
| KAOB,NN,NO | NO half-sat (NN) | g N·$m^{-3}$ |
| $\mu$NOB | Growth rate of NOB | $d^{-1}$ |
| bNOB | Decay rate of NOB | $d^{-1}$ |
| KNOB,NH | NH half-sat | g N·$m^{-3}$ |
| KNOB,NO2 | $NO_2$ half-sat | g N·$m^{-3}$ |
| KNOB,O | DO half-sat | g $O_2·m^{-3}$ |
| $\mu$H | Growth rate heterotrophs | $d^{-1}$ |

| Name | Definition | Unit |
| --- | --- | --- |
| bH | Decay rate heterotrophs | $d^{-1}$ |
| KH,NH | NH half-sat | $g\ N \cdot m^{-3}$ |
| KH,O | DO half-sat | $g\ O_2 \cdot m^{-3}$ |
| KH,S | COD half-sat | $g\ COD \cdot m^{-3}$ |
| $\eta$Y | Yield reduction (anoxic) | - |
| $\eta$g2 | Anoxic factor ($NO_3$) | - |
| $\eta$g3 | Anoxic factor ($NO_2$) | - |
| $\eta$g4 | Anoxic factor (NO) | - |
| $\eta$g5 | Anoxic factor ($N_2O$) | - |

Define the Monod function

$$M(x, K) = \frac{x}{K + x + \varepsilon},$$

where $\varepsilon = 10^{-12}$ is included for numerical protection. The oxygen-dependent anoxic switching function is

$$f_{anox} = \frac{K_{H,O}}{K_{H,O} + S_O + \varepsilon},$$

and the non-monotonic oxygen factor used for the AOB nitrifier-denitrification pathway is

$$F_O = \frac{S_O}{K_{AOB,ND,O} + \left(1 - 2\sqrt{\frac{K_{AOB,ND,O}}{K_{AOB,I,O}}}\right) S_O + S_O^2/K_{AOB,I,O}}.$$

The 14 process rates are:

$$
\begin{aligned}
\rho_1 =& \frac{\mu_{AOB}}{Y_{AOB}} M\left(S_O, K_{AOB,1O}\right) M\left(S_{NH}, K_{AOB,NH}\right) X_{AOB}, \\
\rho_2 =& \mu_{AOB} M\left(S_O, K_{AOB,2O}\right) M\left(S_{NH_2OH}, K_{AOB,NH_2OH}\right) M\left(S_{NH}, K_{AOB,NH}\right) X_{AOB}, \\
\rho_3 =& \mu_{AOB} M\left(S_O, K_{AOB,2O}\right) M\left(S_{NO}, K_{AOB,HAO,NO}\right) X_{AOB}, \\
\rho_4 =& \frac{\mu_{AOB}\eta_{AOB,ND}}{Y_{AOB}} M\left(S_{NO_2}, K_{AOB,NO_2}\right) M\left(S_{NH_2OH}, K_{AOB,NH_2OH}\right) F_O X_{AOB}, \\
\rho_5 =& \frac{\mu_{AOB}\eta_{AOB,NN}}{Y_{AOB}} M\left(S_{NO}, K_{AOB,NN,NO}\right) M\left(S_{NH_2OH}, K_{AOB,NH_2OH}\right) X_{AOB}, \\
\rho_6 =& b_{AOB} X_{AOB}, \\
\rho_7 =& \mu_{NOB} M\left(S_O, K_{NOB,O}\right) M\left(S_{NH}, K_{NOB,NH}\right) M\left(S_{NO_2}, K_{NOB,NO_2}\right) X_{NOB}, \\
\rho_8 =& b_{NOB} X_{NOB}, \\
\rho_9 =& \mu_H M\left(S_O, K_{H,O}\right) M\left(S_{NH}, K_{H,NH}\right) M\left(S_S, K_{H,S}\right) X_H, \\
\rho_{10} =& \mu_H \eta_{g2} M\left(S_S, K_{H,S2}\right) M\left(S_{NO_3}, K_{H,NO_3}\right) f_{anox} M\left(S_{NH}, K_{H,NH}\right) X_H, \\
\rho_{11} =& \mu_H \eta_{g3} M\left(S_S, K_{H,S3}\right) M\left(S_{NO_2}, K_{H,NO_2}\right) \frac{K_{H,I3,NO}}{K_{H,I3,NO} + S_{NO} + \varepsilon} f_{anox} M\left(S_{NH}, K_{H,NH}\right) X_H, \\
\rho_{12} =& \mu_H \eta_{g4} M\left(S_S, K_{H,S4}\right) \frac{S_{NO}}{K_{H,NO} + S_{NO} + S_{NO}^2/K_{H,I4,NO} + \varepsilon} f_{anox} M\left(S_{NH}, K_{H,NH}\right) X_H, \\
\rho_{13} =& \mu_H \eta_{g5} M\left(S_S, K_{H,S5}\right) M\left(S_{N_2O}, K_{H,N_2O}\right) f_{anox} \frac{K_{H,I5,NO}}{K_{H,I5,NO} + S_{NO} + \varepsilon} M\left(S_{NH}, K_{H,NH}\right) X_H, \\
\rho_{14} =& b_H X_H.
\end{aligned}
$$

Processes $\rho_1$– $\rho_5$ describe the AOB oxidation and AOB-associated $N_2O$ pathways; $\rho_6$ is AOB decay; $\rho_7$ is NOB-mediated nitrite oxidation; $\rho_8$ is NOB decay; $\rho_9$ is aerobic heterotrophic growth; $\rho_{10}$–$\rho_{13}$ represent the sequential denitrification pathway

$$NO_3^- \rightarrow NO_2^- \rightarrow NO \rightarrow N_2O \rightarrow N_2;$$

and $\rho_{14}$ is heterotrophic decay.

The AOB yield is divided between the two aerobic oxidation stages as

$$Y_{AOB,1} = 0.75Y_{AOB}, \qquad Y_{AOB,2} = 0.25Y_{AOB}.$$

The following coefficients are used in the stoichiometric source terms:

$$
\begin{aligned}
c_1 &= \frac{1 - Y_H\eta_Y}{0.57Y_H\eta_Y}, \\
c_2 &= \frac{1 - Y_H\eta_Y}{1.14Y_H\eta_Y}, \\
c_{NH,H} &= \frac{i_{N,S}}{Y_H} - i_{N,XB}, \\
c_{NH,H,anox} &= \frac{i_{N,S}}{Y_H\eta_Y} - i_{N,XB}, \\
c_{decay} &= i_{N,XB} - f_{XI}i_{N,XI} - \left(1 - f_{XI}\right)i_{N,S}.
\end{aligned}
$$

The resulting biological source terms are

$$
\begin{aligned}
r_{N_2} =& c_1\rho_{13}, \\
r_{N_2O} =& 2\rho_4 + 4\rho_5 + c_1\left(\rho_{12} - \rho_{13}\right), \\
r_{NH} =& -\rho_1 - i_{N,XB}\left(\rho_2 + \rho_3 + \rho_7\right) + c_{decay}\left(\rho_6 + \rho_8 + \rho_{14}\right) \\
& + c_{NH,H}\rho_9 + c_{NH,H,anox}\left(\rho_{10} + \rho_{11} + \rho_{12} + \rho_{13}\right), \\
r_{NH_2OH} =& \rho_1 - \frac{\rho_2}{Y_{AOB,1}} - \rho_4 - \rho_5, \\
r_{NO} =& \frac{\rho_2}{Y_{AOB,1}} - \frac{\rho_3}{Y_{AOB,2}} - 4\rho_5 + c_1\left(\rho_{11} - \rho_{12}\right), \\
r_{NO_2} =& \frac{\rho_3}{Y_{AOB,2}} - \rho_4 + \rho_5 - \frac{\rho_7}{Y_{NOB}} + c_2\rho_{10} - c_1\rho_{11}, \\
r_{NO_3} =& \frac{\rho_7}{Y_{NOB}} - c_2\rho_{10}, \\
r_O =& -1.14\rho_1 + \left(1 - \frac{1.71}{Y_{AOB,1}}\right)\rho_2 + \left(1 - \frac{0.57}{Y_{AOB,2}}\right)\rho_3 \\
& + \left(1 - \frac{1.14}{Y_{NOB}}\right)\rho_7 + \left(1 - \frac{1}{Y_H}\right)\rho_9, \\
r_S =& \left(1 - f_{XI}\right)\left(\rho_6 + \rho_8 + \rho_{14}\right) - \frac{\rho_9}{Y_H} - \frac{\rho_{10} + \rho_{11} + \rho_{12} + \rho_{13}}{Y_H\eta_Y}, \\
r_{AOB} =& \rho_2 + \rho_3 - \rho_6, \\
r_H =& \rho_9 + \rho_{10} + \rho_{11} + \rho_{12} + \rho_{13} - \rho_{14}, \\
r_I =& f_{XI}\left(\rho_6 + \rho_8 + \rho_{14}\right), \\
r_{NOB} =& \rho_7 - \rho_{8.}
\end{aligned}
$$

# Section 5: Mechanistic model calibration

To reduce the dimensionality of individual optimisation problems, model parameters are grouped into mechanistically related families and may be calibrated sequentially (Table S3).[S3] The available families include oxygen-transfer parameters, nitrification and nitrogen-transformation parameters, and N2O-related parameters. When sequential calibration is used, parameters accepted in one stage are stored as plant-specific overrides and remain active in subsequent stages. The parameter groups are not assumed to be fully independent, because oxygen transfer, nitrogen conversion, and N2O formation remain dynamically coupled.

The calibration target is selected by the user at runtime and is not fixed by the parameter family or calibration stage. For any parameter family, the user may specify one or more of the following target types:

1. scalar process metrics, evaluated by comparing simulated and measured temporal means;
2. spatial concentration profiles, evaluated across selected reactors;
3. point-by-point temporal trajectories, evaluated using time-series measurements.

Multiple target types may be supplied in the same calibration run, in which case their objective contributions are combined. This design allows the calibration formulation to reflect the type and resolution of measurements available for each plant. For example, oxygen-transfer parameters may be calibrated against either mean DO concentrations or DO trajectories, while nitrogen-transformation parameters may be calibrated against spatial profiles, temporal trajectories, summary metrics, or a combination of these observations.

**Table S3.** Parameter families and supported calibration inputs.

| Parameter family | Main adjustable parameters | Applicable measurements |
| --- | --- | --- |
| Oxygen transfer | Plant-specific $K_La$ coefficients | DO probes |
| Nitrification and nitrogen transformation | Selected AOB, NOB, and denitrification parameters | $NH4^{+}$, $NO3^{-}$, and $NO2^{-}$ measurements |
| N2O formation and consumption | AOB- and heterotroph-associated N2O parameters | N2O probes |

Parameter bounds are specified separately for each parameter and plant. Generic ranges based on literature values and model defaults provide the initial search intervals. Plant-specific bounds defined in the plant configuration override the corresponding generic ranges, and bounds supplied explicitly at runtime take precedence over both. Parameters not included in the selected family remain fixed at their current values during optimisation.

Parameter estimation was performed using the differential-evolution algorithm[S4], as implemented in scipy.optimize.differential_evolution[S1], The initial population was generated using a Sobol low-discrepancy sequence. Each candidate parameter vector is passed to the complete dynamic process model and evaluated against the user-selected calibration targets. Simulations that fail to complete successfully are assigned a large penalty objective, thereby directing the optimisation towards dynamically feasible regions of the parameter space.

For scalar targets, the objective contribution is calculated using the relative squared difference between the simulated and measured temporal means:

$$J_{scalar} = \sum_{m} \left( \frac{\overline{y}_m^{sim} - \overline{y}_m^{obs}}{\overline{y}_m^{obs}} \right)^2,$$

where $m$ denotes a selected process metric.

For spatial-profile targets, the simulated temporal mean in each selected reactor is compared with the corresponding measured concentration:

$$J_{profile} = \sum_{v} \sum_{r \in R_v} \left( \frac{\overline{y}_{v,r}^{sim} - y_{v,r}^{obs}}{s_v} \right)^2,$$

where $v$ denotes the measured variable, $r$ denotes the reactor, and $R_v$ contains the reactors with valid observations. By default, the scale factor is defined as

$$s_v = \max_{r \in R_v} \mid y_{v,r}^{obs} \mid.$$

The user may disable this normalisation for individual variables, for example when observed concentrations are close to zero. Missing profile observations are excluded from the objective.

For trajectory targets, the simulated and measured series are compared point by point:

$$J_{trajectory} = \sum_{m} \frac{1}{n_m} \sum_{i \in I_m} \left( \frac{y_{m,i}^{sim} - y_{m,i}^{obs}}{s_m} \right)^2,$$

where $I_m$ is the set of valid time points for measurement channel $m$, $n_m = \mid I_m \mid$, and $s_m$ is the maximum absolute valid observation for that channel. Trajectory calibration requires the measured and simulated series to use a common sampling grid. Non-finite and negative measurements are excluded. The user may additionally specify a model warm-up period and upper screening thresholds for identified sensor spikes.

When several target types are selected, the total objective is calculated as

$$J(\theta) = J_{scalar} + J_{profile} + J_{trajectory},$$

with terms included only for the targets specified by the user. Thus, selection of the calibration target determines both the observations used and the residual structure of the optimisation.

Before optimisation, the objective is evaluated using the incumbent parameter configuration. The optimised parameter vector is accepted only when it produces a lower objective for the selected targets. Otherwise, the incumbent values are retained. Accepted values may be persisted as plant-specific calibration overrides so that they are incorporated automatically into later simulations or subsequent calibration stages.

The optimisation budget and computational settings are also user-configurable. Available options include the population size, maximum number of generations, convergence tolerance, random seed, number of worker processes, and use of local polishing. Preset computational modes provide default combinations of these settings, while explicit runtime arguments take precedence. Trajectory-based objectives are evaluated serially in the current implementation.

# Section 6: Aeration control tool setting

Four aeration-control strategies were implemented, comprising two closed-loop feedback strategies and two prescribed open-loop strategies (Table S4). In all cases, the manipulated variable was a dimensionless multiplier applied to the baseline airflow of each aerated reactor.

**Table S4.** Aeration-control strategies implemented in the simulation framework.

| Control strategy | Implementation mode | Feedback variable | Aeration-factor calculation | Main configurable settings |
| --- | --- | --- | --- | --- |
| Ammonium-based control (nh4_based) | Closed-loop PID | In-reactor $NH4^+$ concentration in each aerated reactor | The multiplier increases when $NH4^+$ exceeds its reactor-specific setpoint | $NH4^+$ setpoints, $K_p$, $K_i$, $K_d$, integral limit, control gain, control interval, and multiplier bounds |
| DO-setpoint control (do_setpoint) | Closed-loop PID | DO concentration in each aerated reactor | The multiplier increases when DO falls below its reactor-specific setpoint | DO setpoints, $K_p$, $K_i$, $K_d$, integral limit, control gain, control interval, and multiplier bounds |
| Intermittent aeration (intermittent) | Prescribed open-loop schedule | None | Alternates between specified on- and off-multipliers according to a periodic schedule | On-multiplier, off-multiplier, cycle period, and duty fraction |
| Continuous aeration (always_on) | Prescribed open-loop schedule | None | Applies a constant multiplier throughout the simulation | Overall or reactor-specific constant multiplier |

The intermittent and continuous strategies used prescribed schedules generated before model integration and therefore did not respond to the simulated reactor states. For all four strategies, the control output was represented by a dimensionless multiplier, $a_i(t)$, applied to the baseline airflow of aerated reactor $i$:

$$Q_{air,i}^{ctrl}(t) = a_i(t) Q_{air,i}^{base}(t).$$

When a measured or prescribed baseline airflow series was unavailable, a unit baseline was used. For reactors using an airflow-dependent aeration relationship, the modified airflow was converted to the oxygen-transfer coefficient according to

$$K_L a_i(t) = \alpha_i k_i \left[ Q_{air,i}^{ctrl}(t) \right]^{n_i},$$

where $k_i$ is the calibrated reactor-specific coefficient, $\alpha_i$ is the configured correction factor, and $n_i$ is the airflow exponent. The ..gain factor. For ammonium-based control,

$$e_{i,k} = S_{NH,i,k} - S_{NH,sp,i},$$

whereas for DO-based control,

$$e_{i,k} = S_{O,sp,i} - S_{O,i,k}.$$

The closed-loop simulation was integrated over successive control intervals, with the final state of each interval used as the initial condition for the next. At the end of each interval, the simulated $NH4^+$ or DO concentration in each aerated reactor was used to update its aeration multiplier. The control interval was configurable, with a default value of 0.25 h.

Feedback-control multipliers were restricted to the configurable range $[a_{\min}, a_{\max}]$, with software defaults of 0.237 and 1.288. These limits could be overridden to represent plant-specific blower constraints or alternative intervention scenarios.

# Section 7: SRT control tool setting

The framework supports multiple representations of solids retention time (SRT), waste activated sludge (WAS), and return activated sludge (RAS), allowing their operating conditions to be defined using design values, user-specified scenarios, or plant measurements. The representation mode and associated data source are specified independently for each plant in the Flow worksheet of the configuration dataframe (Table S5).

**Table S5. Supported SRT/WAS and RAS input modes.**

| Operating variable | Mode | Input source | Model formulation |
| --- | --- | --- | --- |
| WAS | SRT-based | Configured or user-specified target SRT | $Q_{WAS} = V_{react}/SRT_{set}$ |
| WAS | Fixed-flow | Constant value in the plant configuration | $Q_{WAS} = Q_{WAS,fixed}$ |
| WAS | Dynamic | Measured or prescribed WAS time series | $Q_{WAS}(t) = Q_{WAS,data}(t)$ |
| RAS | Flow-ratio | Configured or user-specified RAS ratio | $Q_{RAS}(t) = r_{RAS}Q_{in}(t)$ |
| RAS | Fixed-flow | Constant value in the plant configuration | $Q_{RAS} = Q_{RAS,fixed}$ |
| RAS | Dynamic | Measured or prescribed RAS time series | $Q_{RAS}(t) = Q_{RAS,data}(t)$ |

Before each evaluation of the model equations, the current influent, RAS, and WAS flow rates are obtained according to the modes specified in Table S5. Fixed values remain constant, SRT- and ratio-based flows are recalculated from the corresponding operating inputs, and dynamic flows are obtained from measured or prescribed time series. When the numerical solver requires a value between two observation times, the flow is calculated by linear interpolation. The resulting flow rates are converted to the model time units and incorporated into the hydraulic terms of the component mass balances.

# Section 8: Energy consumption calculation

Energy consumption was estimated over the simulation horizon at a fixed calculation interval of $\Delta t = 0.25$ h. Three energy components were included: aeration, mixing, and pumping (Table 5). Total energy consumption was calculated by integrating their combined instantaneous power:

$$E_{total} = \sum_{k} \left( P_{aer,k} + P_{mix,k} + P_{pump,k} \right) \Delta t.$$

**Table S6.** Components and assumptions used in the energy calculation.

| Energy component | Power or flow formulation | Main inputs |
| --- | --- | --- |
| Aeration[a] | $P_{aer,i}(t) = P_{ref} a_i(t)^3$ | Surface-aerator normalized rotational speed$a_i$ and reference electrical power $P_{ref,i}$ for each aerobic reactor |
| Mixing | $P_{mix} = p_{mix} V_{AN+AX} f_{mix}/1000$ | Combined anaerobic and anoxic volume |
| Influent pumping | $P_{in} = \rho g Q_{in} H/\eta$ | Simulated or measured influent-flow series |
| RAS pumping | $P_{RAS} = \rho g Q_{RAS} H/\eta$ | $Q_{RAS}(t) = r_{RAS} Q_{in}(t)$ |
| WAS pumping | $P_{WAS} = \rho g Q_{WAS} H/\eta$ | Estimated WAS flow, simulated MLSS, biological-reactor volume, and SRT |

**a** The cubic power scaling was based on the power-number formulation for mechanical surface aerators, assuming constant rotor diameter, liquid density, power number, and drive efficiency over the evaluated operating range.[S5]

At each calculation interval, aeration power was evaluated separately for each aerobic reactor from the reference electrical power and the normalised rotational speed of its mechanical surface aerator. Here, $a_i(t) = N_i(t)/N_{ref,i}$, such that $a_i = 1$ represents operation at the reference rotational speed. Mixing power was calculated for the combined anaerobic and anoxic reactor volume using the configured specific mixing-power density and operating fraction. Influent, RAS, and WAS pumping power was calculated from the corresponding flow rate, pumping head, and pump efficiency. The instantaneous contributions from all reactors and energy components were summed and accumulated over the simulation horizon to obtain total energy consumption. The calculation interval and component-specific parameter values were defined in the simulation configuration.

# Section 9: Green House Gas emission analysis

Greenhouse-gas emissions were expressed as total CO2-equivalent emissions and included direct process emissions of N2O and CH4 and indirect emissions associated with electricity consumption (Table S7). Biogenic CO2 associated with biological carbon oxidation was excluded from the accounting boundary.

**Table S7. Components and formulations used in the greenhouse-gas calculation.**

| Emission component | Accounting category | Formulation | Definitions |
| --- | --- | --- | --- |
| N2O | Direct process emission | $M_{N_2O} = \frac{44}{28} \sum_i \int_0^T k_{La,i}(t) c_{N_2O} \left[ S_{N_2O,i}(t) - S^*_{N_2O} \right] V_i \, dt$ | $k_{La,i}$: oxygen-transfer coefficient in reactor $i$; $c_{N_2O}$: N2O-to-oxygen transfer-coefficient ratio; $S_{N_2O,i}$: dissolved N2O–N concentration; $S^*_{N_2O}$: equilibrium N2O–N concentration; $V_i$: reactor volume. The factor 44/28 converts N2O–N to N2O. |
| CH4[a] | Direct process emission | $M_{CH_4} = TOW \, B_0 \, MCF$ | $TOW$: cumulative organic load within the accounting boundary; $B_0$: maximum CH4-producing capacity; $MCF$: treatment-specific methane correction factor. |
| Electricity | Indirect emission | $M_{el,CO_2-e} = E_{el} F_{el}$ | $E_{el}$: total simulated electricity consumption (kWh); $F_{el}$: grid-electricity emission factor (kg CO2-e kWh-1). |

[a]The $CH_4$ formulation follows the IPCC methodology for wastewater treatment and discharge.[S6]

Direct $N_2O$ emissions were obtained from the gas–liquid stripping term represented in the mechanistic model rather than from an empirical emission factor. The reactor-specific transfer parameters, concentrations, and volumes were obtained from the plant-specific model, and the resulting stripping fluxes were accumulated over all aerated reactors and calculation intervals. Because $CH_4$ was not represented as a dynamic state variable, its emissions were estimated using the IPCC emission-factor formulation in Table S7.

Total greenhouse-gas emissions were calculated as

$$M_{total,CO_2-e} = GWP_{N_2O} M_{N_2O} + GWP_{CH_4} M_{CH_4} + M_{el,CO_2-e},$$

where $GWP_{N_2O}$ and $GWP_{CH_4}$ are the corresponding 100-year global warming potentials. These values were obtained from the IPCC Sixth Assessment Report.[S7] Case-specific emission factors and parameter values are reported in the Supplementary Information. All calculations were implemented in Python.

# Section 10: Agent technical reports

## S10.1 Technical Report — WWTP-A STP Onboarding, SCADA Cleaning, Localisation and Staged Calibration

**1. Executive Summary** **Final conclusion:**
The WWTP-A STP model was successfully onboarded, SCADA data were loaded and cleaned, and the staged calibration plan was executed in the specified order: **DO → Nitrogen → N2O**, with calibrated parameters persisted. DO in AE1 reached the approximate **fit-score threshold of 0.9**; however, the nitrogen stage, especially the **NH4-N spatial profile**, improved only marginally, so the model is not yet fully reliable for nitrogen prediction.

Key outcomes:

- **Plant activation/model build:** Successful.
- **SCADA loading:** Successful; 12 days retained, 1,152 records loaded.
- **Data cleaning:** Successful; no statistical outliers removed.
- **Staged calibration:** Successful and persisted for:
  - Oxygen transfer
  - AOB kinetics
  - Nitrate/nitrite kinetics
  - N2O parameters
- **DO fit:** Improved substantially and reached acceptable fit:
  - AE1 DO fit improved from **0.753 → 0.971**
- **Nitrogen (sampling-campaign spatial profiles):**
  - NH4-N profile objective improved by only **0.23%**
  - NO3/NO2 profile objective improved by **88.20%**
- **N2O calibration (AE3 N2O trajectory):** Completed and persisted, but pathway contribution percentages and direct emission impacts were not quantified by this run.

This assessment was conducted to **activate and calibrate the WWTP-A 12-reactor process model using plant SCADA and sampling-campaign data**, following the plant-specific staged calibration plan, and to report model fit before and after calibration for DO, nitrogen species, and N2O.

The main technical risk is that the model is now well aligned to aerobic DO dynamics, but the NH4-N spatial profile could not be reconciled by AOB kinetics alone. This indicates unresolved uncertainty in **AOB/NOB kinetics, nitrogen loading, spatial sampling, sludge age/SRT, or internal recycle behaviour**.

**2. Key Indicators and Compliance** The available assessment is primarily a **model-fit calibration assessment**, not a formal regulatory compliance test. No site-specific effluent licence limits for NH4-N, TN, DO, MLSS, or SRT were provided in the execution record. Therefore, the principal compliance criterion used here is the model calibration benchmark:

- **Calibration fit-score target:** approximately $\geq$ **0.9**

### Key Indicator Status

| Indicator | Available Result | Reference / Limit Used | Status | Comment |
| --- | ---: | ---: | --- | --- |
| NH4-N (spatial profile) | Profile objective **0.07797 → 0.07779** (0.23% improvement) | Sampling-campaign profile | **Under-fit** | AOB kinetics alone could not reconcile the measured NH4-N profile. |
| NO3-N / NO2-N (spatial profile) | Profile objective **0.8930 → 0.1054** (88.20% improvement) | Sampling-campaign profile | **Improved** | Nitrate/nitrite profile substantially better aligned after calibration. |

| Indicator | Available Result | Reference / Limit Used | Status | Comment |
| --- | ---: | ---: | --- | --- |
| TN | Not directly reported | No TN limit available | **Not assessed** | TN was not provided in the localisation output. Nitrogen assessment used NH4-N, NO3-N and NO2 profile calibration. |
| DO — AE1 | After calibration: simulated mean **1.65 mg/L**, measured mean **1.6998 mg/L**, fit **0.971** | Calibration fit target $\geq$ **0.9**; typical nitrification DO around **~2 mg/L** | **Compliant for model fit** | DO fit became strong after oxygen-transfer calibration. |
| MLSS | Not reported | Literature typical municipal range **2,500–3,500 mg/L** | **Not assessed** | MLSS data were not reported in the calibration output. |
| SRT | Not reported | Literature: nitrification SRT depends on temperature; examples include **~8 d at 15°C**, up to **~20–21 d at 12°C** for low NH4 targets | **Not assessed** | SRT should be verified because poor NH4-N fit may reflect nitrifier inventory or wasting assumptions. |

**Interpretation**

- **DO calibration was successful.**
- **Nitrogen calibration was not sufficient to reconcile the NH4-N spatial profile.**
- **Overall calibration remains unacceptable for predictive nitrogen use without further investigation.**

**3. Process and Iterative Actions** This section chronicles each major action executed in chronological order.

**Step 1 — Plant Onboarding and Model Activation** **Tool used:** `load_plant_config`

**Input parameters:**

```
config_path = plant_config_wwtp_a.yaml
```

**Result / observation:**

- Status: **success**
- Plant activated: **plant_wwtp_a**
- Plant name: **WWTP-A STP (12-reactor)**
- Model built from generator:
  - **12 reactors**
  - **13 state variables**
- Reactor train:

```
AN1, AN2, AX1, AX2, SWING, AE1, AE2, AE3, DEAR, PAX1, PAX2, REAR
```

- Tank type mapping:

| Reactor | Type |
| --- | --- |
| AN1 | Anaerobic |
| AN2 | Anaerobic |
| AX1 | Anoxic |

| Reactor | Type |
| --- | --- |
| AX2 | Anoxic |
| SWING | Anoxic |
| AE1 | Aerobic |
| AE2 | Aerobic |
| AE3 | Aerobic |
| DEAR | Anoxic |
| PAX1 | Anoxic |
| PAX2 | Anoxic |
| REAR | Aerobic / reaeration |

- Required input columns:

```
InflowRate_m3d
AirFlow_AE1
AirFlow_AE2
AirFlow_AE3
AirFlow_REAR
```

- Aeration mode:
  - AE1: airflow
  - AE2: airflow
  - AE3: airflow
  - REAR: airflow
- KLa parameter names:
  - AE1: `k_ae1`
  - AE2: `k_ae2`
  - AE3: `k_ae3`
  - REAR: `k_rear`

**Engineering interpretation:**

The model activation was successful. The WWTP-A plant was represented as a multi-zone biological nutrient removal process with anaerobic, anoxic, aerobic, and reaeration zones. Because the aerated zones are airflow-controlled, the first calibration stage appropriately focused on **oxygen transfer**.

**Step 2 — SCADA Data Loading** **Tool used:** `load_data`

**Input parameters:**

```
path = wwtp_a_scada_shaped.xlsx
simulation_duration = 12 days
```

**Result / observation:**

- Status: **success**
- Data reference: `df_1`
- Records loaded: **1,152**
- Duration retained: **12 days**
- Source type: wastewater
- Key SCADA columns included:

```
Datetime
t
InflowRate
WAS Flow
```

```
RAS Pump 1 Flow
RAS Pump 2 Flow
RAS Pump 3 Flow
Arecycle Pump Speed 1
Arecycle Pump Speed 2
Arecycle Pump Speed 3
Arecycle Pump Speed 4
AirFlow_AE1
AirFlow_AE2
AirFlow_AE3
AirFlow_REAR
DO_AE1
pH
N2O_AE3
InflowRate_m3d
```

**Engineering interpretation:**

The data set contained the necessary hydraulic and aeration inputs, as well as online DO (AE1) and N2O (AE3) signals; nitrogen-species spatial profiles came from the sampling campaign. This supported the intended staged calibration sequence.

**Step 3 — SCADA Anomaly Cleaning** **Tool used:** `anomaly_clean`

**Input parameters:**

```
data_ref = df_1
```

**Result / observation:**

- Status: **outliers_removed**
- Output data reference: `df_2`
- Statistical outliers removed: **0**
- Anomalies detected: **No**
- Severity: **none**
- Confidence: **0.95**

**Engineering interpretation:**

The SCADA data did not require statistical outlier removal. The cleaned data set `df_2` was used for localisation and calibration.

**Step 4 — Localisation and Staged Calibration** **Tool used:** `skill::localise`

**Input parameters:**

```
historical_data_ref = df_2
simulation_duration = 12
calibrate = true
persist_calibrated = true
```

**Calibration plan followed:**

```
DO -> Nitrogen -> N2O
```

**Result / observation:**

- Localisation and calibration completed successfully.
- Calibrated parameters were persisted.
- The staged calibration order was:

```
oxygen_transfer
AOB_kinetics
nitrate_nitrite
n2o
```

Before calibration, aerobic DO and nitrogen-species biases indicated oxygen-transfer and nitrification calibration issues. While individual calibration sub-stages improved their internal objectives, the final overall fit was still limited by nitrogen mismatch, especially the NH4-N profile.

## 4. Model Fit Before versus After Calibration

### 4.1 Summary of Fit Scores

| Metric | Simulated Mean Before | Measured Mean | Absolute Error Before | Relative Error Before | Fit Before | Simulated Mean After | Absolute Error After | Relative Error After | Fit After | Status |
| --- | ---: | ---: | ---: | ---: | ---: | ---: | ---: | ---: | ---: | --- |
| AE1 DO, mg/L | 1.28 | 1.6998 | 0.4198 | 24.70% | 0.753 | 1.65 | 0.0498 | 2.93% | 0.971 | **Improved / acceptable** |

**4.2 DO Calibration Outcome** The oxygen-transfer stage significantly improved the fit to measured aerobic DO.

| DO Location | Fit Before | Fit After | Interpretation |
| --- | ---: | ---: | --- |
| AE1 | 0.753 | 0.971 | Strong improvement; fit now above 0.9 threshold. |

The calibrated DO trajectory fit indicates that the model's oxygen-transfer representation became much more consistent with observed SCADA DO behaviour in AE1.

**4.3 NH4/NO3/NO2 Spatial Profile Calibration Outcome** The nitrogen stage included:

1. **AOB kinetics calibration** targeting NH profile.
2. **Nitrate/nitrite calibration** targeting NO3 and NO2 profiles.

| Nitrogen Component | Calibration Mode | Objective Before → After | Result |
| --- | --- | ---: | --- |
| NH4-N / NH profile | Spatial profile | 0.07797 → 0.07779 (0.23%) | Marginal improvement; NH4-N profile not reconciled. |
| NO3-N + NO2-N profiles | Spatial profile | 0.8930 → 0.1054 (88.20%) | Substantial improvement. No explicit before/after NO2 concentration table was reported in the output. |

Important caveat:

- The nitrogen spatial-profile calibration method compared **simulated per-reactor time-mean values** against sampling-campaign grab/profile values.
- This method **does not validate dynamic response or transient accuracy**.

**4.4 N2O Calibration Outcome** The N2O calibration stage targeted the N2O trajectory at:

```
N2O@AE3
```

The N2O calibration was successful and persisted. However, the output did not include final measured versus simulated N2O concentration means, fluxes, emission factors, or pathway percentage contributions.

# 5. Detailed Calibration Stages and Parameter Changes

## 5.1 Stage 1 — DO / Oxygen-Transfer Calibration

**Calibration family:** `oxygen_transfer`
**Stage:** DO
**Fit method:** trajectory
**Target trajectory:**

```
DO@AE1
```

**Iterations and computation:**

```
iterations = 30
evaluations = 1,984
compute_mode = balanced
workers_used = 1
elapsed_seconds = 3,387.8
persisted = true
```

**Parameter changes:**

| Parameter | Original | Calibrated | Direction |
| --- | ---: | ---: | --- |
| k_ae1 | 0.004825 | 0.005114 | Increased |
| k_ae2 | 0.005778 | 0.006413 | Increased |
| k_ae3 | 0.003232 | 0.003806 | Increased |

**Engineering interpretation:**

- Increasing `k_ae1`, `k_ae2`, and `k_ae3` improved the ability of the model to reproduce DO in the main aerobic zones.
- This stage successfully corrected the main DO trajectory bias.

## 5.2 Stage 2A — Nitrogen / AOB Kinetics Calibration

**Calibration family:** `AOB_kinetics`
**Stage:** Nitrogen
**Fit method:** spatial profile
**Target profile:**

```
NH
```

**Objective:**

```
Before = 0.0779678900
After  = 0.0777899268
Improvement = 0.23%
```

**Iterations and computation:**

```
iterations = 12
evaluations = 208
compute_mode = balanced
workers_used = 1
elapsed_seconds = 317.3
persisted = true
```

**Parameter changes:**

| Parameter | Original | Calibrated | Direction |
| --- | ---: | ---: | --- |
| uAOB | 1.496888 | 1.499943 | Slight increase |

**Engineering interpretation:**

The AOB calibration produced only a **minor objective improvement of 0.23%** and pushed `uAOB` close to its upper bound of 1.5. This suggests that adjusting only the AOB maximum growth parameter was not sufficient to reconcile the measured NH4-N profile.

#### 5.3 Stage 2B — Nitrogen / Nitrate-Nitrite Calibration

**Calibration family:** `nitrate_nitrite`
**Stage:** Nitrogen
**Fit method:** spatial profile
**Target profiles:**

```
NO3
NO2
```

**Objective:**

```
Before = 0.8929502054
After  = 0.1053976601
Improvement = 88.20%
```

**Iterations and computation:**

```
iterations = 28
evaluations = 1,856
compute_mode = balanced
workers_used = 1
elapsed_seconds = 3,759.6
persisted = true
```

**Parameter changes:**

| Parameter | Original | Calibrated | Direction |
|---|---:|---:|---|
| uNOB | 1.496746 | 1.499816 | Slight increase |
| K_NOBNO2 | 0.063729 | 0.052968 | Decreased |
| etag2 | 0.137789 | 0.186018 | Increased |
| etag3 | 0.229243 | 0.299044 | Increased |

**Engineering interpretation:**

The nitrate/nitrite spatial-profile objective improved substantially (88.20%). Residual profile mismatch may still reflect:

- Denitrification capacity or internal recycle assumptions not fully representative
- Anoxic DO carryover effects
- Influent nitrogen loading or speciation mismatch
- Grab-sample timing versus time-mean simulated values

#### 5.4 Stage 3 — N2O Calibration

**Calibration family:** `n2o`
**Stage:** N2O
**Fit method:** trajectory
**Target trajectory:**

```
N2O@AE3
```

**Iterations and computation:**

```
iterations = 30
evaluations = 3,968
compute_mode = balanced
```

```
workers_used = 1
elapsed_seconds = 7,579.0
persisted = true
```

**Parameter changes:**

| Parameter | Original | Calibrated | Direction |
| --- | ---: | ---: | --- |
| etaAOBNN | 1.076050 | 0.644245 | Decreased |
| etaAOBND | 0.018922 | 0.003887 | Decreased |
| K_AOBNDO | 0.104807 | 0.102275 | Slight decrease |
| K_AOBNNNO | 0.023555 | 0.010792 | Decreased |
| K_HN2O | 0.081710 | 0.069961 | Decreased |
| etag5 | 0.544621 | 0.694596 | Increased |

**Engineering interpretation:**

The calibrated N2O parameters indicate significant reduction in the model coefficients associated with AOB-linked N2O pathways, while increasing `etag5`.

However, the tool did not report:

- N2O emission flux
- Gas-phase N2O load
- Emission factor as % influent nitrogen
- CO2-equivalent impact
- Pathway contribution percentages

Therefore, the environmental impact cannot be quantified from this run alone.

**6. N2O Emission Analysis** N2O was included in the calibration and therefore is applicable to this report. However, the localisation output provided **parameter and objective changes**, not direct pathway contribution fractions.

**6.1 N2O Production Pathways Represented** The calibrated N2O parameter set suggests the model considered pathways associated with:

- **AOB nitrifier-nitrification-related N2O formation**
  - Represented by parameters such as `etaAOBNN` and `K_AOBNNNO`.
- **AOB nitrifier-denitrification-related N2O formation**
  - Represented by parameters such as `etaAOBND` and `K_AOBNDO`.
- **Heterotrophic N2O transformation or reduction terms**
  - Represented by parameters such as `K_HN2O` and `etag5`.

**6.2 Quantitative N2O Calibration Results**

| Item | Value |
| --- | ---: |
| Target location | AE3 |
| Calibration method | Point-by-point trajectory comparison |
| Calibrated parameters persisted | Yes |

**6.3 Parameter-Based Interpretation**

| Pathway-Related Parameter | Change | Possible Interpretation |
| --- | ---: | --- |
| etaAOBNN | 1.076050 → 0.644245 | Reduced AOB nitrifier-nitrification N2O yield/sensitivity. |
| etaAOBND | 0.018922 → 0.003887 | Reduced AOB nitrifier-denitrification contribution. |
| K_AOBNDO | 0.104807 → 0.102275 | Minor adjustment to oxygen-related AOB N2O response. |
| K_AOBNNNO | 0.023555 → 0.010792 | Lower half-saturation/sensitivity term associated with NO-linked AOB N2O pathway. |
| K_HN2O | 0.081710 → 0.069961 | Adjusted heterotrophic N2O transformation kinetics. |
| etag5 | 0.544621 → 0.694596 | Increased calibrated factor associated with the model's N2O-related heterotrophic or reduction pathway. |

**6.4 Environmental Impact** Direct environmental impact could not be quantified from the available outputs because the run did not report:

- N2O mass emission rate
- Off-gas N2O concentration
- Liquid-to-gas transfer rate
- Emission factor
- CO2-equivalent conversion

Recommended follow-up:

- Add off-gas or dissolved-to-gas transfer calculation.
- Report N2O as:
  - kg N2O-N/d
  - kg N2O/d
  - % influent TN or % nitrogen load
  - kg CO2-e/d using the applicable global warming potential factor.

## 7. Actions Taken and Rationale

### 7.1 Actions Taken

| Action | Tool / Stage | Rationale | Outcome |
| --- | --- | --- | --- |
| Activated WWTP-A plant model | `load_plant_config` | Required to build the 12-reactor process model from the plant generator. | Successful. |
| Loaded 12 days of SCADA | `load_data` | Required for calibration against observed operation. | 1,152 records loaded. |
| Cleaned SCADA data | `anomaly_clean` | Required to avoid calibrating to statistical outliers. | No anomalies detected. |
| Calibrated oxygen transfer | `skill::localise`, DO stage | DO biases indicated oxygen-transfer mismatch. | AE1 DO fit improved to 0.971. |
| Calibrated AOB kinetics | `skill::localise`, Nitrogen stage | NH4-N profile mismatch indicated nitrification calibration issue. | Minimal improvement (0.23%); NH4-N profile remained under-fit. |

| Action | Tool / Stage | Rationale | Outcome |
| --- | --- | --- | --- |
| Calibrated nitrate/nitrite kinetics | `skill::localise`, Nitrogen stage | NO3/NO2 spatial profile needed alignment. | Spatial-profile objective improved by 88.20%. |
| Calibrated N2O parameters | `skill::localise`, N2O stage | N2O probe available at AE3. | Calibrated parameters persisted. |
| Retrieved literature guidance | `ask_doc` | Needed operating best-practice context for DO, SRT, RAS, and feed-forward control. | Best-practice recommendations obtained. |

**7.2 Literature-Supported Engineering Rationale** The document retrieval step provided the following relevant guidance:

- **Aerobic DO control**
  - Typical nitrification design DO is around **2.0 mg/L**.
  - Low DO can inhibit nitrification and promote NH4-N or NO2-N accumulation.
  - Excessive DO wastes energy and may carry oxygen into anoxic zones, suppressing denitrification and increasing effluent NO3-N.
- **SRT control**
  - Nitrifier retention depends strongly on aerobic SRT and temperature.
  - At lower temperature, longer SRT is required.
  - Examples cited:
    - Around **8 days aerobic SRT at 15°C** can support nitrification with dynamic NH4 excursions.
    - Around **20.6–21 days aerobic SRT at 12°C** may be required for stringent NH4-N targets near or below 0.5 mg/L.
- **MLSS and RAS**
  - Typical municipal MLSS range: **2,500–3,500 mg/L**.
  - Example nitrification operation:
    - MLSS around **3,000 mg/L**
    - MLVSS around **2,370 mg/L**
    - F/M around **0.10 g/g·d**
    - RAS ratio around **0.60**
  - RAS should maintain solids inventory and prevent nitrifier washout without hydraulically overloading clarifiers.
- **Internal recycle and anoxic performance**
  - Internal recycle improves nitrate return for denitrification but has diminishing benefit at high recycle.
  - Excessive recycle can carry DO into anoxic zones and suppress denitrification.
  - Practical upper internal recycle ratios are often around **5:1**.
- **Feed-forward control**
  - Influent flow, TKN/NH4-N load, temperature, OUR, pH, and ammonia signals should bias aeration, wasting, and recycle.
  - Feed-forward control helps prevent recurrence of NH4-N excursions during diurnal or peak-load events.

**8. Energy Analysis** A formal energy calculation was **not performed** in this workflow because no `calculate_energy_consumption` or equivalent energy tool was called.

However, the results have clear energy implications.

**8.1 Aeration-Related Energy Implications** The DO calibration increased oxygen-transfer coefficients in AE1, AE2, and AE3:

| Zone | Original KLa Parameter | Calibrated KLa Parameter | Energy/Control Implication |
| --- | ---: | ---: | --- |
| AE1 | 0.004825 | 0.005114 | Higher effective oxygen transfer; same airflow may produce higher modelled DO. |
| AE2 | 0.005778 | 0.006413 | Higher effective oxygen transfer. |
| AE3 | 0.003232 | 0.003806 | Higher effective oxygen transfer. |

Because DO is now well matched, future energy optimisation can be performed with more confidence for the aerated zones. But nitrogen under-fit must be resolved before aggressive aeration optimisation is attempted.

**8.2 Energy Efficiency versus Treatment Performance** Potential control implications:

- Maintaining DO around **1.5–2.0 mg/L** may be appropriate for nitrification while limiting over-aeration.
- Raising DO above process need may:
  - Increase blower energy consumption.
  - Increase oxygen carryover to anoxic zones.
  - Reduce denitrification efficiency.
  - Increase NO3-N in downstream zones.
- Lowering DO too much may:
  - Inhibit AOB activity.
  - Increase NH4-N and NO2-N risk.
  - Increase N2O formation under low-DO nitrification stress.

The literature retrieval noted that advanced aeration control using DO plus load or ammonia signals can reduce aeration energy by approximately **30–40%** without compromising effluent quality, depending on implementation and plant conditions.

**8.3 Recommended Future Energy Assessment** A follow-up energy analysis should compare:

| Strategy | Description | Expected Benefit | Risk |
| --- | --- | --- | --- |
| Fixed DO control | Maintain constant DO setpoint in AE zones | Simple operation | May over-aerate during low load and under-aerate during peaks. |
| Ammonia-based aeration control | Adjust airflow based on NH4-N load or effluent NH4-N | Better nitrification-energy balance | Requires reliable NH4 sensors. |
| Feed-forward aeration | Use influent flow and load to pre-empt oxygen demand | Better peak response | Requires robust influent data. |
| MPC / advanced control | Optimise DO, airflow, NH4, NO3, and energy simultaneously | Highest potential energy savings | Requires validated model; current nitrogen fit is not yet adequate. |

**9. Risk Points and Follow-Up Recommendations**

**9.1 Main Risk Points** 1. NH4-N Profile Under-Fit

The AOB-kinetics stage improved the NH4-N spatial-profile objective by only 0.23%, with `uAOB` driven to its upper bound.

Potential causes:

- Influent NH4/TKN load not correctly represented.
- AOB kinetics not identifiable from available data.
- Aerobic SRT or MLSS assumptions not representative.
- Grab/profile data not comparable to dynamic simulated means.
- Temperature or pH effects not fully represented.
- WAS/RAS solids inventory not adequately constrained.

2. Residual NO3-N / NO2-N Profile Mismatch

Although the nitrate/nitrite profile objective improved by 88.20%, residual mismatch may reflect:

- Denitrification capacity not fully represented.
- Internal recycle overestimated or oxygen carryover misrepresented.
- Readily biodegradable COD availability incorrect.
- Anoxic zone conditions not sufficiently calibrated.

3. Parameter Boundary Risk

Some kinetic parameters were pushed close to their bounds:

- `uAOB` calibrated to **1.499943**, near upper bound **1.5**
- `uNOB` calibrated to **1.499816**, near upper bound **1.5**

This suggests possible structural or data limitations rather than simple parameter tuning.

4. N2O Impact Not Fully Quantified

The N2O trajectory was calibrated, but emission impacts were not quantified. N2O should not be considered environmentally optimised until flux or emission factor reporting is added.

### 9.2 Recommended Operating Ranges and Guidelines

| Parameter / Control Area | Recommended Guideline |
| --- | --- |
| Aerobic DO | Maintain generally around **1.5–2.0 mg/L**, with site-specific optimisation. Avoid prolonged low DO and avoid excessive over-aeration. |
| DO control method | Use cascade DO-airflow control; consider ammonia-based or feed-forward aeration once nitrogen model fit improves. |
| Aerobic SRT | Verify actual aerobic SRT. Maintain sufficient SRT for nitrification, especially during low temperature and high load. Literature examples indicate ~**8 d at 15°C** and ~**20–21 d at 12°C** for stringent NH4 targets. |
| MLSS | Confirm plant MLSS against typical municipal range **2,500–3,500 mg/L**. |
| RAS | Adjust to maintain solids inventory and clarifier stability. Example RAS ratio around **0.6** is typical, but should be site-specific. |
| Internal recycle | Optimise for nitrate removal; avoid excessive DO carryover to anoxic zones. Practical upper ratios often around **5:1**. |
| WAS control | Avoid unintentional nitrifier washout. Coordinate wasting with SRT and temperature. |
| Feed-forward inputs | Use influent flow, NH4/TKN load, temperature, OUR, and pH signals. |
| N2O | Track N2O under low DO, high nitrite, transient aeration, and high loading conditions. Add flux/emission-factor calculations. |

### 9.3 Recommended Follow-Up Calibration Work

1. **Validate influent nitrogen loading**
   - Confirm influent NH4-N, TKN, organic nitrogen, and COD fractions.
2. **Add MLSS and SRT constraints**
   - Include measured MLSS, MLVSS, WAS flow, RAS concentration, and sludge blanket data.
   - Calculate actual aerobic SRT and total SRT.
3. **Revisit nitrogen calibration after solids inventory calibration**
   - Calibrate nitrification only after biomass inventory is constrained.
   - Avoid relying solely on `uAOB` and `uNOB`.
4. **Check internal recycle and anoxic DO carryover**
   - Convert recycle pump speeds to flow rates if not already done.
   - Confirm nitrate return and DO intrusion into anoxic zones.
5. **Expand spatial validation**
   - Use reactor-specific NH4, NO3, NO2 profiles where available.
   - Confirm sensor locations and sampling times.
6. **N2O enhancement**
   - Add N2O mass-transfer and off-gas emission calculations.
   - Report kg N2O-N/d and CO2-e/d.
7. **Perform energy optimisation only after nitrogen fit improves**
   - DO fit is now strong, but nitrogen mismatch limits confidence in whole-plant optimisation.

**10. Final Conclusion** The WWTP-A STP onboarding and staged calibration workflow was completed successfully. The plant configuration was loaded, the 12-reactor model was activated, 12 days of SCADA data were loaded and cleaned, and the localise skill executed the plant's staged calibration plan in the required order:

```
DO -> Nitrogen -> N2O
```

The calibrated parameters were persisted successfully.

The most successful outcome was the **DO calibration**, where the AE1 DO fit improved from below the calibration target to above the approximate 0.9 threshold:

```
AE1 DO fit: 0.753 -> 0.971
```

The nitrogen stage was only partially successful against the sampling-campaign spatial profiles:

```
NH4-N profile objective:     0.23% improvement
NO3/NO2 profile objective:  88.20% improvement
```

Thus, the calibration acceptance criterion was achieved for DO after iterative adjustment, but the NH4-N profile was not reconciled. The AE3 N2O trajectory was calibrated and persisted, but pathway contribution percentages and environmental emission impacts were not quantified in this run.

The model should therefore be used cautiously for nitrogen prediction or optimisation until further work is completed on influent nitrogen characterisation, MLSS/SRT constraints, RAS/WAS solids inventory, internal recycle representation, and nitrogen profile validation.

Continuous monitoring and optimisation should focus on:

- DO in the aerobic zones
- NH4-N and NO3-N trends

- NO2-N where available
- MLSS and MLVSS
- WAS and RAS flows
- Actual aerobic SRT
- Internal recycle and anoxic DO carryover
- N2O concentrations and, preferably, N2O fluxes

In summary, the plant was successfully onboarded and calibrated in stages, but the calibration remains only partially successful: **DO is now well fitted, N2O is improved, and nitrogen requires further investigation before the model can be considered fully reliable for process control or optimisation.**

## S10.2 Technical Report — WWTP-B Plant Onboarding and Calibration Against Historical SCADA

**Plant configuration:** `plant_config.yaml`
**Active plant ID:** `plant_multi_basin_bnr`
**SCADA file:** `wwtp_b_scada_shaped.xlsx`
**Simulation / calibration window:** 20 days
**Prepared by:** Senior Wastewater Treatment Engineer

> **Revision note (2026-12-10):** The parameter set reported here is the accepted final WWTP-B calibration (staged DO -> nitrogen -> N2O calibration with `K_HS5` fixed at 5 and `K_AOBNO2` added to the N2O family). All tuned values, stage objectives, fit scores and conclusions were re-evaluated with this parameter set on the same 20-day cleaned SCADA record using the localise skill in assessment mode. The original agent output of this run is kept in `wwtp_report_20261210-122646_original.md`.

### 1. Executive Summary

**Final conclusion first** The WWTP-B multi-basin BNR model was successfully onboarded, historical SCADA was loaded and cleaned, and the localise calibration workflow was executed with parameter persistence enabled. The calibrated kinetic and oxygen-transfer parameters were saved successfully.

However, the post-calibration model fit is still not acceptable for operational confidence. Using the approximate acceptable fit-score threshold of 0.9:

- **DO fit improved but remains below target:** post-calibration fit score = **0.690** (from 0.567)
- **NH4-N fit worsened:** post-calibration fit score = **0.425** (from 0.698)
- **NO3 fit improved substantially but remains below target:** post-calibration fit score = **0.843** (from 0.642)
- **N2O trajectory objective improved by 69.0%** (0.1321 -> 0.0410)
- **Worst post-calibration fit score: 0.425**, driven by NH4-N

Therefore, while calibration completed and parameters were persisted, the model should not yet be considered fully calibrated for predictive control or compliance forecasting of effluent ammonia without further nitrification re-fitting.

**Why this assessment was conducted** The assessment was conducted to:

- Onboard the active WWTP-B plant model from `plant_config.yaml`.
- Load 20 days of historical SCADA data.
- Clean the SCADA record using `anomaly_clean`.
- Run the `localise` skill with calibration enabled.
- Persist tuned kinetic and oxygen-transfer parameters.
- Compare model fit before and after calibration for:
  - Dissolved oxygen, DO
  - Ammonium nitrogen, NH4-N

  - Nitrate nitrogen, NO3

**Key engineering finding** The model is structurally responsive to calibration, especially for nitrate/nitrite/heterotrophic kinetics, but the calibration exposed strong coupling between oxygen transfer, nitrification, and nitrogen species distribution.

With the accepted parameter set no DO regression remains: the final AE2 DO fit (0.690) is better than before calibration (0.567). The remaining coupling issue is that the faster AOB kinetics (`uAOB` 1.44 -> 1.71) oxidise ammonia too completely, so simulated NH4-N is below the measured mean.

**2. Key Indicators and Compliance** No site-specific regulatory consent limits were provided in the execution record. Therefore, the table below assesses two things separately:

1. **Model-fit status** against the stated calibration target of approximately **fit score $\geq$ 0.9**.
2. **Operational reasonableness** using general municipal activated-sludge BNR guidance where applicable.

### 2.1 Calibration-fit indicators

| Indicator | Measured Mean | Before Sim Mean | Before Fit Score | After Sim Mean | After Fit Score | Calibration-Fit Status |
| --- | --- | --- | --- | --- | --- | --- |
| NH4-N, mg/L NO3-N, mg/L DO, AE2 avg, mg/L TN, mg/L MLSS, mg/L SRT, d | 1.6485 4.4387 1.2172 Not available Not available Not available | 1.15 2.85 0.69 Not assessed Not assessed Not assessed | 0.698 0.642 0.567 Not assessed Not assessed Not assessed | 0.70 3.74 0.84 Not assessed Not assessed Not assessed | 0.425 0.843 0.690 Not assessed Not assessed Not assessed | FAIL: worsened after cal. FAIL: improved, <0.9 FAIL: improved, <0.9 Not assessable Not assessable Not assessable |

### 2.2 Fit before versus after calibration

| Metric | Measured Mean | Before Sim | Before Abs Err | Before Rel Err | After Sim | After Abs Err | After Rel Err |
| --- | --- | --- | --- | --- | --- | --- | --- |
| NH4-N, mg/L NO3-N, mg/L DO AE2, mg/L | 1.6485 4.4387 1.2172 | 1.15 2.85 0.69 | 0.4985 1.5887 0.5272 | 30.24% 35.79% 43.31% | 0.70 3.74 0.84 | 0.9485 0.6987 0.3772 | 57.54% 15.74% 30.99% |

### 2.3 Interpretation

- **NH4-N:** Calibration degraded the NH4-N fit. The simulated mean decreased from **1.15 mg/L** to **0.70 mg/L**, moving further away from the measured mean of **1.6485 mg/L**.
- **NO3-N:** Calibration significantly improved nitrate representation. The simulated mean increased from **2.85 mg/L** to **3.74 mg/L**, closer to the measured mean of **4.4387 mg/L**.
- **DO:** The DO fit improved. The simulated AE2 DO increased from **0.69 mg/L** to **0.84 mg/L**, still below the measured mean of **1.2172 mg/L**.
- **Overall:** The calibration was successful from a workflow and persistence standpoint, but not yet successful from a model-fit acceptance standpoint.

**3. Process and Iterative Actions** This section chronicles each major step executed in chronological order.

### Step 1 — Load and activate plant configuration   Tool used: `load_plant_config`

**Input parameters:**

```
config_path: plant_config.yaml
```

**Result / observation:**

- Status: `success`
- Active plant ID: `plant_multi_basin_bnr`
- Plant name: `Multi-basin BNR WWTP`
- Model activated successfully.
- Model structure:
  - 4 reactors
  - 13 state variables
  - Reactor names:
    - `AX1`
    - `AE1`
    - `AE2`
    - `CL1`
  - Tank types:
    - `AX1`: anoxic, `AX`
    - `AE1`: aerobic, `AE`
    - `AE2`: aerobic, `AE`
    - `CL1`: clarifier, `CL`
- Required SCADA input columns:
  - `InflowRate_m3d`
  - `AirFlow_AE1`
  - `AirFlow_AE2`
- Aeration modes:
  - `AE1`: airflow based
  - `AE2`: airflow based
- KLa parameter names:
  - `AE1`: `k_ae1`
  - `AE2`: `k_ae2`

**Engineering interpretation:**

The active model is a four-zone biological nutrient removal configuration with an anoxic zone, two aerobic zones, and a clarifier. The model has the required airflow inputs for oxygen-transfer calibration in both aerobic zones.

### Step 2 — Load historical SCADA data   Tool used: `load_data`

**Input parameters:**

```
path: wwtp_b_scada_shaped.xlsx
simulation_duration: 20
```

**Result / observation:**

- Status: `success`
- Data reference created: `df_1`
- Source type: wastewater
- Number of records loaded: **1920**
- Columns loaded:
  - `t`
  - `Inflow`
  - `AirFlow_AE1`

    - `AirFlow_AE2`
    - `DO_AE2`
    - `effluent_NH4`
    - `effluent_NO3`
    - `N2O_AE2`
- Load timestamp: `2026-12-10T11:13:31.387589`

**Engineering interpretation:**

The 20-day data set contained the essential drivers and response variables for model localization:

- Hydraulic loading: `Inflow`
- Aeration inputs: `AirFlow_AE1`, `AirFlow_AE2`
- Aerobic DO response: `DO_AE2`
- Effluent nitrogen response: `effluent_NH4`, `effluent_NO3`
- N2O signal: `N2O_AE2`

**Step 3 — Clean SCADA data using anomaly cleaning** **Tool used:** `anomaly_clean`

**Input parameters:**

```
data_ref: df_1
```

**Result / observation:**

- Output data reference: `df_2`
- Status: `outliers_removed`
- Anomaly status: no major anomalies detected
- Statistical outliers removed: **183**
- `has_anomalies`: `False`
- Severity: `none`
- Confidence: `0.95`

**Engineering interpretation:**

No major anomaly pattern was detected, but 183 statistical outliers were removed. This is appropriate before calibration because extreme SCADA spikes can distort kinetic parameter estimation, especially for DO, NH4-N, NO3-N, and N2O trajectories.

**Step 4 — Run localise skill with calibration and parameter persistence** **Tool used:** `skill::localise`

**Input parameters:**

```
historical_data_ref: df_2
simulation_duration: 20
calibrate: true
persist_calibrated: true
calibration_workers: 8
```

**Result / observation:**

The localise skill successfully executed calibration and persisted the calibrated parameter sets.

Overall localise summary

- All three assessed metrics were initially under-fit.
- Simulated means were below measured means.
- Fit scores were well below the acceptable approximate threshold of 0.9.
- Calibration prioritized:
    - Aerobic oxygen transfer

  - AOB kinetics
  - Nitrate/nitrite/heterotrophic kinetics
  - N2O kinetics
- Worst post-calibration fit score: **0.425**

Calibration stages executed

| Stage | Parameter Family | Objective Before | Objective After | Improvement | Persisted |
| --- | --- | --- | --- | --- | --- |
| DO N | oxygen_transfer | 0.08993776838 | 0.08634144007 | 4.00% 9.69% | Yes Yes |
| N N2O | AOB_kinetics | 0.05552360160 | 0.05014392920 | 51.37% 68.98% | Yes Yes |
| | nitrate_nitrite_ho | 0.06941534104 | 0.03375989099 | | |
| | n2o | 0.13209597932 | 0.04097070923 | | |

Objective Before = stage objective at the starting parameter set; Objective After = stage objective at the final accepted parameter set (all stages evaluated on the same cleaned 20-day record).

Calibrated parameters saved

The following parameter groups were successfully tuned and persisted.

Oxygen transfer

| Parameter | Original Value | Tuned Value |
| --- | --- | --- |
| k_ae1 k_ae2 | 9.1462743150 4.6722480525 | 9.1493463112 5.7566268261 |

AOB kinetics

| Parameter | Original Value | Tuned Value |
| --- | --- | --- |
| uAOB | 1.4366289732 | 1.7121100773 |

Nitrate/nitrite/heterotrophic kinetics

| Parameter | Original Value | Tuned Value |
| --- | --- | --- |
| uNOB K_NOBNO2 | 0.5061140182 0.4484381841 | 0.5156349605 0.1195786493 |
| etag2 etag3 K_HO | 0.1825990673 0.2605925903 | 0.1750967084 0.0839520070 |
| | 0.3600917746 | 0.9353706279 |

N2O kinetics

| Parameter | Original Value | Tuned Value |
| --- | --- | --- |
| etaAOBNN | 0.6376276419 0.0302014228 | 1.0201957747 0.1658550006 |
| etaAOBND | 0.1392438159 0.0111067644 | 0.1439316624 0.0407312560 |
| K_AOBNDO | 0.2000000000 0.0063768393 | 2.7341819968 0.0103994414 |
| K_AOBNNNO | 0.2258269538 | 0.0273760179 |
| K_AOBNO2 | | |
| K_HN2O etag5 | | |

Fit results before and after calibration

| Metric | Before Calibration | After Calibration | Engineering Comment |
| --- | --- | --- | --- |

| | | | |
|---|---|---|---|
| NH4-N NO3-N AE2 DO | sim=1.15, fit=0.698<br>sim=2.85, fit=0.642<br>sim=0.69, fit=0.567 | sim=0.70, fit=0.425<br>sim=3.74, fit=0.843<br>sim=0.84, fit=0.690 | Degraded; underpredicts NH4 Improved materially Improved; still underpred. |

Was a second or third prediction/calibration triggered due to non-compliance?

This workflow did not run separate sequential prediction tools after each failed fit. Instead, the `localise` skill performed a structured multi-stage calibration internally:

1. Oxygen-transfer calibration
2. AOB kinetic calibration
3. Nitrate/nitrite/heterotrophic calibration
4. N2O kinetic calibration

The iterative nature was therefore within the localise calibration process rather than external repeated prediction calls.

The final assessment still indicates non-acceptable model fit for the main assessed metrics, particularly NH4-N.

**Step 5 — Retrieve supporting literature and best-practice operating guidance** **Tool used:** `ask_doc`

**Input parameters:**

The literature query asked for established operating responses and best practices for correcting the observed diagnosis:

- Under-fit DO
- Under-fit NH4-N
- Under-fit NO3-N
- Coupled DO/nitrogen calibration
- Aeration control
- SRT
- RAS
- Feed-forward load control

**Result / observation:**

The literature retrieval confirmed the following:

- Aerobic DO should generally be controlled around typical nitrification-supporting ranges, commonly near **2.0 mg/L** for municipal activated-sludge nitrification design.
- DO near **1.2 mg/L measured** and **0.69 mg/L simulated** is low for robust nitrification design.
- AOB ammonia oxidation is limited by:
  - DO
  - NH4-N
  - Active AOB biomass
  - SRT
  - Temperature
- Aeration should use feedback DO control, preferably with feed-forward trim from:
  - Influent flow
  - Influent NH4-N or TKN load
  - COD load
- SRT is the primary biological control lever for nitrification stability.
- Typical design evaluations cover approximately **3–20 d SRT**, with low-temperature nitrification cases often checked at **10–15$^\circ$C** and with nitrification safety factors.

- MLSS values around **2500–3500 mg/L** are common in suspended-growth municipal design examples, depending on process configuration and loading.
- RAS should be used to maintain solids inventory and clarifier performance, not as a substitute for SRT control.
- Nitrification and denitrification must be balanced; increasing anoxic fraction or recycle can improve nitrate removal but may reduce effective aerobic sludge age or introduce oxygen into anoxic zones.

## 4. N2O Emission Analysis

**Applicability** N2O was included in the SCADA record as `N2O_AE2`, and the localise calibration included an N2O parameter family. Therefore, N2O is applicable to this calibration exercise.

However, the tool output provided N2O calibration objective improvement and tuned parameters, but it did not provide a pathway-resolved N2O emissions inventory or mass-based environmental impact estimate. Therefore, pathway dominance and contribution percentages cannot be quantified from the available execution record.

### N2O calibration result

| Parameter Family | Objective Before | Objective After | Improvement | Persisted |
| --- | --- | --- | --- | --- |
| n2o | 0.1320959793 | 0.0409707092 | 68.98% | Yes |

### N2O-related parameters tuned

| Parameter | Original Value | Tuned Value | Indicative Process Link |
| --- | --- | --- | --- |
| etaAOBNN | 0.6376276419 | 1.0201957747 | AOB nitrifier nitrification pathway factor |
| etaAOBND | 0.0302014228 | 0.1658550006 | AOB nitrifier denitrification pathway Oxygen |
| K_AOBNDO | 0.1392438159 | 0.1439316624 | sensitivity in AOB N2O process Nitric |
| K_AOBNNNO | 0.0111067644 | 0.0407312560 | oxide-related AOB N2O process Nitrite |
| K_AOBNO2 | 0.2000000000 | 2.7341819968 | sensitivity in AOB N2O process Heterotrophic |
| K_HN2O | 0.0063768393 | 0.0103994414 | N2O reduction/consumption Heterotrophic |
| etag5 | 0.2258269538 | 0.0273760179 | pathway adjustment factor |

**Engineering interpretation** The N2O calibration improved the N2O trajectory objective by **69.0%**, which indicates that the model became more consistent with the measured `N2O_AE2` time series.

Supplementary shape metrics for AE2 N2O (after a 2-day warm-up, sensor spikes $> 0.4$ mgN/L masked): RMSE **0.065 mgN/L**, correlation **0.58**, simulated/measured standard-deviation ratio **0.64**, and day/night mean ratio **4.3x** versus **12.6x** measured. Raising `K_AOBNO2` to 2.73 removed the nitrite saturation of the AOB nitrifier-denitrification pathway, so the diurnal nitrite and load signal now reaches N2O production; `etaAOBND` rose to 0.166 accordingly. The remaining gap is mainly structural: measured N2O lags influent flow by about 1.5 h and influent NH4 is represented as a constant concentration.

The N2O pathway parameters remain coupled with oxygen demand and nitrite, because:

- AOB-related N2O pathways are coupled to ammonia oxidation.
- Ammonia oxidation consumes oxygen.
- Changes to AOB kinetics and N2O pathway parameters can shift oxygen uptake rate.
- Altered oxygen uptake then affects DO, nitrification, nitrite accumulation, nitrate formation, and potentially N2O production.

**Dominant N2O pathways** The calibration touched parameters associated with both:

- AOB nitrifier nitrification / nitrifier-denitrification mechanisms
- Heterotrophic N2O transformation mechanisms

But the execution record did not provide explicit pathway contribution fractions. Therefore:

- **Dominant pathway:** Not quantified by the calibration output; the tuned values indicate that both the AOB nitrifier-nitrification pathway (`etaAOBNN` 1.02) and the nitrifier-denitrification pathway (`etaAOBND` 0.166, nitrite-sensitive via `K_AOBNO2` 2.73) are active.
- **Quantified pathway contributions:** Not available.
- **Environmental impact, e.g., kg CO2-e:** Not available from the calibration output.

**Recommendation for N2O follow-up** A subsequent emissions diagnostic should calculate:

- N2O production rate by pathway
- N2O emission flux from AE2
- N2O emission factor relative to influent TN load
- CO2-equivalent impact using an accepted global warming potential factor
- Sensitivity to DO, nitrite, ammonia loading, and aeration intensity

## 5. Actions Taken and Rationale

**5.1 Actions taken** The completed workflow included the following actions:

- Activated the WWTP-B multi-basin BNR model from `plant_config.yaml`.
- Loaded the 20-day historical SCADA record.
- Cleaned the data using `anomaly_clean`.
- Removed 183 statistical outliers.
- Ran model localization and calibration with:
  - `calibrate=true`
  - `persist_calibrated=true`
  - `calibration_workers=8`
  - `simulation_duration=20`
- Tuned and persisted parameter groups for:
  - Oxygen transfer
  - AOB kinetics
  - NOB / nitrate-nitrite / heterotrophic kinetics
  - N2O kinetics
- Retrieved best-practice operating guidance from reference literature.

**5.2 Rationale for oxygen-transfer calibration** The DO simulation underpredicted measured AE2 DO both before and after calibration, although calibration reduced the gap:

- Measured AE2 DO mean: **1.2172 mg/L**
- Simulated AE2 DO mean after calibration: **0.84 mg/L** (0.69 mg/L before)
- Final DO fit score: **0.690** (0.567 before)

This indicates that the model is not adequately representing either:

- Oxygen transfer capacity,
- Oxygen uptake demand,
- Airflow-to-KLa conversion,
- Probe location or sensor representativeness,
- Or the interaction of nitrification demand with aeration.

The literature guidance supports targeting more robust aerobic DO control for nitrification, commonly around **2.0 mg/L** in municipal activated-sludge design contexts.

**5.3 Rationale for AOB kinetic calibration** NH4-N was initially underpredicted and became more severely underpredicted after calibration:

- Measured NH4-N mean: **1.6485 mg/L**
- Before calibration simulated mean: **1.15 mg/L**
- After calibration simulated mean: **0.70 mg/L**

This suggests the calibrated AOB activity may be too strong relative to actual plant behaviour, or the model may be overestimating effective aerobic nitrification capacity after kinetic tuning.

Possible causes include:

- AOB maximum growth rate too high for actual temperature/process conditions.
- Effective aerobic SRT misrepresented.
- Actual DO limitation not adequately represented.
- Influent NH4/TKN load not fully represented in the input data.
- Hydraulic or mixing effects not captured by the four-reactor representation.

**5.4 Rationale for nitrate/nitrite/heterotrophic calibration** NO3-N improved substantially:

- Measured NO3-N mean: **4.4387 mg/L**
- Before calibration simulated mean: **2.85 mg/L**
- After calibration simulated mean: **3.74 mg/L**
- Fit score improved from **0.642** to **0.843**

This indicates that nitrate production and/or denitrification representation improved, but the model still does not reach the desired fit threshold.

**5.5 Rationale for N2O calibration** The model had N2O SCADA data available from AE2, and N2O kinetics were calibrated with persistence enabled.

The N2O objective improved from:

- **0.1320959793** before calibration
- to **0.0409707092** after calibration

This is a material improvement (69.0%). The final DO fit (0.690) is better than before calibration (0.567), so the N2O stage did not cause a DO regression. The nitrifier-denitrification pathway now consumes part of the AE nitrite (simulated AE NO2 ~3.5 mgN/L versus 3.6-4.05 mgN/L in grab samples).

**5.6 Supporting evidence from literature retrieval** The reference retrieval supported the following operational best practices:

- Maintain nitrification-supportive aerobic DO, commonly around **2.0 mg/L**.
- Use feedback DO control with feed-forward trim from influent flow and nitrogen load.
- Control SRT as the primary nitrification stability lever.
- Avoid using RAS as a substitute for SRT control.
- Maintain MLSS inventory within design range, commonly around **2500–3500 mg/L** for conventional suspended-growth systems, subject to site-specific loading and clarifier capacity.
- Balance nitrification and denitrification; do not optimize nitrate removal independently from aerobic sludge age and DO control.
- Avoid excessive oxygen carryover into anoxic zones because it can suppress denitrification and consume readily biodegradable COD.

## 6. Energy Analysis

**Applicability** A dedicated energy-consumption tool was not executed in this workflow. Therefore, quantitative blower energy consumption by control strategy is not available.

**Qualitative energy implications** Although energy was not calculated, the calibration results have important energy implications.

Oxygen-transfer parameters after calibration

| Parameter | Original Value | Tuned Value | Direction |
| --- | --- | --- | --- |
| k_ae1 k_ae2 | 9.1463 4.6722 | 9.1493 5.7566 | Slight increase Increase |

The increase in `k_ae2` suggests the calibration required greater effective oxygen transfer in AE2 to better represent the measured DO trajectory. In real operation, higher oxygen transfer may be achieved by:

- Increased airflow,
- Improved diffuser efficiency,
- Cleaner diffusers,
- Better airflow distribution,
- Adjusted blower control,
- Or corrected KLa representation in the model.

**Energy efficiency versus treatment performance** The key trade-off is:

- Higher DO/aeration generally improves nitrification resilience.
- Excessive aeration increases blower energy consumption.
- Excessive aeration can carry oxygen into anoxic zones and reduce denitrification efficiency.
- Low DO can increase NH4 breakthrough and may contribute to nitrite/N2O risk.

**Recommended future energy analysis** A future energy assessment should compare:

<table>
<tr><th>Strategy</th><th>Expected Energy Impact | Expected Treatment Impact</th></tr>
<tr><td>Fixed high DO setpoint Fixed low DO setpoint Feedback DO control Feed-forward NH4/TKN control Ammonia-based aeration</td><td>Higher blower energy | Robust nitrification Lower blower energy | Risk of NH4 breakthrough Moderate / optimized energy | Better DO stability Optimized for load changes | Better peak-load response Potential energy reduction | Good NH4 control if tuned</td></tr>
</table>

Recommended future tool execution:

- Calculate blower energy under historical airflow operation.
- Simulate feedback DO control.
- Simulate feed-forward aeration control using influent flow and NH4/TKN load.
- Compare energy per kg NH4-N removed and energy per $m^3$ treated.

## 7. Risk Points and Follow-Up Recommendations

**7.1 Main risk points** Risk 1 — Model still under-fit after calibration

The post-calibration worst fit score is **0.425**, well below the approximate target of **0.9**. This is not acceptable for reliable predictive use.

**Affected variable:** NH4-N<br>
**Risk:** The model may overpredict nitrification performance and underpredict effluent ammonia.

Risk 2 — DO/nitrogen coupling

Nitrogen and N2O kinetics alter oxygen demand. With the accepted parameter set the final DO fit improved (0.567 -> 0.690), but several parameters are only identifiable in combination (`uNOB`/`K_NOBNO2`; `K_HO`/`etag2`/`etag5`). A from-scratch rerun of the same staged calibration converged to a different parameter set with a poorer N2O and nitrite fit.

**Risk:** Sequential calibration may produce locally improved parameter groups that depend on the calibration path rather than on unique process behaviour.

**Recommendation:** Re-run calibration using either:

- Joint DO + nitrogen + N2O objective function, or
- Iterative loop with re-fitting of DO after nitrogen/N2O stages.

Risk 3 — NH4-N fit degraded

NH4-N fit declined from **0.698** to **0.425**.

**Risk:** The tuned AOB kinetics may now overstate ammonia oxidation, or the calibration may have biased nitrate improvement at the expense of ammonia representation.

**Recommendation:** Re-bound or jointly re-fit AOB kinetics with oxygen-transfer parameters.

Risk 4 — DO remains underpredicted

Final simulated DO is **0.84 mg/L** (0.69 mg/L before calibration), while measured DO is **1.2172 mg/L**.

**Risk:** Oxygen transfer, oxygen uptake, sensor mapping, or airflow-to-KLa conversion remains misrepresented.

**Recommendation:** Verify:

- AE2 DO probe location and mapping,
- Airflow units and scaling,
- Diffuser performance assumptions,
- KLa bounds,
- Temperature correction,
- Alpha factor assumptions,
- Oxygen uptake rate from COD and nitrification.

Risk 5 — Missing MLSS and SRT in fit assessment

MLSS and SRT were not included in the reported calibration-fit metrics.

**Risk:** Nitrogen kinetics may be calibrated to compensate for incorrect biomass inventory or sludge age.

**Recommendation:** Add MLSS, RAS, WAS, temperature, and SRT records into future calibration if available.

**7.2 Recommended operating parameter ranges** The following ranges are general municipal activated-sludge BNR guidance and should be reconciled with WWTP-B's design basis, licence requirements, and site-specific operating envelope.

<table>
<tr><th>Parameter</th><th>Typical Guideline Range</th><th>Purpose</th></tr>
<tr><td>Aerobic DO Low DO<br>caution zone SRT<br>Cold-weather SRT<br>MLSS Internal recycle<br>RAS rate</td><td colspan="2">~1.5–2.5 mg/L; often ~2.0 | Stable nitrification and oxygen control | <1.0 mg/L |<br>Risk of NH4 breakthrough and N2O formation | ~3–20 d general range | Maintain<br>nitrifier population | Often higher, e.g. >8–10 d | Protect slow AOB growth at low<br>temperature | ~2500–3500 mg/L typical | Maintain biomass inventory, subject to<br>design | Site-specific; practical cap | Balance nitrate removal and oxygen carryover<br>Site-specific | Maintain sludge blanket and solids inventory |</td></tr>
</table>

**7.3 Follow-up recommendations** Calibration recommendations

- Re-run calibration using a coupled objective for:
  - DO,
  - NH4-N,
  - NO3-N,
  - N2O.

- Revisit parameter bounds for:
  - `uAOB`,
  - `k_ae1`,
  - `k_ae2`,
  - `uNOB`,
  - `K_NOBNO2`,
  - heterotrophic denitrification factors.
- Add measured MLSS, SRT, RAS, WAS, and temperature if available.
- Validate whether the 20-day calibration period is representative of normal operation.
- Separate calibration and validation periods to check overfitting.

Operational recommendations

- Maintain aerobic DO in a nitrification-supportive range, typically around **2.0 mg/L**, unless site-specific optimization supports a lower setpoint.
- Use feedback DO control with feed-forward trim from:
  - Influent flow,
  - Influent NH4-N or TKN,
  - COD load,
  - Diurnal loading pattern.
- Use SRT as the primary control lever for nitrification stability.
- Confirm MLSS inventory and sludge age rather than allowing kinetic parameters to compensate for missing solids data.
- Avoid excessive oxygen carryover into anoxic zones.
- Monitor nitrite if possible, because nitrite accumulation can affect both nitrate fit and N2O production.

Monitoring recommendations

Ongoing monitoring should prioritize:

- AE1 and AE2 DO
- Influent flow
- Influent NH4-N or TKN
- Effluent NH4-N
- Effluent NO3-N
- Nitrite, if available
- MLSS
- RAS and WAS flows
- SRT
- Temperature
- N2O, where emissions management is required

**8. Final Conclusion** The WWTP-B plant model was successfully onboarded and calibrated against the 20-day cleaned historical SCADA data set. The workflow completed successfully, and the tuned kinetic and oxygen-transfer parameters were persisted.

However, acceptable calibration-fit performance was not achieved after the iterative calibration stages.

Final post-calibration fit scores were:

| Metric | Final Fit Score | Status vs ~0.9 Target |
| --- | --- | --- |
| NH4-N NO3-N AE2 DO N2O (objective) | 0.425 0.843 0.690 0.0410 (-69.0%) | Not acceptable Improved, but not target Improved, but not target Improved; corr 0.58 |

The calibration improved nitrate, DO and N2O representation but degraded ammonium representation. The most important technical issue is the coupling between oxygen transfer and nitrification kinetics: the faster

AOB kinetics needed for nitrate and DO drive simulated NH4-N below the measured mean. For N2O, the diurnal shape is captured only partially (day/night ratio 4.3x versus 12.6x measured) because of the ~1.5 h measured lag and the constant influent NH4 representation.

The saved calibration is useful as an intermediate calibrated parameter set, but the model should not yet be used for high-confidence operational optimization, compliance forecasting, or aeration control without further re-fitting.

The next recommended step is a coupled DO/NH4/NO3/N2O calibration, supported by MLSS, SRT, RAS, WAS, and temperature data, followed by validation on an independent SCADA period. Continuous monitoring and iterative optimization remain essential because nitrogen removal performance is highly sensitive to DO, SRT, biomass inventory, temperature, and load variability.

## S10.3 Technical Report — Systematic Overall Optimisation of WWTP-B BNR Plant

**Plant configuration:** active `plant_config.yaml`<br>
**Plant ID:** `plant_multi_basin_bnr`<br>
**SCADA source:** `wwtp_b_scada_shaped.xlsx`<br>
**Simulation duration:** 40 days<br>
**Optimisation objective:** balanced — minimise energy and greenhouse-gas emissions while maintaining permit compliance<br>
**Control dimensions optimised:** aeration, RAS, SRT<br>
**Compliance basis:** WWTP-B licence basis = **effluent TN and COD**. Effluent NH4-N is reported diagnostically only and is **not treated as a permit constraint**.

### 1. Executive Summary

**Final conclusion first** The recommended operating configuration is:

- **Aeration:** ammonia-based aeration control, `NH4-based setpoint = 4.5`
- **RAS ratio:** `2.0`
- **SRT:** `12 days`

This configuration is represented in the optimisation output as:

```
srt=12 | carried=aeration_mode={'control_mode': 'nh4_based', 'control_params':
 ↪  {'setpoint': 4.5}}, ras_ratio=2
```

**Compliance outcome** The recommended configuration is **compliant with the WWTP-B permit basis**, because:

- Effluent **TN = 5.45 mg/L**, below the TN limit of **15 mg/L**
- Effluent **COD = 25.9 mg/L**, below the COD limit of **100 mg/L**
- Effluent **NH4-N = 4.48 mg/L**, but NH4-N is **not a permit compliance criterion** for this licence and is therefore not flagged as non-compliance.

**Benefits versus current baseline** Over the 40-day simulation period:

| Metric | Current baseline | Recommended configuration | Reduction |
|:---|---:|---:|---:|
| Energy | 52,420.66 kWh | 42,031.54 kWh | 10,389.12 kWh, 19.8% |
| Total GHG | 303,458.34 kg CO2-e | 206,861.65 kg CO2-e | 96,596.69 kg CO2-e, 31.8% |
| Process GHG | 272,530.15 kg CO2-e | 182,063.04 kg CO2-e | 90,467.11 kg CO2-e, 33.2% |
| Electricity GHG | 30,928.19 kg CO2-e | 24,798.61 kg CO2-e | 6,129.58 kg CO2-e, 19.8% |

Indicative annualised savings, if the 40-day conditions are representative, are approximately:

- **94.8 MWh/year energy reduction**
- **881 t CO2-e/year total GHG reduction**

**Key risk statement** The recommended configuration deliberately trades some nitrification reserve for energy and GHG savings. TN remains comfortably compliant, but the effluent NH4-N concentration rises from 0.47 to 4.48 mg/L. This is **not a licence non-compliance**, but it is operationally important because it indicates reduced nitrification margin. Continued monitoring of TN, COD, NH4-N, DO, N2O, MLSS and clarifier performance is required.

**Why this assessment was conducted** The optimisation was undertaken to perform a systematic, overall assessment of all major operational control levers — aeration, RAS and SRT — to identify a lower-energy, lower-GHG operating point for WWTP-B while maintaining compliance with the plant's TN-based discharge licence.

## 2. Key Indicators and Compliance

### Compliance basis used in this report

- **TN limit:** 15 mg/L
- **COD limit:** 100 mg/L
- **NH4-N:** reported as a process/nitrification indicator only; **not a permit constraint**
- **DO, MLSS, SRT:** operational indicators; not direct effluent permit limits

### Baseline versus recommended configuration

| Indicator | Baseline result | Recommended result | Limit / guideline | Compliance interpretation |
| --- | ---: | ---: | ---: | --- |
| Effluent TN | 10.71 mg/L | 5.45 mg/L | 15 mg/L | Recommended configuration compliant |
| Effluent COD | 2.9 mg/L | 25.9 mg/L | 100 mg/L | Recommended configuration compliant |
| Effluent NH4-N | 0.47 mg/L | 4.48 mg/L | No WWTP-B permit limit applied | Diagnostic only; not non-compliance |
| Average aerobic DO | 1.46 mg/L in cleaned baseline assessment | Not separately reported for final recommended case | Typical nitrifying DO often around 1.5–2.0 mg/L; avoid prolonged low DO | Monitor closely |
| AE1 DO | 1.86 mg/L in cleaned baseline assessment | Not separately reported for final recommended case | Operational indicator | Monitor |
| AE2 DO | 1.05 mg/L in cleaned baseline assessment | Not separately reported for final recommended case | Low-DO/N2O caution region | Monitor |
| MLSS | Not available in optimisation result | Not available | Site-specific operating band required | Data gap; follow-up required |
| SRT | Baseline implicit/current | 12 d | Plant optimisation range 8–12 d | Within tested plant range |
| RAS ratio | Baseline implicit/current | 2.0 | Tested range 0.5–2.0 | Upper end of tested range |

**Compliance judgement** The recommended configuration is **compliant on TN and COD**.

Effluent NH4-N is not used as a permit compliance criterion in this assessment. However, the increase in NH4-N under the recommended low-energy strategy should be treated as an operational warning that the plant is closer to the nitrification boundary and should be protected with feedback control and monitoring.

**3. Process and Iterative Actions** The optimisation was not a single-step calculation. It involved an initial automated optimisation attempt, technical interpretation, explicit SCADA loading, cleaning, and a second systematic optimisation on the cleaned dataset.

**Step 1 — Initial optimise workflow using SCADA path and embedded preprocessing** **Tool used:** `skill::optimise`

**Input parameters:**

```
plant_id: plant_multi_basin_bnr
plant_config: active
scada_path: wwtp_b_scada_shaped.xlsx
preprocess:
  load_data: true
  simulation_duration: 40
  anomaly_clean: true
dimensions:
  - aeration
  - ras
  - srt
simulation_duration: 40
objective: balanced
constraints:
  permit_basis: TN
  enforce_tn_compliance: true
  enforce_cod_compliance: true
  treat_nh4_as_permit_constraint: false
report:
  - pareto_front_energy_vs_ghg_vs_compliance
  - recommended_configuration_vs_current_baseline
  - quantified_energy_reduction
  - quantified_ghg_reduction
```

**Result / observation:**

The first optimise call produced an operationally problematic result:

- The reported average aerobic DO was non-physical:

```
Average aerobic DO = -1.77e18 mg/L
AE1 DO = -3.54e18 mg/L
AE2 DO = -3.08e15 mg/L
```

- Effluent TN was approximately 47 mg/L, above the 15 mg/L TN limit.
- Effluent COD was approximately 304.6 mg/L, above the 100 mg/L COD limit.
- All Pareto-front options in that initial run were reported as non-compliant.
- Several aeration control simulations failed with the warning:

```
Realtime control failed: input_data must contain 'data_ref'
```

**Interpretation:**

This first run was not accepted as the final optimisation result because:

- The DO values were physically impossible.
- The aeration simulations had data-reference failures.
- No compliant Pareto solution was identified.
- The result indicated that a more explicit load-clean-optimise workflow was required.

**Iteration trigger:**

A second optimisation workflow was triggered because the first optimisation produced non-physical and non-compliant results.

### Step 2 — Technical literature and operating guidance query   Tool used: `ask_doc`

**Input purpose:**

The document query asked for established operating responses and best practices for:

- Aerobic DO / aeration control
- SRT
- RAS
- Feed-forward load control
- Correction of failed nitrification or oxygen limitation
- Typical setpoint ranges and mechanisms

**Key findings from the document response:**

The literature guidance indicated:

- High effluent NH4-N with essentially zero NO2-N and NO3-N is usually consistent with failed nitrification or severe oxygen limitation, provided nitrifier biomass is still present.
- Aerobic nitrification zones are commonly controlled around approximately **2 mg/L DO**, with higher values increasing energy demand.
- DO probes, valve signals, blower signals, controller scaling and model outputs should be validated when DO values are non-physical.
- SRT should be maintained within a nitrifying range and should not be reduced aggressively until nitrification stability is confirmed.
- RAS adjustment should be used to control clarifier solids inventory and biomass return, not as a substitute for aeration.
- Feed-forward control should use influent BOD/COD, ammonia/TKN, temperature and peak-load factors to pre-position aeration and sludge wasting.
- Alkalinity should be monitored because nitrification consumes alkalinity.
- Clarifier solids carryover should be assessed with MLSS, sludge blanket and settling data.

**How this informed the next step:**

The document results supported the decision to:

- Explicitly reload the SCADA file.
- Clean the dataset.
- Re-run the optimisation using the cleaned data reference.
- Treat NH4-N as an operational diagnostic only, not as the WWTP-B permit basis.
- Focus on maintaining TN and COD compliance while reducing energy and GHG.

### Step 3 — Explicit SCADA data loading   Tool used: `load_data`

**Input parameters:**

```
path: wwtp_b_scada_shaped.xlsx
simulation_duration: 40
```

**Result:**

```
input_data_ref: df_28
status: success
rows: 3840
columns:
  - t
  - Inflow
  - AirFlow_AE1
  - AirFlow_AE2
  - DO_AE2
  - effluent_NH4
  - effluent_NO3
  - N2O_AE2
```

**Observation:**

The SCADA file was successfully loaded for a 40-day analysis window.

**Step 4 — Anomaly cleaning** **Tool used:** `anomaly_clean`

**Input parameters:**

```
data_ref: df_28
```

**Result:**

```
input_data_ref after cleaning: df_29
status: outliers_removed
message: [OK] No anomalies detected. Removed 402 statistical outliers
has_anomalies: false
severity: none
confidence: 0.95
outliers_removed: 402
```

**Observation:**

No structural anomalies were detected, but 402 statistical outliers were removed. The cleaned dataset `df_29` was used for the final optimisation.

**Step 5 — Final systematic optimisation on cleaned data** **Tool used:** `skill::optimise`

**Input parameters:**

```
baseline_data_ref: df_29
dimensions:
  - aeration
  - ras
  - srt
simulation_duration: 40
objective: balanced
```

**Optimisation method:**

The optimiser used a single-pass greedy sequence:

```
aeration -> RAS -> SRT
```

This means the optimisation first evaluated aeration strategies, then carried the selected aeration condition into RAS testing, then carried the selected aeration and RAS conditions into SRT testing.

**Step 5A — Aeration optimisation** **Tool used:** `skill::optimise`, aeration dimension

**Aeration strategies tested included:**

- DO setpoint control:
  - 0.8, 1.15, 1.3, 1.5, 1.7, 1.85, 2.2 mg/L
- NH4-based aeration control:
  - Setpoints 1.0, 1.5, 2.17, 2.2, 2.8, 3.3, 3.33, 4.0, 4.5
- Intermittent aeration:
  - Duty-cycle and period combinations such as 0.3/6 h, 0.5/6 h, 0.6/3 h, 0.6/6 h, 0.6/9 h, 0.7/6 h, 0.8/6 h, 0.9/6 h
- Always-on multiplier control:
  - 0.3, 0.5, 0.7, 0.9, 1.1, 1.2

**Cleaned baseline diagnostic before aeration changes:**

```
Average aerobic DO = 1.46 mg/L
AE1 DO = 1.86 mg/L
AE2 DO = 1.05 mg/L
Effluent TN = 10.71 mg/L
Effluent COD = 2.9 mg/L
Effluent NH4-N = 0.47 mg/L
Effluent N2O = 0.0883 mg/L
```

**Observation:**

- The cleaned baseline was already TN- and COD-compliant.
- Very low aeration options achieved low energy and low apparent GHG but failed TN and/or COD.
- NH4-based aeration at a setpoint of 4.5 provided a strong reduction in energy and GHG while retaining TN and COD compliance.
- Some more strongly aerated options gave very low effluent nitrogen but at much higher energy.

**Selected aeration condition carried forward:**

```
aeration_mode = nh4_based
setpoint = 4.5
```

**Step 5B — RAS optimisation** **Tool used:** `skill::optimise`, RAS dimension

**Input condition carried from previous step:**

```
aeration_mode:
  control_mode: nh4_based
  control_params:
    setpoint: 4.5
```

**RAS ratios tested:**

```
0.5, 0.8, 1.0, 1.5, 2.0
```

**RAS results:**

| RAS condition | Energy, kWh | Total GHG, kg CO2-e | Process GHG, kg CO2-e | TN, mg/L | COD, mg/L | Compliance |
|---|---:|---:|---:|---:|---:|---|
| RAS 0.5 | 38,639.04 | 389,727.13 | 366,930.10 | 11.78 | 13.7 | Compliant |
| RAS 0.8 | 38,184.79 | 341,262.75 | 318,733.72 | 8.54 | 16.4 | Compliant |
| RAS 1.0 | 38,584.78 | 308,516.60 | 285,751.58 | 7.51 | 17.7 | Compliant |
| RAS 1.5 | 40,118.07 | 254,701.34 | 231,031.68 | 6.40 | 20.3 | Compliant |
| RAS 2.0 | 41,804.64 | 226,921.67 | 202,256.93 | 5.94 | 22.1 | Compliant |

**Observation:**

- Lower RAS ratios reduced energy but materially increased process GHG.
- Increasing RAS from 0.8 to 2.0 increased energy by approximately 3,620 kWh over 40 days but reduced total GHG by approximately 114,341 kg CO2-e.
- RAS = 2.0 gave the lowest GHG among the tested RAS cases and retained strong TN and COD compliance.

**Selected RAS condition carried forward:**

```
ras_ratio = 2.0
```

**Step 5C — SRT optimisation** **Tool used:** `skill::optimise`, SRT dimension

**Input condition carried from previous steps:**

```
aeration_mode:
  control_mode: nh4_based
  control_params:
    setpoint: 4.5
ras_ratio: 2.0
```

**SRT values tested:**

```
8 d, 10 d, 12 d
```

**SRT results:**

| SRT condition | Energy, kWh | Total GHG, kg CO2-e | Process GHG, kg CO2-e | TN, mg/L | COD, mg/L | Compliance |
|---|---:|---:|---:|---:|---:|---|
| SRT 8 d | 41,632.85 | 253,659.49 | 229,096.10 | 6.71 | 18.2 | Compliant |
| SRT 10 d | 41,804.64 | 226,921.67 | 202,256.93 | 5.94 | 22.1 | Compliant |
| SRT 12 d | 42,031.54 | 206,861.65 | 182,063.04 | 5.45 | 25.9 | Compliant |

**Observation:**

- Increasing SRT from 8 to 12 days slightly increased energy but substantially reduced total and process GHG.
- TN remained well below the 15 mg/L permit limit at all tested SRT values.
- COD remained well below the 100 mg/L permit limit at all tested SRT values.
- SRT = 12 days gave the best GHG outcome among the tested SRT options while maintaining relatively low energy.

**Selected final configuration:**

```
aeration_mode = nh4_based, setpoint = 4.5
ras_ratio = 2.0
SRT = 12 d
```

**4. Pareto Front — Energy vs GHG vs Compliance** The returned Pareto front contained compliant trade-off options only after the explicit load-clean-optimise workflow.

**Pareto-front configurations**

| Pareto option | Main control setting | Energy, kWh | Total GHG, kg $CO2$-e | Process GHG, kg $CO2$-e | Elec. GHG, kg $CO2$-e | TN, mg/L | COD, mg/L | Compliance |
|---|---|---:|---:|---:|---:|---:|---:|---|
| Aeration intermittent d0.6 p3 | Intermittent aeration, duty 0.6, period 3 h | 53,154.11 | 205,724.95 | 174,364.03 | 31,360.92 | 8.52 | 29.3 | Compliant |
| RAS 0.8 carried NH4-based 4.5 | NH4-based aeration 4.5, RAS 0.8 | 38,184.79 | 341,262.75 | 318,733.72 | 22,529.03 | 8.54 | 16.4 | Compliant |
| RAS 1.0 carried NH4-based 4.5 | NH4-based aeration 4.5, RAS 1.0 | 38,584.78 | 308,516.60 | 285,751.58 | 22,765.02 | 7.51 | 17.7 | Compliant |
| RAS 1.5 carried NH4-based 4.5 | NH4-based aeration 4.5, RAS 1.5 | 40,118.07 | 254,701.34 | 231,031.68 | 23,669.66 | 6.40 | 20.3 | Compliant |
| RAS 2.0 carried NH4-based 4.5 | NH4-based aeration 4.5, RAS 2.0 | 41,804.64 | 226,921.67 | 202,256.93 | 24,664.74 | 5.94 | 22.1 | Compliant |
| SRT 8, RAS 2, NH4-based 4.5 | SRT 8 d, RAS 2.0 | 41,632.85 | 253,659.49 | 229,096.10 | 24,563.38 | 6.71 | 18.2 | Compliant |
| SRT 10, RAS 2, NH4-based 4.5 | SRT 10 d, RAS 2.0 | 41,804.64 | 226,921.67 | 202,256.93 | 24,664.74 | 5.94 | 22.1 | Compliant |
| **SRT 12, RAS 2, NH4-based 4.5** | **Recommended** | **42,031.54** | **206,861.65** | **182,063.04** | **24,798.61** | **5.45** | **25.9** | **Compliant** |

**Interpretation of the Pareto front** The Pareto front shows three important trade-offs:

1. **Lowest-energy compliant option:**
   RAS 0.8 with NH4-based aeration 4.5:

   - Energy = 38,184.79 kWh
   - Total GHG = 341,262.75 kg CO2-e
     This saves energy but has high process GHG.

2. **Lowest-GHG compliant option on the returned front:**
   Intermittent aeration d0.6 p3:

   - Energy = 53,154.11 kWh
   - Total GHG = 205,724.95 kg CO2-e
     This has slightly lower total GHG than the recommended option but uses much more energy.

3. **Best balanced compromise:**
   SRT 12, RAS 2.0, NH4-based aeration 4.5:

   - Energy = 42,031.54 kWh

- Total GHG = 206,861.65 kg $CO2$-e
  This is only approximately 1,137 kg $CO2$-e higher than the lowest-GHG Pareto option, but saves approximately 11,123 kWh compared with that option.

Therefore, the selected recommendation is not the absolute minimum-energy point and not the absolute minimum-GHG point. It is the best balanced point because it delivers large GHG reduction with much lower energy than the lowest-GHG intermittent-aeration case.

## 5. Recommended Configuration Versus Current Baseline

### Direct comparison

| Metric | Current baseline | Recommended configuration | Change |
|:---|---:|---:|---:|
| Aeration control | Current / baseline | NH4-based, setpoint 4.5 | Changed |
| RAS ratio | Current / baseline | 2.0 | Increased / set to upper tested range |
| SRT | Current / baseline | 12 d | Set to upper tested range |
| Energy | 52,420.66 kWh | 42,031.54 kWh | -10,389.12 kWh |
| Total GHG | 303,458.34 kg CO2-e | 206,861.65 kg CO2-e | -96,596.69 kg CO2-e |
| Process GHG | 272,530.15 kg CO2-e | 182,063.04 kg CO2-e | -90,467.11 kg CO2-e |
| Electricity GHG | 30,928.19 kg CO2-e | 24,798.61 kg CO2-e | -6,129.58 kg CO2-e |
| Effluent TN | 10.71 mg/L | 5.45 mg/L | Improved by 5.26 mg/L |
| Effluent COD | 2.9 mg/L | 25.9 mg/L | Increased but still compliant |
| Effluent NH4-N | 0.47 mg/L | 4.48 mg/L | Increased; diagnostic only |

**Quantified reductions** Over 40 days:

- **Energy reduction:**
  `52,420.66 - 42,031.54 = 10,389.12 kWh`
  Equivalent to **19.8% reduction**

- **Total GHG reduction:**
  `303,458.34 - 206,861.65 = 96,596.69 kg CO2-e`
  Equivalent to **31.8% reduction**

- **Process GHG reduction:**
  `272,530.15 - 182,063.04 = 90,467.11 kg CO2-e`
  Equivalent to **33.2% reduction**

- **Electricity-related GHG reduction:**
  `30,928.19 - 24,798.61 = 6,129.58 kg CO2-e`
  Equivalent to **19.8% reduction**

### Compliance margin under recommended configuration

| Parameter | Recommended value | Limit | Margin |
|:---|---:|---:|---:|
| TN | 5.45 mg/L | 15 mg/L | 9.55 mg/L below limit |
| COD | 25.9 mg/L | 100 mg/L | 74.1 mg/L below limit |

The TN margin is substantial. COD remains comfortably compliant despite increasing relative to the very low baseline value.

## 6. N2O Emission Analysis

**Available N2O / GHG information** The optimisation output reports:

- Total GHG
- Process GHG
- Electricity-related GHG
- Effluent N2O concentration for the cleaned baseline assessment:
  - `effluent N2O = 0.0883 mg/L`

The process GHG component is treated as the N2O-dominated component for this assessment, consistent with the user's framing that greenhouse-gas emissions are N2O-dominated.

**Process GHG dominance**

| Case | Total GHG, kg CO2-e | Process GHG, kg CO2-e | Electricity GHG, kg CO2-e | Process share |
| --- | ---: | ---: | ---: | ---: |
| Baseline | 303,458.34 | 272,530.15 | 30,928.19 | 89.8% |
| Recommended | 206,861.65 | 182,063.04 | 24,798.61 | 88.0% |

The GHG inventory is dominated by process emissions in both cases.

**N2O-dominated process emission reduction** The recommended configuration reduces process GHG from:

`272,530.15 kg CO2-e to 182,063.04 kg CO2-e`

This is a reduction of:

`90,467.11 kg CO2-e over 40 days`

or:

`33.2%`

**Pathway interpretation** The optimisation result did not provide explicit mechanistic N2O pathway splits, such as:

- AOB hydroxylamine oxidation pathway
- AOB nitrifier-denitrification pathway
- Heterotrophic denitrification pathway
- Stripping versus liquid-phase N2O accumulation

Therefore, pathway contributions cannot be numerically separated from the available output.

However, the operating patterns suggest the following qualitative mechanisms:

- **Low DO and transient oxygen limitation** can increase N2O risk, especially through nitrifier-denitrification and incomplete nitrification/denitrification pathways.
- The cleaned baseline had:
  - Average aerobic DO = 1.46 mg/L
  - AE2 DO = 1.05 mg/L
    This is near a low-DO caution region, so close monitoring of N2O is warranted.
- Very low aeration strategies produced low energy but failed TN and/or COD compliance; these are not acceptable despite potentially low reported total GHG.
- Higher RAS and higher SRT reduced process GHG in the final optimisation sequence.
- Increasing SRT from 8 to 12 days, with NH4-based aeration and RAS 2.0, reduced process GHG from 229,096.10 to 182,063.04 kg CO2-e.

**Operational linkage** The selected strategy appears to reduce $N2O$-dominated process GHG by:

- Avoiding excessive aeration energy
- Maintaining enough aeration for TN compliance
- Using RAS 2.0 to improve process stability and reduce process GHG
- Using SRT 12 days to improve biological stability and reduce process GHG

The main risk is that NH4-N is higher under the recommended strategy, indicating less nitrification reserve. Although this is not a permit issue for WWTP-B, it should be watched because deteriorating nitrification can affect TN and N2O dynamics under high load, cold weather, or sensor drift.

## 7. Actions Taken and Rationale

**Action 1 — Explicitly load and clean SCADA data** **Action taken:**

- Loaded 40 days of SCADA data.
- Removed 402 statistical outliers.
- Used cleaned dataset `df_29` for final optimisation.

**Rationale:**

The initial embedded preprocess optimisation produced non-physical DO values and non-compliant results. The explicit load-clean-optimise workflow produced credible baseline conditions and a compliant Pareto front.

**Action 2 — Optimise aeration first** **Action taken:**

Tested multiple aeration strategies:

- DO setpoint control
- NH4-based control
- Intermittent aeration
- Always-on multiplier control

**Rationale:**

Aeration is generally the dominant energy consumer in activated-sludge BNR systems and directly affects nitrification, denitrification, N2O formation and electricity emissions.

The document guidance supported maintaining sufficient aerobic DO for nitrification, commonly around 1.5–2.0 mg/L or approximately 2 mg/L in nitrifying zones, while avoiding unnecessary over-aeration.

**Selected aeration strategy:**

```
NH4-based aeration control, setpoint = 4.5
```

This retained TN compliance while reducing energy and GHG.

**Action 3 — Optimise RAS after aeration** **Action taken:**

Tested RAS ratios:

```
0.5, 0.8, 1.0, 1.5, 2.0
```

**Rationale:**

RAS affects solids inventory, biomass return and clarifier behaviour. The literature guidance emphasised that RAS should be adjusted with reference to clarifier solids inventory, sludge blanket, MLSS and settling performance.

**Selected RAS ratio:**

```
RAS = 2.0
```

This increased energy slightly compared with lower RAS options but substantially reduced process GHG and maintained TN/COD compliance.

#### Action 4 — Optimise SRT after aeration and RAS

**Action taken:**

Tested SRT values:

```
8 d, 10 d, 12 d
```

**Rationale:**

SRT controls biomass age, nitrifier retention, endogenous activity and biological stability. The document guidance indicated that SRT should remain in a nitrifying range and should not be reduced purely for energy savings if nitrification or TN compliance may be at risk.

**Selected SRT:**

```
SRT = 12 d
```

SRT 12 days gave the lowest total and process GHG of the SRT cases while maintaining strong TN and COD compliance.

#### Action 5 — Apply WWTP-B-specific compliance logic

**Action taken:**

Compliance was judged on:

- TN
- COD

NH4-N was reported but not used as a permit limit.

**Rationale:**

The user explicitly specified that WWTP-B's licence is TN-based and that effluent NH4 speciation is not a permit constraint. Therefore, high NH4-N was not treated as non-compliance.

## 8. Energy Analysis

### Energy use by major candidate options

| Configuration | Energy, kWh | Difference from baseline | Compliance |
| --- | ---: | ---: | --- |
| Baseline | 52,420.66 | — | Compliant |
| Lowest-energy compliant Pareto option: RAS 0.8, NH4-based 4.5 | 38,184.79 | -14,235.87 kWh | Compliant |
| RAS 1.0, NH4-based 4.5 | 38,584.78 | -13,835.88 kWh | Compliant |
| RAS 1.5, NH4-based 4.5 | 40,118.07 | -12,302.59 kWh | Compliant |
| RAS 2.0, NH4-based 4.5 | 41,804.64 | -10,616.02 kWh | Compliant |
| **Recommended: SRT 12, RAS 2.0, NH4-based 4.5** | **42,031.54** | **-10,389.12 kWh** | **Compliant** |
| Lowest-GHG Pareto option: intermittent d0.6 p3 | 53,154.11 | +733.45 kWh | Compliant |

**Energy-performance trade-off** The lowest-energy compliant Pareto option was RAS 0.8 with NH4-based aeration 4.5. However, its total GHG was high:

```
Energy = 38,184.79 kWh
Total GHG = 341,262.75 kg CO2-e
```

This is lower energy than the recommended case but has much higher GHG.

The lowest-GHG compliant Pareto option was intermittent aeration d0.6 p3:

```
Energy = 53,154.11 kWh
Total GHG = 205,724.95 kg CO2-e
```

This has slightly lower GHG than the recommended case but uses significantly more energy.

The recommended configuration gives the best balanced outcome:

```
Energy = 42,031.54 kWh
Total GHG = 206,861.65 kg CO2-e
```

Compared with the lowest-GHG Pareto option, the recommended configuration:

- Uses **11,122.57 kWh less energy**
- Has only **1,136.70 kg CO2-e more total GHG**

Therefore, the recommended configuration is a more energy-efficient GHG-reduction strategy.

### 9. Risk Points and Follow-Up Recommendations

**Main risk points** 1. Reduced nitrification reserve

The recommended configuration increases effluent NH4-N from 0.47 to 4.48 mg/L. This is not an WWTP-B permit non-compliance, but it indicates the plant is operating closer to the nitrification boundary.

**Risk triggers:**

- Cold weather
- Increased influent TKN / ammonia load
- Aeration equipment fouling
- DO sensor drift
- Alkalinity depletion
- High wet-weather flows
- Toxic inhibition

**Recommendation:**

Maintain NH4-N monitoring as an operational guardrail even though it is not a permit limit.

2. DO stability and sensor reliability

The first optimisation attempt produced non-physical DO values, and the cleaned baseline showed AE2 DO around 1.05 mg/L.

**Recommendation:**

- Validate DO probes.
- Check blower signal scaling.
- Check air valve position feedback.
- Confirm airflow meters.
- Maintain aerobic DO high enough to protect nitrification during load peaks.
- Use NH4/DO feedback guardrails.

Typical operating target:

```
Nitrifying aerobic zones: approximately 1.5-2.0 mg/L DO, often around 2 mg/L
```

Avoid extended operation below approximately 1 mg/L in nitrifying zones unless N2O and TN performance are confirmed stable.

3. N2O risk under low-oxygen or transient conditions

Although the recommended configuration reduces process GHG materially, $N2O$ can be sensitive to:

- Low DO
- Rapid aeration cycling
- Nitrite accumulation
- Incomplete denitrification
- Carbon limitation
- Excessive oxygen carryover into anoxic zones

**Recommendation:**

Monitor:

- Online or periodic N2O where available
- NO2-N
- NO3-N
- NH4-N
- DO profiles
- Aeration cycling frequency
- Influent COD/TN ratio

4. RAS at upper tested range

The recommendation uses:

```
RAS ratio = 2.0
```

This is the upper end of the tested range.

**Recommendation:**

Before full-scale adoption, verify:

- Clarifier sludge blanket
- MLSS
- Return sludge concentration
- Sludge volume index / settleability
- Hydraulic loading
- Solids loading
- Effluent suspended solids, if available

RAS should not be increased blindly if clarifier hydraulics or solids loading become limiting.

5. COD increase from baseline

COD increases from:

```
2.9 mg/L to 25.9 mg/L
```

This remains well below the 100 mg/L limit but should be monitored.

**Recommendation:**

Track COD and TSS together. If COD increases due to solids carryover rather than soluble COD, clarifier operation and RAS/WAS balance should be reviewed.

6. MLSS data gap

MLSS was not available in the optimisation output.

**Recommendation:**

Include MLSS and preferably MLVSS in future optimisation runs. MLSS is needed to confirm whether the recommended SRT and RAS settings are practically achievable without excessive solids inventory or clarifier stress.

**Recommended operating ranges and guidelines**

| Parameter | Recommended operating guidance |
| --- | --- |
| Effluent TN | Maintain below 15 mg/L; operational alarm before approaching limit, e.g. 12 mg/L |
| Effluent COD | Maintain below 100 mg/L; investigate sustained increases above baseline |
| Effluent NH4-N | Not a permit limit, but monitor as nitrification-reserve indicator |
| Aerobic DO | Typically maintain around 1.5–2.0 mg/L in nitrifying zones; avoid prolonged low DO |
| RAS ratio | Recommended 2.0 from optimisation, but verify clarifier solids performance |
| SRT | Recommended 12 d within tested 8–12 d range |
| MLSS | Establish site-specific range; include in future optimisation |
| N2O | Monitor especially during low DO, intermittent aeration, high NH4-N or nitrite accumulation |
| Feed-forward variables | Influent flow, COD/BOD, TKN/NH4-N, temperature, alkalinity |

**10. Final Conclusion** The systematic optimisation of the WWTP-B BNR plant across aeration, RAS and SRT identified the following recommended configuration:

```
NH4-based aeration control, setpoint 4.5
RAS ratio = 2.0
SRT = 12 days
```

This configuration is **compliant with WWTP-B's TN-based licence basis**:

- TN = 5.45 mg/L, below the 15 mg/L limit
- COD = 25.9 mg/L, below the 100 mg/L limit
- NH4-N = 4.48 mg/L, reported diagnostically only and not treated as permit non-compliance

Compared with the current cleaned-data baseline, the recommended configuration reduces:

- Energy by **10,389 kWh over 40 days**, or **19.8%**
- Total GHG by **96,597 kg CO2-e over 40 days**, or **31.8%**
- Process GHG by **90,467 kg CO2-e over 40 days**, or **33.2%**

Compliance was achieved in the final optimisation only after the workflow was iterated: the initial automated optimise call produced non-physical DO results and non-compliant outcomes, so the SCADA data were explicitly loaded, cleaned with `anomaly_clean`, and the optimisation was re-run on the cleaned data reference `df_29`.

The recommended configuration should therefore be treated as a strong operational optimisation candidate, but not as a set-and-forget operating mode. Continuous monitoring of TN, COD, NH4-N, DO, MLSS, clarifier condition and N2O is required to protect compliance and maintain the energy/GHG benefits under changing load, temperature and process conditions.

## S10.4 Technical Report: WWTP-A Wet-Weather Effluent Ammonia and COD Excursion Diagnosis and Remediation

**1. Executive Summary** **Final conclusion:**
Effluent ammonia compliance is projected to be restored after applying **NH4-based aeration control with a 2.0 mg/L control setpoint**. The remediation reduced modelled effluent ammonia from **7.85 mgN/L to 3.54 mgN/L**, bringing it below the **5.0 mgN/L permit limit**. COD also improved from **3.2 mg/L to 1.4 mg/L**. No permit violations were detected in the post-remediation scenario.

**Primary diagnosed root cause:**
The excursion was caused by a **wet-weather hydraulic and ammonia load increase that exceeded**

**the available nitrification capacity**, while the aeration response remained mostly flat. This created an oxygen-demand / nitrification-capacity imbalance and led to ammonia breakthrough.

**Key causal chain from the 15-minute SCADA data in `df_1`:**

- Inflow increased significantly:
  - `InflowRate_m3d` increased by **56.7%**
- Aeration response was weak or mostly flat:
  - `AirFlow_AE1` increased only **0.5%**
  - `AirFlow_AE2` increased only **1.8%**
  - `Reaeration Cell Airflow` increased **0.0%**
  - `AirFlow_AE3` increased **22.4%**, but this was not enough to prevent ammonia breakthrough
- Effluent ammonia increased:
  - `Ammonia` increased by **59.0%**
  - **1.3% of samples exceeded the 5.0 mgN/L permit**

**Recommended ongoing controls:**

- Maintain ammonia-responsive aeration during wet-weather peaks.
- Use influent flow and ammonia load as feed-forward signals where available.
- Monitor effluent NH4-N, DO, COD, TN, airflow, and solids inventory.
- If ammonia begins to rise again, escalate to RAS/SRT support and nitrification-capacity review.

This assessment was conducted because the plant experienced repeated wet-weather flow peaks, with effluent ammonia exceeding the **5 mgN/L permit** and COD also spiking during the same operating window.

## 2. Key Indicators and Compliance

**2.1 Final Performance Summary** The remediation was evaluated using the active plant configuration and the SCADA window referenced as `df_1`. The control action was applied through the control skill using a 40-unit simulation period and an escalation ladder. Compliance was restored at the first rung, aeration control, so no RAS or SRT escalation was required.

| Indicator | Baseline / Before Remediation | After Remediation | Change | Compliance Limit | Compliance Status |
| --- | ---: | ---: | ---: | ---: | --- |
| Effluent NH4-N | 7.85 mgN/L | 3.54 mgN/L | -4.31 mgN/L / -54.9% | 5.0 mgN/L | **Compliant after remediation** |
| Effluent TN | 10.34 mgN/L | 6.76 mgN/L | -3.58 mgN/L / -34.6% | Not provided | Improved; compliance limit unavailable |
| Effluent COD | 3.2 mg/L | 1.4 mg/L | -1.8 mg/L / -56.2% | Not provided | Improved; compliance limit unavailable |
| Effluent DO | 0.30 mg/L | 0.22 mg/L | -0.08 mg/L / -26.7% | Not provided | Low; monitor closely |
| MLSS | Not available from reported tool output | Not available | N/A | Site-specific | Not assessed |
| SRT | Not available from reported tool output | Not changed; escalation not required | N/A | Site-specific nitrification SRT required | Not directly assessed |

### 2.2 Compliance Interpretation

- **NH4-N:** Non-compliant before remediation; compliant after remediation.

- **COD:** Improved substantially after the aeration-control remediation. No COD permit limit was provided, so formal COD compliance cannot be confirmed.
- **TN:** Improved as a secondary benefit of improved nitrification and process stability. No TN limit was provided.
- **DO:** The reported effluent DO remains low. Although the ammonia result is compliant, low DO should be monitored because it may indicate continuing oxygen-transfer limitation or process zones operating close to oxygen depletion.
- **MLSS and SRT:** Not available in the reported results. These remain important follow-up parameters because nitrification resilience depends strongly on aerobic SRT and biomass inventory.

**3. Process and Iterative Actions** The plant configuration was already active and was not reloaded. The assessment proceeded using the available data reference `df_1`.

**Step 1 — Diagnosis of the SCADA Window** **Tool used:** `skill::diagnose`

**Input parameters:**

```
data_ref: df_1
```

**Data evaluated:**

```
Data shape: 768 rows x 7 variables
Sampling interval: 15 minutes
Approximate duration: 8 days
```

**Main diagnostic finding:**

The diagnostic tool detected one anomaly. The top cause was:

> Increased hydraulic/ammonia loading exceeded available nitrification capacity.

**Detected anomaly:**

```
effluent_NH4: 1.3% of samples exceed permit value of 5.0 mgN/L
```

**Root-cause chain identified:**

```
Inflow/load increase
-> nitrification capacity / oxygen demand imbalance with mostly flat aeration response
-> effluent ammonia breakthrough
```

**Early-to-late window changes:**

| Channel | Early Mean | Late Mean | Percent Change | z-score | Direction |
|---|---:|---:|---:|---:|---|
| InflowRate_m3d | 14,581.2106 | 22,845.8985 | +56.7% | 1.14 | Up |
| Ammonia | 0.5989 | 0.9522 | +59.0% | 0.49 | Up |
| AirFlow_AE3 | 596.3455 | 729.8306 | +22.4% | 0.44 | Up |
| AirFlow_AE2 | 911.6704 | 928.4740 | +1.8% | 0.05 | Up |
| AirFlow_AE1 | 1,789.5993 | 1,798.2209 | +0.5% | 0.03 | Up |
| Reaeration Cell Airflow | 211.7464 | 211.7496 | +0.0% | 0.00 | Up |

**Interpretation:**

- The plant received a substantial wet-weather hydraulic load increase.
- The aeration system did not respond proportionally to the increased oxygen demand.
- AE1, AE2, and reaeration airflow were nearly unchanged despite the higher load.
- AE3 increased, but not enough to prevent nitrification stress.
- The result was ammonia breakthrough in the effluent.

**Recommendation from diagnosis:**

| Recommended Action | Target / Reason | Expected Effect | Risk |
| --- | --- | --- | --- |
| Tune aeration | Increased loading exceeded nitrification capacity | Increase oxygen transfer and nitrification capacity | Excessive aeration could increase energy use; if NH4 remains elevated, SRT/process-capacity review is needed |

**Outcome of Step 1:**

The diagnosis supported aeration control as the first corrective action. Because the causal chain pointed to oxygen-transfer limitation under wet-weather loading, the next step was to retrieve operating guidance for aeration, SRT, RAS, and feed-forward response.

**Step 2 — Literature and Best-Practice Review** **Tool used:** `ask_doc`

**Input question summary:**

```
Given the diagnosis of wet-weather inflow/load increase, mostly flat aeration response,
and effluent ammonia breakthrough, what are established operating responses and best
practices for municipal activated-sludge BNR systems?
```

**Key guidance returned:**

1. **Treat the event as transient nitrification overload.**
   - Higher hydraulic and ammonia load increases oxygen demand.
   - Wet-weather flow can reduce effective nitrification capacity and aerobic contact time.

2. **Increase aeration in aerobic nitrification zones.**
   - Nitrification is oxygen-sensitive.
   - Typical nitrifying DO setpoint should be near or above **2 mg O2/L**, especially during peaks.

3. **Use dynamic or feed-forward aeration control.**
   - Influent flow and ammonia loading should be used to raise aeration before effluent ammonia rises.
   - Average-load aeration control may miss peak NH4-N excursions.

4. **Maintain adequate aerobic SRT.**
   - Total SRT can overstate nitrifier retention if large unaerated fractions exist.
   - If ammonia remains high after aeration correction, increase aerobic SRT or reduce wasting.

5. **Manage RAS and wasting to preserve nitrifier inventory.**
   - RAS and WAS should be controlled to maintain solids inventory during high-flow periods.
   - RAS escalation is secondary to immediate oxygen-transfer correction unless solids washout or clarifier stress is evident.

6. **Maintain pH and alkalinity.**
   - Recommended pH range for nitrification: approximately **7.0 to 8.5**.
   - Residual alkalinity target: approximately **50 mg/L as CaCO3**.

**References cited by the document tool included:**

- Metcalf & Eddy, *Wastewater Engineering: Treatment and Resource Recovery*, 5th edition.
- Grady et al., *Biological Wastewater Treatment*, 3rd edition.
- *Biological Wastewater Treatment: Principles, Modeling and Design.*

**Outcome of Step 2:**

The literature review supported the diagnosis and confirmed the selected first-line remediation: **increase and automate the aeration response using ammonia-based control**, with RAS and SRT escalation reserved for unresolved ammonia non-compliance.

### Step 3 — Remediation Control Simulation / Application

**Tool used:** `skill::control`

**Input parameters:**

```
baseline_data_ref: df_1
simulation_duration: 40
escalate: True

aeration_control:
  mode: nh4_based
  control_params:
    setpoint: 2.0

escalation ladder:
  Rung 1: Aeration control only
  Rung 2: Add RAS support if NH4 remains non-compliant
          extra_params:
            ras_ratio: 1.5
  Rung 3: Add SRT support if NH4 remains non-compliant
          extra_params:
            SRT: 18
```

**Selected remediation:**

```
Switch to NH4-based aeration control with a 2.0 mg/L setpoint.
```

**Reason for selecting this approach:**

- The diagnosis showed a flow/load-driven nitrification oxygen-demand increase.
- Existing aeration did not increase sufficiently during the wet-weather period.
- Literature guidance supports nitrifying-zone DO near or above 2 mg/L and dynamic aeration response to ammonia/load.
- Aeration control is the fastest corrective response for oxygen-limited nitrification.
- RAS and SRT changes are slower and were retained as escalation steps only if aeration alone failed.

**Control result:**

The escalation stopped at **rung 1 of 3**, meaning aeration control alone restored compliance.

```
Resolved at rung: 1
Rung label: aeration
NH4-N after remediation: 3.54 mgN/L
Compliant: True
Violations detected: None
```

**Before vs after results:**

| Parameter | Before | After NH4-Based Aeration Control | Percent Change |
| --- | ---: | ---: | ---: |
| NH4-N | 7.85 mgN/L | 3.54 mgN/L | -54.9% |
| TN | 10.34 mgN/L | 6.76 mgN/L | -34.6% |
| COD | 3.2 mg/L | 1.4 mg/L | -56.2% |
| DO | 0.30 mg/L | 0.22 mg/L | -26.7% |

**Compliance result:**

- **NH4-N permit limit:** 5.0 mgN/L
- **Before remediation:** 7.85 mgN/L, non-compliant
- **After remediation:** 3.54 mgN/L, compliant
- **Compliance restored:** Yes

**Was a second or third prediction/control rung triggered?**

No. The control skill was configured with escalation, but the first-rung aeration intervention achieved compliance. Therefore:

- RAS ratio increase to 1.5 was **not applied**.
- SRT increase to 18 days was **not applied**.
- No second or third control prediction was needed after compliance was restored at the aeration rung.

**4. N2O Emission Analysis** A dedicated N2O emissions analysis was **not performed** during this workflow, and no N2O-specific production-pathway output was returned by the tools.

However, from a process-risk perspective, the diagnosed operating condition is relevant to N2O risk:

- Wet-weather load peaks increased oxygen demand.
- Aeration response was mostly flat.
- Low-DO or oxygen-limited nitrification can increase risk of incomplete ammonia oxidation and nitrite accumulation.
- Nitrite accumulation under low DO can contribute to N2O generation through nitrifier denitrification and incomplete nitrification pathways.

Because no N2O model output was generated, pathway contributions cannot be quantified here. If greenhouse-gas performance is a concern, a follow-up N2O assessment should be performed using:

- Aerobic-zone DO profile
- NH4-N and NO2-N concentrations
- Intermittent aeration status
- Nitrite accumulation indicators
- Influent load and internal recycle data

**5. Actions Taken and Rationale**

**5.1 Operational Adjustment Applied** The applied remediation was:

```
NH4-based aeration control
Control setpoint: 2.0 mg/L
Simulation duration: 40
Escalation enabled, but not needed beyond aeration
```

**5.2 Rationale** The intervention directly targeted the diagnosed bottleneck: insufficient aeration response to wet-weather hydraulic and ammonia load increase.

**Supporting evidence from diagnosis:**

- Inflow increased by **56.7%**.
- Effluent ammonia increased by **59.0%**.
- AE1, AE2, and reaeration airflow were nearly flat.
- Only AE3 showed a meaningful increase, but this was not sufficient.
- Effluent NH4 exceeded the 5.0 mgN/L permit in 1.3% of SCADA samples.

**Supporting evidence from literature guidance:**

- Nitrification is oxygen-sensitive.

- Aerobic nitrification zones should generally be controlled near or above **2 mg O2/L** during peak load periods.
- Dynamic control is preferred because average-load operation can miss short-duration ammonia breakthroughs.
- If high loading persists, SRT and RAS should be reviewed to preserve nitrifier inventory.

**5.3 Why RAS and SRT Were Not Immediately Applied** RAS and SRT were included as escalation guardrails:

- RAS support scenario:
  - `ras_ratio: 1.5`
- SRT support scenario:
  - `SRT: 18`

They were not applied because the first-rung aeration control restored NH4 compliance.

This is appropriate because:

- Aeration limitation was the primary diagnosed issue.
- SRT adjustment has a slower biological response.
- RAS changes may affect clarifier solids loading and should not be used unnecessarily.
- Avoiding unnecessary escalation reduces operational disturbance.

**6. Energy Analysis** A formal energy-consumption calculation was not performed in this workflow. No `calculate_energy_consumption` or equivalent energy tool was executed.

However, the control strategy has clear energy implications.

**6.1 Qualitative Energy Assessment**

| Strategy | Expected Energy Use | Treatment Reliability | Comment |
| --- | --- | --- | --- |
| Existing mostly flat aeration | Lower or unchanged energy during peaks | Poor under wet-weather load | Led to ammonia breakthrough |
| Fixed high aeration | Highest energy use | Likely robust for NH4 | May waste energy during low-load periods |
| NH4-based aeration control | Targeted energy increase during ammonia stress | Strong, adaptive NH4 control | Preferred balance of compliance and energy efficiency |
| NH4-based aeration + RAS/SRT escalation | Higher operational cost and complexity | Reserved for persistent non-compliance | Not needed in this event |

**6.2 Energy-Efficiency Interpretation** The selected NH4-based aeration control is preferred over blanket high aeration because it increases oxygen delivery when ammonia loading requires it, rather than maintaining excessive airflow continuously.

The post-remediation result achieved:

- NH4-N reduction of **54.9%**
- COD reduction of **56.2%**
- TN reduction of **34.6%**
- Compliance restoration without RAS or SRT escalation

Therefore, from the available evidence, the most efficient operational approach is:

```
Use NH4-based aeration as the first-line wet-weather response,
with RAS and SRT changes held as secondary escalation measures.
```

# 7. Risk Points and Follow-Up Recommendations

## 7.1 Key Risk Points

1. **Recurring wet-weather hydraulic peaks**
   - The plant saw a 56.7% increase in inflow during the assessed window.
   - Similar future peaks may again challenge nitrification capacity.

2. **Flat aeration response**
   - AE1, AE2, and reaeration airflow did not materially increase with load.
   - This is the central operational vulnerability identified in the diagnosis.

3. **Low DO indication**
   - DO was reported as 0.30 mg/L before and 0.22 mg/L after.
   - Even though NH4 compliance was restored, low DO readings should be checked.
   - Confirm whether this DO value represents effluent DO, basin DO, or another modelled/control variable.

4. **Potential nitrifier washout or low aerobic SRT**
   - MLSS and SRT were not available in the reported output.
   - If wet-weather flows cause solids washout or reduce effective aerobic SRT, ammonia breakthrough may recur.

5. **Analyzer and sensor dependency**
   - NH4-based aeration control depends on reliable ammonia measurement.
   - Analyzer drift, fouling, or downtime could cause over- or under-aeration.

## 7.2 Recommended Operating Guidelines

| Parameter / Control Variable | Recommended Guideline |
| --- | --- |
| Effluent NH4-N | Maintain below 5.0 mgN/L permit; use alarm at 4.0 mgN/L as early warning |
| Aerobic-zone DO | Target approximately 2.0 mg/L during nitrification stress; consider 2.0–3.0 mg/L during wet-weather peaks |
| NH4-based aeration setpoint | Maintain 2.0 mg/L as implemented; tune based on observed effluent NH4 response |
| Influent flow feed-forward | Increase aeration pre-emptively when inflow/load rises rapidly |
| SRT | Maintain above minimum nitrification SRT with safety factor; review if NH4 recurs |
| RAS | Preserve solids inventory during high flows; avoid unnecessary increases unless washout or solids distribution issue is confirmed |
| pH | Maintain approximately 7.0–8.5 |
| Alkalinity | Maintain residual alkalinity near or above 50 mg/L as CaCO3 |
| COD | Continue monitoring; improved after remediation but no permit limit was provided |
| MLSS | Monitor to confirm nitrifier inventory and detect washout during wet weather |

## 7.3 Follow-Up Actions

- Verify field DO sensor location and calibration.
- Confirm ammonia analyzer calibration and sampling lag.
- Trend influent flow, ammonia, airflow, basin DO, and effluent NH4 during the next storm event.
- Add or tune feed-forward control from influent flow and/or ammonia loading.
- Review aerobic SRT and MLSS after wet-weather events.

- If NH4 rises above 5.0 mgN/L again despite aeration control:
  1. Increase aeration setpoint or peak-flow airflow cap.
  2. Add RAS support, e.g. evaluate `ras_ratio = 1.5`.
  3. Increase SRT, e.g. evaluate `SRT = 18 days`.
  4. Check alkalinity, pH, toxic inhibition, and clarifier solids loss.

**8. Final Conclusion** The effluent ammonia excursion at the WWTP-A plant was diagnosed as a **wet-weather load-driven nitrification capacity failure**. Inflow increased by **56.7%**, while most aeration channels remained essentially flat. This created an oxygen-demand imbalance and led to effluent ammonia breakthrough, with **1.3% of SCADA samples exceeding the 5.0 mgN/L permit**.

The selected remediation was **NH4-based aeration control with a 2.0 mg/L setpoint**, supported by literature guidance for dynamic aeration response and nitrifying-zone DO control during high-load periods.

The remediation was applied through the control workflow and restored compliance at the first escalation rung:

| Parameter | Before | After |
| --- | ---: | ---: |
| Effluent NH4-N | 7.85 mgN/L | 3.54 mgN/L |
| Effluent COD | 3.2 mg/L | 1.4 mg/L |

**Compliance status:**
Effluent NH4-N compliance was restored, with post-remediation ammonia below the **5.0 mgN/L permit limit**.

**Important caveat:**
Compliance was achieved only after an iterative diagnostic and control process. The first remediation was successful, so RAS and SRT escalation were not required. Continued wet-weather monitoring, ammonia-based aeration control, DO verification, and solids/SRT management are essential to prevent recurrence.

# Section 11: Cross-Implementation Verification against AquaSim

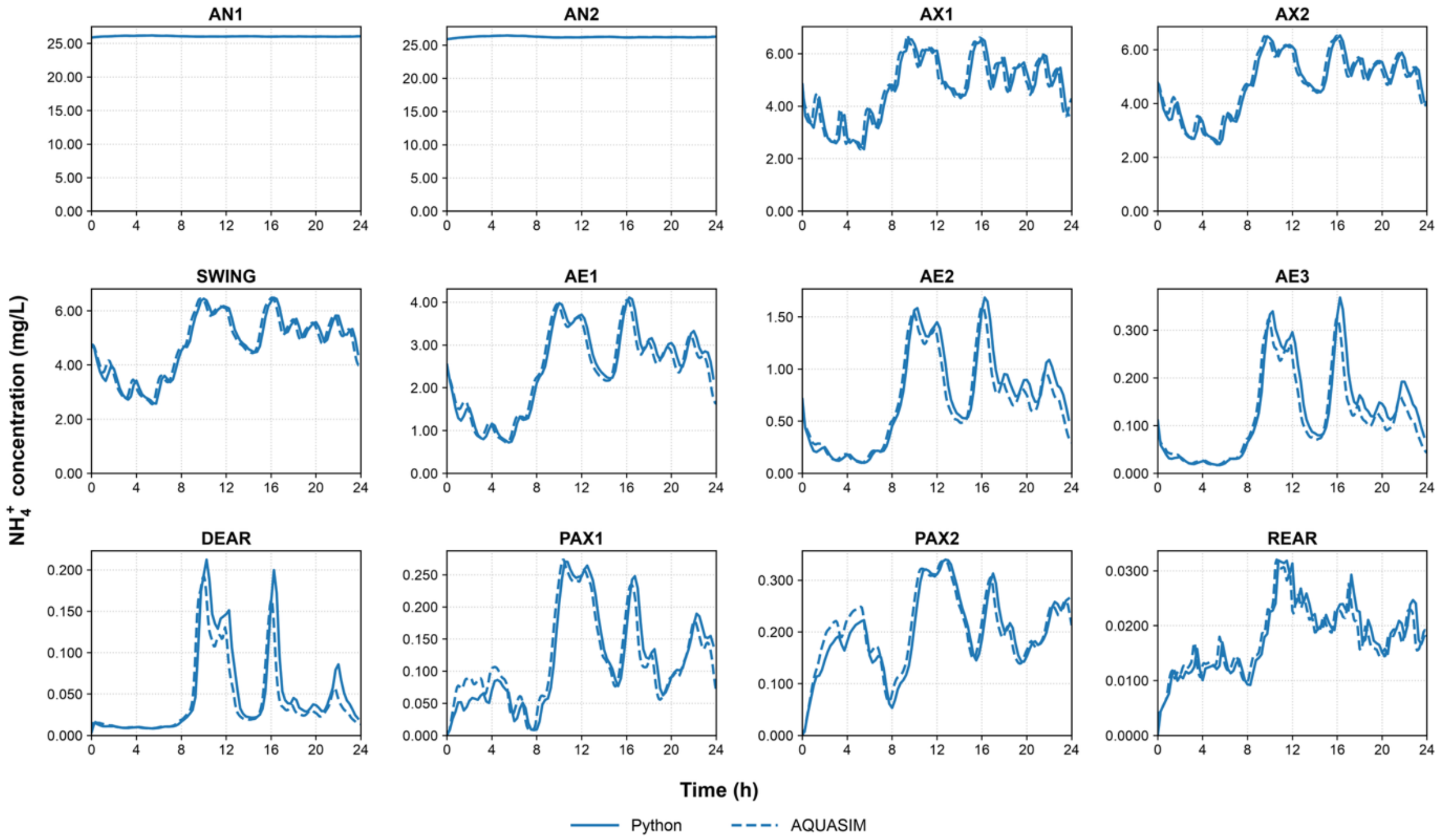



**Figure S1.** Comparison of 24-h simulated NH4+ concentration profiles generated by the Python model and AquaSim: (a) AM1, (b) AM2, (c) AX1, (d) AX2, (e) SWING, (f) AE1, (g) AE2, (h) AE3, (i) DEAR, (j) PAK1, (k) PAK2, and (l) REAR. Solid and dashed lines represent the Python and AquaSim simulations, respectively.

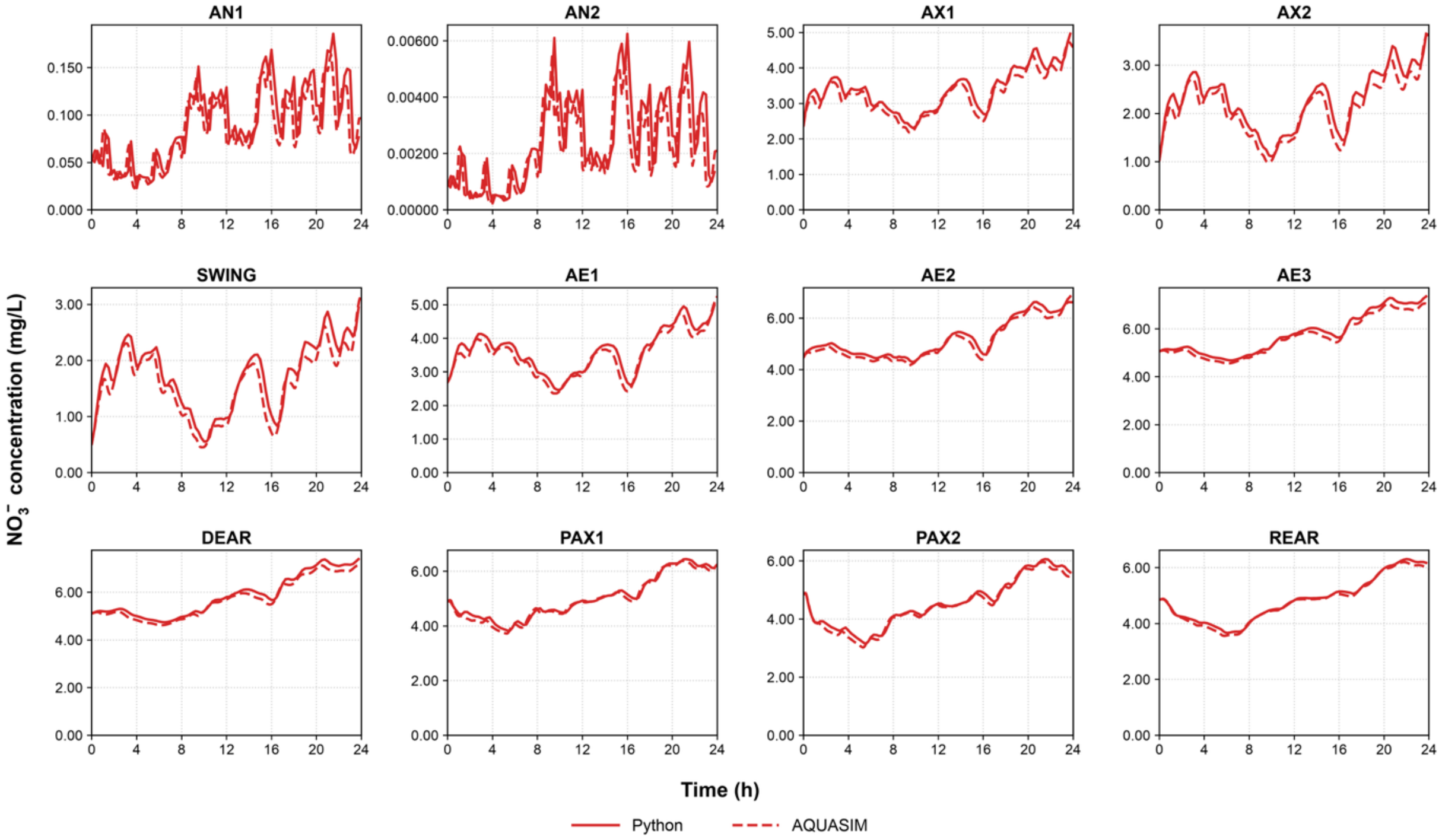


**Figure S2.** Comparison of 24-h simulated $NO_3^-$ concentration profiles generated by the Python model and AquaSim: (a) AM1, (b) AM2, (c) AX1, (d) AX2, (e) SWING, (f) AE1, (g) AE2, (h) AE3, (i) DEAR, (j) PAK1, (k) PAK2, and (l) REAR. Solid and dashed lines represent the Python and AquaSim simulations, respectively.

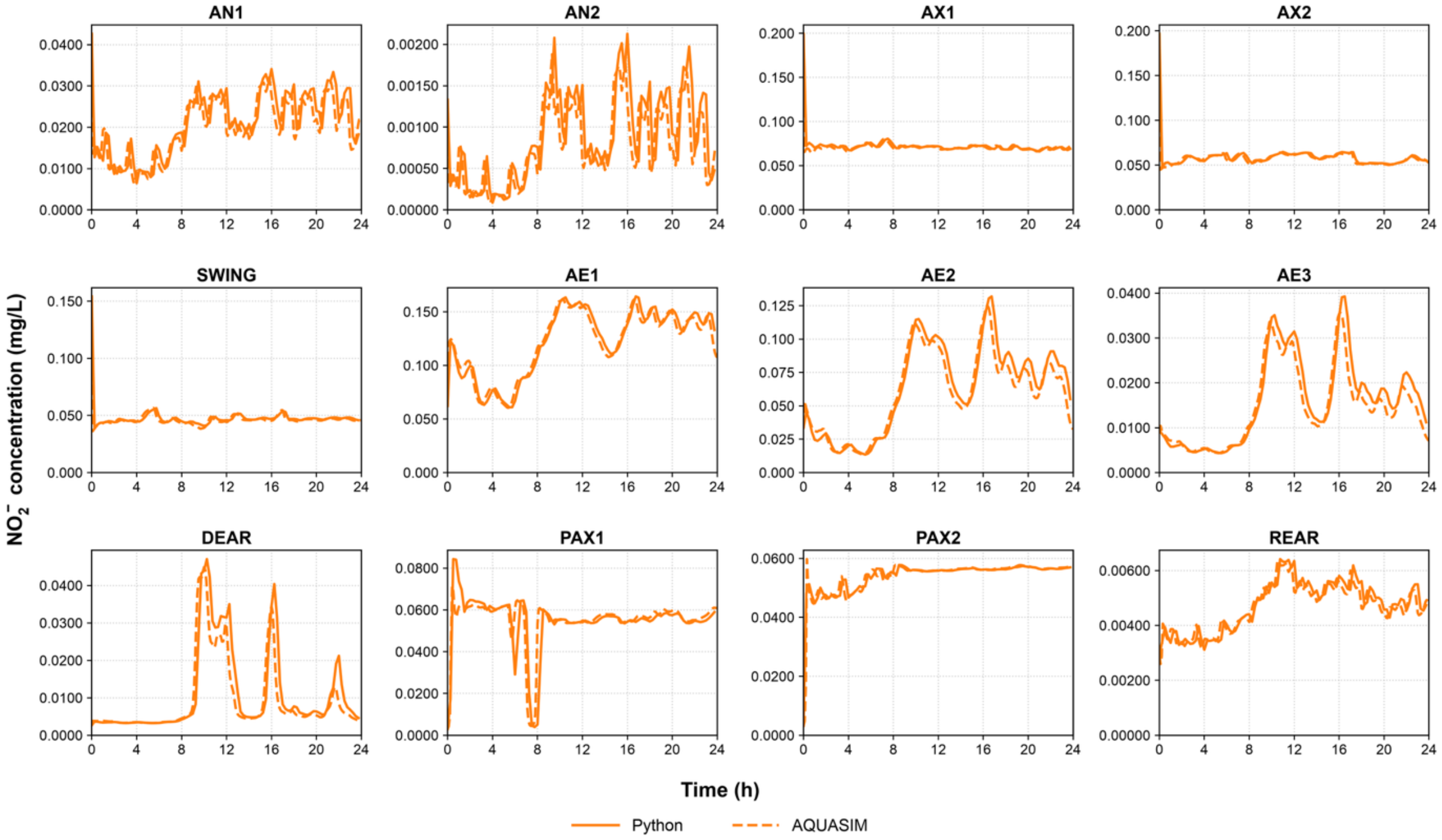



**Figure S3.** Comparison of 24-h simulated $NO_2^-$ concentration profiles generated by the Python model and AquaSim: (a) AM1, (b) AM2, (c) AX1, (d) AX2, (e) SWING, (f) AE1, (g) AE2, (h) AE3, (i) DEAR, (j) PAK1, (k) PAK2, and (l) REAR. Solid and dashed lines represent the Python and AquaSim simulations, respectively.



\clearpage
\begingroup
\small
\begin{thebibliography}{99}
\setlength{\itemsep}{6pt plus 1pt}
\interlinepenalty=10000
\raggedright

\bibitem{Lu2018}
Lu, L.; Guest, J. S.; Peters, C. A.; Zhu, X.; Rau, G. H.; Ren, Z. J. Wastewater Treatment for Carbon Capture and Utilization. \textit{Nat Sustain} \textbf{2018}, \textit{1} (12), 750--758.
\mbox{\url{https://doi.org/10.1038/s41893-018-0187-9}}

\bibitem{Song2024}
Song, C.; Zhu, J.-J.; Yuan, Z.; van Loosdrecht, M. C. M.; Ren, Z. J. Defining and Achieving Net-Zero Emissions in the Wastewater Sector. \textit{Nat Water} \textbf{2024}, \textit{2} (10), 927--935.
\mbox{\url{https://doi.org/10.1038/s44221-024-00318-2}}

\bibitem{EU2024}
\textit{Directive (EU) 2024/3019 of the European Parliament and of the Council of 27~November 2024 Concerning Urban Wastewater Treatment (Recast) (Text with EEA Relevance)}; 2024.
\mbox{\url{http://data.europa.eu/eli/dir/2024/3019/2024-12-12}} (accessed 2026-10-19)

\bibitem{Li2024}
Li, S.; Duan, L.; Gao, Q.; Li, M.; Zhang, H.; Jia, Y.; Yang, D.; Ya, T. Wastewater Decarbonization: Neglected Processes Outside the Centralized Wastewater Treatment Plant Boundary. \textit{Environ. Sci. Technol. Lett.} \textbf{2024}, \textit{11} (11), 1141--1143.
\mbox{\url{https://doi.org/10.1021/acs.estlett.4c00742}}

\bibitem{Duan2021}
Duan, H.; Zhao, Y.; Koch, K.; Wells, G. F.; Zheng, M.; Yuan, Z.; Ye, L. Insights into Nitrous Oxide Mitigation Strategies in Wastewater Treatment and Challenges for Wider Implementation. \textit{Environ. Sci. Technol.} \textbf{2021}, \textit{55} (11), 7208--7224.
\mbox{\url{https://doi.org/10.1021/acs.est.1c00840}}

\bibitem{Wang2024}
Wang, A.-J.; Li, H.; He, Z.; Tao, Y.; Wang, H.; Yang, M.; Savic, D.; Daigger, G. T.; Ren, N. Digital Twins for Wastewater Treatment: A Technical Review. \textit{Engineering} \textbf{2024}, \textit{36}, 21--35.
\mbox{\url{https://doi.org/10.1016/j.eng.2024.04.012}}

\bibitem{Alvi2023}
Alvi, M.; Batstone, D.; Mbamba, C. K.; Keymer, P.; French, T.; Ward, A.; Dwyer, J.; Cardell-Oliver, R. Deep Learning in Wastewater Treatment: A Critical Review. \textit{Water Research} \textbf{2023}, \textit{245}, 120518.
\mbox{\url{https://doi.org/10.1016/j.watres.2023.120518}}

\bibitem{Boiko2023}
Boiko, D. A.; MacKnight, R.; Kline, B.; Gomes, G. Autonomous Chemical Research with Large Language Models. \textit{Nature} \textbf{2023}, \textit{624} (7992), 570--578.
\mbox{\url{https://doi.org/10.1038/s41586-023-06792-0}}

\bibitem{Ding2025}
Ding, K.; Yu, J.; Huang, J.; Yang, Y.; Zhang, Q.; Chen, H. SciToolAgent: A Knowledge-Graph-Driven Scientific Agent for Multitool Integration. \textit{Nat Comput Sci} \textbf{2025}, \textit{5} (10), 962--972.
\mbox{\url{https://doi.org/10.1038/s43588-025-00849-y}}

\bibitem{Qu2026}
Qu, Y.; Huang, K.; Yin, M.; Zhan, K.; Liu, D.; Yin, D.; Cousins, H. C.; Johnson, W. A.; Wang, X.; Shah, M.; Altman, R. B.; Zhou, D.; Wang, M.; Cong, L. CRISPR-GPT for Agentic Automation of Gene-Editing Experiments. \textit{Nat. Biomed. Eng} \textbf{2026}, \textit{10} (2), 245--258.
\mbox{\url{https://doi.org/10.1038/s41551-025-01463-z}}

\bibitem{Ghareeb2026}
Ghareeb, A. E.; Chang, B.; Mitchener, L.; Yiu, A.; Szostkiewicz, C. J.; Shved, D.; Gyimesi, G. J.; Laurent, J. M.; Wright, S. M.; Razzak, M. T.; White, A. D.; Finnemann, S. C.; Hinks, M. M.; Rodriques, S. G. A Multi-Agent System for Automating Scientific Discovery. \textit{Nature} \textbf{2026}, \textit{655} (8122), 497--505.
\mbox{\url{https://doi.org/10.1038/s41586-026-10652-y}}

\bibitem{Wang2026a}
Wang, J.; Sun, C.; Savic, D.; Fu, G. Automating SWMM-Based Stormwater Modelling and Analysis through a Tool-Augmented Single-Agent System. \textit{Journal of Environmental Management} \textbf{2026}, \textit{415}, 130619.
\mbox{\url{https://doi.org/10.1016/j.jenvman.2026.130619}}

\bibitem{Yu2026}
Yu, L.; Li, Z.; Huang, K.; Li, F.; Lu, Z.; Fan, Y.; Jiang, Y.; Zhang, C.; Fu, G. Integrating LLM-Based Agents with Uncertainty-Aware Optimization for Water-Energy-Carbon Nexus Management in Irrigation Districts. \textit{Water Research} \textbf{2026}, 126740.
\mbox{\url{https://doi.org/10.1016/j.watres.2026.126740}}

\bibitem{Wang2026b}
Wang, J.; Liu, S.; Fu, G.; Savic, D. Towards Autonomous Urban Drainage Modelling: Evaluating AI Agent Architectures for Automated SWMM Calibration. \textit{npj Clean Water} \textbf{2026}.
\mbox{\url{https://doi.org/10.1038/s41545-026-00638-8}}

\bibitem{Wang2026c}
Wang, Y.-Q.; Yang, H.-L.; Chen, J.-J.; Wang, W.-Z.; Song, Y.-P.; Wang, A.-J.; Wang, H.-C. Auditable Automation of Activated Sludge Modeling for Wastewater Treatment Diagnosis Using LLM-Agents. \textit{Environ. Sci. Technol.} \textbf{2026}, \textit{60} (39), 27879--27892.
\mbox{\url{https://doi.org/10.1021/acs.est.6c09278}}

\bibitem{Zhai2026}
Zhai, M.; Zeng, Q.; Qiu, R.; Li, J.; Zhu, Q.; Waite, T. D.; Ni, B.-J.; Duan, H. WaterRAG: A Multiagent Retrieval-Augmented Generation Framework to Support Water Industry Transitions to Net-Zero. \textit{Environ. Sci. Technol.} \textbf{2026}, \textit{60} (15), 11529--11541.
\mbox{\url{https://doi.org/10.1021/acs.est.5c15806}}

\bibitem{Xu2026}
Xu, B.; Fan, N.; Li, Z.; Xu, G.; Su, Q.; Yuan, Z.; Ng, H. Y. Making Waves: Beyond Adoption of Foundation Models - Charting Opportunities and Challenges of LLM-Agents for Intelligent Wastewater Treatment Plants. \textit{Water Research} \textbf{2026}, \textit{291}, 125213.
\mbox{\url{https://doi.org/10.1016/j.watres.2025.125213}}

\bibitem{Xu2025}
Xu, B.; Wu, G.; Li, Z.; Xu, G.; Zeng, H.; Tong, R.; Ng, H. Y. Towards Domain-Adapted Large Language Models for Water and Wastewater Management: Methods, Datasets and Benchmarking. \textit{npj Clean Water} \textbf{2025}, \textit{8} (1), 82.
\mbox{\url{https://doi.org/10.1038/s41545-025-00509-8}}

\bibitem{Jiang2026}
Jiang, J.; Zhu, J.-J.; Ren, Z. J. Putting Large LanguageModels into Environmental Context. \textit{Environmental Science \& Technology} \textbf{2026}.
\mbox{\url{https://doi.org/10.1021/acs.est.6c06045}}

\bibitem{Stentoft2021}
Stentoft, P. A.; Munk-Nielsen, T.; Møller, J. K.; Madsen, H.; Valverde-Pérez, B.; Mikkelsen, P. S.; Vezzaro, L. Prioritize Effluent Quality, Operational Costs or Global Warming? -- Using Predictive Control of Wastewater Aeration for Flexible Management of Objectives in WRRFs. \textit{Water Research} \textbf{2021}, \textit{196}, 116960.
\mbox{\url{https://doi.org/10.1016/j.watres.2021.116960}}

\bibitem{Sweetapple2014}
Sweetapple, C.; Fu, G.; Butler, D. Multi-Objective Optimisation of Wastewater Treatment Plant Control to Reduce Greenhouse Gas Emissions. \textit{Water Research} \textbf{2014}, \textit{55}, 52--62.
\mbox{\url{https://doi.org/10.1016/j.watres.2014.02.018}}

\bibitem{Chase2024}
Chase, H.; Inc, L. LangGraph: Building Stateful, Multi-Actor Applications with LLMs. \textit{GitHub repository}, 2024.
\mbox{\url{https://github.com}}

\bibitem{OpenAI2026}
OpenAI. GPT-5.5 System Card, 2026.
\mbox{\url{https://openai.com/index/gpt-5-5-system-card/}}

\bibitem{Henze2000}
Henze, M.; Gujer, W.; Mino, T.; \{van Loosdrecht\}, M. C. M. \textit{Activated Sludge Models ASM1, ASM2, ASM2d and ASM3}, reprint.; IWA Publishing: United Kingdom, 2000.

\bibitem{Wan2019}
Wan, X.; Baeten, J. E.; Volcke, E. I. P. Effect of Operating Conditions on N2O Emissions from One-Stage Partial Nitritation-Anammox Reactors. \textit{Biochemical Engineering Journal} \textbf{2019}, \textit{143}, 24--33.
\mbox{\url{https://doi.org/10.1016/j.bej.2018.12.004}}

\bibitem{Brun2002}
Brun, R.; Kühni, M.; Siegrist, H.; Gujer, W.; Reichert, P. Practical Identifiability of ASM2d Parameters---Systematic Selection and Tuning of Parameter Subsets. \textit{Water Research} \textbf{2002}, \textit{36} (16), 4113--4127.
\mbox{\url{https://doi.org/10.1016/S0043-1354(02)00104-5}}

\bibitem{Virtanen2020}
Virtanen, P.; Gommers, R.; Oliphant, T. E.; Haberland, M.; Reddy, T.; Cournapeau, D.; Burovski, E.; Peterson, P.; Weckesser, W.; Bright, J.; van der Walt, S. J.; Brett, M.; Wilson, J.; Millman, K. J.; Mayorov, N.; Nelson, A. R. J.; Jones, E.; Kern, R.; Larson, E.; Carey, C. J.; Polat, İ.; Feng, Y.; Moore, E. W.; VanderPlas, J.; Laxalde, D.; Perktold, J.; Cimrman, R.; Henriksen, I.; Quintero, E. A.; Harris, C. R.; Archibald, A. M.; Ribeiro, A. H.; Pedregosa, F.; van Mulbregt, P. SciPy 1.0: Fundamental Algorithms for Scientific Computing in Python. \textit{Nat Methods} \textbf{2020}, \textit{17} (3), 261--272.
\mbox{\url{https://doi.org/10.1038/s41592-019-0686-2}}

\bibitem{Storn}
Storn, R. Differential Evolution -- A Simple and Efficient Heuristic for Global Optimization over Continuous Spaces.

\bibitem{Debel2025}
Debel, L.; Stentoft, P. A.; Stokholm-Bjerregaard, M. A.; Ortiz-Arroyo, D.; Durdevic, P. Model Predictive Control for Nitrous Oxide Mitigation in a Full-Scale Wastewater Treatment Plant: A Data-Driven Simulation Study. \textit{Journal of Water Process Engineering} \textbf{2025}, \textit{76}, 108128.
\mbox{\url{https://doi.org/10.1016/j.jwpe.2025.108128}}

\bibitem{Behera2015}
Behera, C. R.; Srinivasan, B.; Chandran, K.; Venkatasubramanian, V. Model Based Predictive Control for Energy Efficient Biological Nitrification Process with Minimal Nitrous Oxide Production. \textit{Chemical Engineering Journal} \textbf{2015}, \textit{268}, 300--310.
\mbox{\url{https://doi.org/10.1016/j.cej.2015.01.044}}

\bibitem{Lu2024}
Lu, H.; Meng, Z.-H.; Zhang, B.; Song, S.; Zhan, S.-Y.; Li, Y.; Wu, Q.-L.; Wang, H.-Z.; Guo, W.-Q. Deep Learning-Based Multiobjective Optimization for Balancing Effluent Quality, Operational Cost, and Greenhouse Gas Emissions in Wastewater Treatment Plant Control. \textit{ACS EST Water} \textbf{2024}, \textit{4} (6), 2564--2577.
\mbox{\url{https://doi.org/10.1021/acsestwater.4c00073}}

\bibitem{Lu2025}
Lu, H.; Wang, H.; Zhao, D.; Meng, Z.; Wang, M.; Zhan, S.; Ren, W.; Wu, Q.; Zhou, X.; Guo, W.-Q. An Intelligent Fuzzy PI Hybrid Control Strategy for Energy Optimization and N2O Mitigation in WWTPs: A Model-Based Study. \textit{Journal of Cleaner Production} \textbf{2025}, \textit{513}, 145681.
\mbox{\url{https://doi.org/10.1016/j.jclepro.2025.145681}}

\bibitem{Ruiz2023}
Ruiz, L. M.; Pérez, J. I.; Gómez, M. A. Practical Review of Modelling and Simulation Applications at Full-Scale Wastewater Treatment Plants. \textit{Journal of Water Process Engineering} \textbf{2023}, \textit{56}, 104477.
\mbox{\url{https://doi.org/10.1016/j.jwpe.2023.104477}}

\bibitem{Duarte2024}
Duarte, M. S.; Martins, G.; Oliveira, P.; Fernandes, B.; Ferreira, E. C.; Alves, M. M.; Lopes, F.; Pereira, M. A.; Novais, P. A Review of Computational Modeling in Wastewater Treatment Processes. \textit{ACS EST Water} \textbf{2024}, \textit{4} (3), 784--804.
\mbox{\url{https://doi.org/10.1021/acsestwater.3c00117}}

\bibitem{Hvala2020}
Hvala, N.; Kocijan, J. Design of a Hybrid Mechanistic/Gaussian Process Model to Predict Full-Scale Wastewater Treatment Plant Effluent. \textit{Computers \& Chemical Engineering} \textbf{2020}, \textit{140}, 106934.
\mbox{\url{https://doi.org/10.1016/j.compchemeng.2020.106934}}

\end{thebibliography}
\endgroup
\end{document}